\documentclass[twocolumn,trackchanges]{aastex701}
\usepackage{color}
\usepackage{amsmath}
\usepackage{CJK}
\usepackage{soul}
\usepackage{changepage}
\usepackage{multirow}
\definecolor{firebrick}{RGB}{178,34,34}

\newcommand{\um}{\ensuremath{\,\mu{\rm m}}}
\newcommand{\ha}{H$\alpha$}
\newcommand{\hb}{H$\beta$}
\newcommand{\oiii}{[O\,\textsc{iii}]}
\newcommand{\unitn}{\mathrm{cMpc}^{-3}}
\newcommand{\sn}{\mathrm{S/N}}
\newcommand{\amarea}{\mathrm{arcmin}^{2}}
\shorttitle{Little Red Dots at Cosmic Noon in NEXUS}
\newif\ifshowfield
\showfieldtrue 
\shortauthors{Pan et~al.}
\makeatletter
\newcommand{\defsource}[2]{\@namedef{src@#1}{#2}}
\newcommand{\src}[1]{\@ifundefined{src@#1}{\PackageError{source}{Unknown source #1}{}}{\@nameuse{src@#1}}}  
\makeatother
\defsource{157101}{LRD1}
\defsource{184890}{LRD2}
\defsource{307317}{LRD3}
\defsource{25587}{LRD4}
\defsource{155221}{LRD5}
\defsource{341132}{LRD6}
\defsource{336579}{LRD7}
\defsource{310908}{LRD8}
\defsource{344699}{LRD9}
\defsource{170518}{LRD10}
\defsource{357640}{LRD11}
\defsource{10345}{LRD12}
\defsource{125624}{LRD13}
\defsource{90371}{LRD14}
\defsource{60322}{LRD15}
\defsource{163414}{LRD16}
\defsource{182257}{LRD17}
\defsource{174390}{LRD18}
\defsource{149911}{C1}
\defsource{6549}{C2}
\defsource{158640}{C3}
\defsource{49752}{C4}

\begin{document}

\title{A Search for Little Red Dots at Cosmic Noon in the JWST-NEXUS Field with Roman Commissioning Data}

\author[0000-0003-0230-6436]{Zhiwei Pan}
\affiliation{Department of Astronomy, University of Illinois Urbana-Champaign, Urbana, IL 61801, USA}
\email[show]{zhiweip@illinois.edu}
\author[0000-0003-1659-7035]{Yue Shen}
\affiliation{Department of Astronomy, University of Illinois Urbana-Champaign, Urbana, IL 61801, USA}
\affiliation{National Center for Supercomputing Applications, University of Illinois Urbana-Champaign, Urbana, IL 61801, USA}
\email{shenyue@illinois.edu}
\author[0000-0001-5105-2837]{Ming-Yang Zhuang}
\affiliation{Department of Astronomy, University of Illinois Urbana-Champaign, Urbana, IL 61801, USA}
\email{mingyang@illinois.edu}
\author[0000-0003-4202-1232]{Qiaoya Wu}
\affiliation{Department of Astronomy, University of Illinois Urbana-Champaign, Urbana, IL 61801, USA}
\email{qiaoyaw2@illinois.edu}
\author{Jason Reeves}
\affiliation{Department of Astronomy, University of Illinois Urbana-Champaign, Urbana, IL 61801, USA}
\email{jreeves4@illinois.edu}

\author[0000-0002-7633-431X]{Feige Wang}
\affiliation{Department of Astronomy, University of Michigan, 1085 S University, Ann Arbor, MI 48109, USA}
\email{fgwang@umich.edu}

\author{Yilun Ma}
\affiliation{Department of Astrophysical Sciences, Princeton University, Princeton, NJ 08544, USA}
\email{yilun@princeton.edu}

\author{Alex Kiely}
\affiliation{Laboratory for Multiwavelength Astrophysics, School of Physics and Astronomy, Rochester Institute of Technology, 84 Lomb Memorial Drive, Rochester, NY 14623, USA}
\email{ak4668@rit.edu}


\begin{abstract}

We present a systematic search for Little Red Dots (LRDs) at $1<z<4$ using Roman commissioning data in the JWST-NEXUS field around the North Ecliptic Pole, combined with public data from JWST, Euclid and Subaru. We select 18 strong LRD candidates in this redshift range, over an area of $452~\mathrm{arcmin}^2$ with full imaging coverage from all facilities. To improve selection completeness, we combine three complementary approaches for (rest) optically red and compact sources using color--color diagrams, continuum slope diagrams, and spectral energy distribution (SED) fitting. Our results show that SED fitting is particularly effective because it captures both the V-shaped UV-optical continuum and the near-infrared turnover characteristic of high-redshift LRDs. We emphasize the necessity of deep photometry beyond 2\,\micron\ to constrain the pseudo-blackbody optical emission of LRDs and the deficit of hot dust emission that most crucially distinguish LRDs from dust-reddened active galactic nuclei. Using spectroscopic coverage from Roman prism and grism, JWST NIRCam WFSS and NIRSpec PRISM, and Euclid NISP grism, we confirm redshifts for 14 of the 18 candidates. Four LRD candidates show evidence of broad \ha\ emission, while the remaining candidates are either too faint or lack \ha\ coverage for broad-line identification. At cosmic noon ($1<z<3$), the depth of the JWST NIRCam imaging allows us to trace the rest-frame optical luminosity function down to $M_{5500}=-19$~mag. For sources brighter than this limit, we measure preliminary completeness-corrected comoving number densities of $1.13^{+2.60}_{-0.94}\times10^{-6}~\unitn$ at $1\leq z<2$ and $11.28^{+6.37}_{-4.46}\times10^{-6}~\unitn$ at $2\leq z<3$. We discuss the limitations of photometric LRD selection with Roman data and compare with recent results of similar LRD searches using Roman.

\end{abstract}


\section{Introduction}
Deep surveys with the James Webb Space Telescope (JWST) have revealed a large population of Little Red Dots (LRDs) at $z\sim4$--8 \citep[e.g.,][]{Matthee_2024,Kokorev_2024_Vshape,Akins_2025_Cosmos_Red,Kocevski_2025_Slope}. These sources are compact in the rest-frame optical and have remarkably red optical continua with a blue ultraviolet (UV) continuum below the Balmer limit, producing a V-shaped spectral energy distribution (SED) \citep[e.g.,][]{Furtak_2023,Barro_2024,Labbe_2025_Vshape_UNCOVER,Kocevski_2025_Slope}. Spectroscopic follow-up has revealed broad Balmer emission lines in a large fraction of LRDs, suggesting possible accreting supermassive black holes at center \citep[e.g.,][]{Greene_2024_Vshape_UNCOVER,Hviding_2025,ZhuangMingyang_2026_NEXUS_LRD,Pan2026NEXUSprism}.

While the comoving number density of luminous quasars increases rapidly from $z\sim6$ to cosmic noon ($1\leq z<3$) \citep[e.g.,][]{Hopkins_etal_2007,ShenXuejian_2020}, LRDs appear to follow the opposite trend \citep[e.g.,][]{MaYilun_2025,Pan2026NEXUSprism,MaNoon}. Lower-redshift LRDs have also been identified in Sloan Digital Sky Survey (SDSS) and Dark Energy Spectroscopic Instrument (DESI). They are extremely rare at $z<1$ \citep{LinXiaojing_2026_localLRD,LinDESILRD26}. Based on wide-field imaging and spectroscopic follow-up, \citet{MaNoon} found that LRDs brighter than $M_{5500}=-20.5$~mag are about more than thirty times less abundant at $2.10<z<2.55$ than at $z\sim4$--8. However, recent JWST spectroscopic studies suggest that faint LRDs at cosmic noon may be more abundant than inferred from ground-based searches \citep{Pan2026NEXUSprism,Eiger26}. Therefore, the abundance of LRDs at cosmic noon is far from being well constrained.

One difficulty in extending JWST-dominated high-redshift LRD searches to cosmic noon is the limited wavelength coverage blueward of the Balmer break. At $z=2$, for example, the Balmer limit falls at 1.09\um, leaving only F070W and F090W among the NIRCam broad bands blueward of the break. F070W imaging is rarely available in JWST extragalactic surveys, making it difficult to constrain the UV slope with JWST photometry alone. Ground-based optical surveys and Euclid provide complementary imaging at shorter wavelengths \citep[e.g.,][]{MaYilun_2025,EuclidQ,MaNoon}. However, ground-based imaging suffers from limited spatial resolution and depth, while Euclid provides only one broad optical band. The launch of the Nancy Grace Roman Space Telescope (Roman) offers the best opportunity to search for LRDs at cosmic noon with its high-resolution multiband imaging and slitless spectroscopy over wide areas. Indeed, several recent studies have already identified LRD candidates using the first Roman commissioning data \citep[e.g.,][]{RomanXYZ,SunRomanLRD,MarceloRomanLRD}.

Dust-reddened active galactic nuclei (AGNs) can also exhibit V-shaped continua with blue UV emission from scattered nuclear light \citep{Stepney2026}. An additional characteristic of LRDs is the turnover of their continua toward the rest-frame near-infrared, forming a laid-down S shape rather than a single V shape in $f_\lambda$ \citep[e.g.,][]{Naidu_2025,deGraaff_2025,Pan2026NEXUSprism}. This rest-IR turnover in LRDs reflects a deficit of hot dust emission relative to normal AGNs \citep[e.g.,][]{PerezGonzales2024_MIRI,Setton_2025,JiLRD26}. At cosmic noon, deep imaging beyond observed-frame 2\um\ with the JWST NIRCam and MIRI allows us to constrain the full rest UV-optical-NIR SED and distinguish LRDs from dust-reddened AGNs.

In this work, we combine the first Roman commissioning data with JWST, Euclid, and Subaru observations in the North Ecliptic Pole Extragalactic Unified Survey \citep[NEXUS,][]{ShenYue_2024_NEXUS} field with an area of $452\,\amarea$ to search for LRDs at cosmic noon. In addition to the color and continuum slope selections commonly adopted in high-redshift LRD searches \citep[e.g.,][]{Labbe_2025_Vshape_UNCOVER,Kocevski_2025_Slope}, we introduce an SED fitting method to capture the full laid-down S shape of LRDs. The extensive imaging and spectroscopic coverage in NEXUS allows us to validate individual candidates and extend the rest-frame optical luminosity function (LF) down to $M_{5500}=-19$~mag.

The layout of this paper is as follows. In Section~\ref{sec:data}, we describe the NEXUS field and the imaging and spectroscopic data used in this work. Section~\ref{sec:sel} presents our sample selection. In Section~\ref{sec:results}, we describe the properties of the LRD candidates and contaminants, compare the three selection methods, and estimate the rest-frame optical luminosity function and comoving number density of LRDs. We discuss the role of MIRI photometry, the prospects for extending our search to other fields, and the main caveats in Section~\ref{sec:disc}. We summarize our results in Section~\ref{sec:conc}. Throughout this paper, we use AB magnitudes and adopt a flat $\Lambda$CDM cosmology with $H_0=70$~km~s$^{-1}$~Mpc$^{-1}$ and $\Omega_{\rm m}=0.3$.

\begin{deluxetable*}{llll}[!tp]
\tabletypesize{\footnotesize}
\tablewidth{\textwidth}
\setlength{\tabcolsep}{3.5pt}
\tablecaption{Imaging and Spectroscopy Used in the NEXUS LRD Search\label{tab:observations}}
\tablehead{\colhead{Instrument} & \colhead{Survey or Program} & \colhead{Imaging Filters} & \colhead{Spectroscopy}}
\startdata
JWST NIRCam & NEXUS 5105, 9263 & F090W, F115W, F150W, F200W, F356W, F444W & WFSS (F322W2, F444W) \\
JWST MIRI & NEXUS 5105, 9263 & F770W, F1000W, F1280W & \nodata \\
JWST NIRSpec & NEXUS 5105, 9263 & \nodata & PRISM/CLEAR \\
\tableline
Roman WFI & 1012 & F106, F158, F184 & Grism \\
 & 1015 & F087, F129, F158 & Prism \\
 & 1028 & F146 & Prism \\
 & 1033 & F146 & Prism, grism \\
 & 1034 & F146 & Prism \\
 & 1042 & F062, F146, F184 & Prism, grism \\
 & 1096 & F184 & \nodata \\
\tableline
Euclid VIS and NISP & EDF-N DR1 & VIS, $Y$, $J$, $H$ & Blue and red grisms \\
Subaru HSC & HEROES & $g$, $r$, $i$, $z$, $y$ & \nodata \\
\enddata
\tablecomments{Only program 5105 provides F090W and F444W imaging. We use MIRI data only for validation, not for candidate selection.}
\end{deluxetable*}

\section{Data}\label{sec:data}
NEXUS is a JWST Multi-Cycle (Cycles 3--5) GO Treasury imaging and spectroscopic survey near the North Ecliptic Pole \citep{ShenYue_2024_NEXUS}. The NEXUS program is designed with two overlapping tiers: a Wide tier covering $\sim400\,\amarea$ and a Deep tier covering the central $\sim50\,\amarea$. The NEXUS field lies in the JWST continuous viewing zone with a low zodiacal background, making it suitable for deep and repeated observations. The Euclid Deep Field North (EDF-N) and its deepest central region, the Euclid Ultra-Deep Field (or Self-Calibration field), fully cover the NEXUS field with optical and near-infrared imaging and spectroscopy \citep{EuclidDR1}. Several Roman programs also observed this field during the commissioning phase. Together, the extensive multiwavelength imaging and spectroscopic coverage make NEXUS an ideal field for identifying and validating LRDs at cosmic noon. We list the data used in this work in Table~\ref{tab:observations}.

\subsection{JWST}\label{sec:jwst}
The Wide tier of the NEXUS survey consists of three annual epochs of NIRCam imaging in the broad bands F090W, F115W, F150W, F200W, F356W, and F444W, paired with NIRCam wide-field slitless spectroscopy (WFSS, $R\simeq1400$) in F322W2 and F444W (Wide Ep01–03). The Deep tier carries out NIRSpec/MSA PRISM spectroscopy ($R\simeq300$) over 18 epochs at a 2-month cadence, accompanied by repeated NIRCam imaging in F200W and F444W (Deep Ep01–18). Both tiers also include parallel MIRI imaging in F770W, F1000W, and F1280W, although MIRI covers only a partial fraction of the NEXUS field, as shown in Figure~\ref{fig:depth}.

In this work, we use the NIRCam imaging data from Wide Ep01–02 and Deep Ep01–04. Together, the two Wide imaging epochs cover approximately $452\,\amarea$. We use this footprint for LRD selection and survey volume estimation. A subset of the Wide Ep01 data has been released \citep{ZhuangMingyang_2026_NEXUS_EDR}, while the full Wide Ep01 imaging products will be released in NEXUS Data Release 1 (DR1) (M.-Y. Zhuang et al., in preparation). The Wide Ep02 data are publicly accessible from the JWST Mikulski Archive for Space Telescopes (MAST), and custom data products will be released in NEXUS DR2 (Z. Pan et~al., in preparation). The Quick Data Releases (QDRs) have been iteratively providing NIRCam imaging and NIRSpec spectra for individual Deep epochs \citep{ZhuangMingyang_2026_NEXUS_QR}. All JWST data are public given the Treasury nature of the NEXUS program. 

We construct the parent catalog from the NEXUS DR1 and DR2 catalogs, using six broad bands F090W, F115W, F150W, F200W, F356W, and F444W. We also coadd the custom catalogs from the Deep Ep01--04 imaging in the central region, so the F200W and F444W imaging is deeper in the central region than in the outer regions, as shown in Figure~\ref{fig:depth}. The final NIRCam photometry is thus obtained by coadding the catalogs constructed separately for each Wide and Deep epoch using inverse-variance weighting in each band. The NEXUS DR1 images are matched to the F444W point-spread function (PSF). NEXUS DR2 does not have F444W imaging in the Wide tier, and we use F356W as the PSF reference band. We convert the flux in a $0\farcs3$-diameter aperture to a total flux using the total-to-aperture flux ratio estimated in the PSF reference band. The correction is the same in all bands for a given source, so colors reflect those of the central region. 

MIRI imaging in F770W, F1000W, and F1280W covers 26\%, 52\%, and 28\% of the full 452\,arcmin$^2$ footprint, respectively. We do not include MIRI data in the candidate selection phase. During the validation phase, for each candidate with MIRI coverage, we measure fluxes at its NIRCam position on the \texttt{i2d} mosaics obtained from MAST using $0\farcs7$-diameter apertures. We subtract the local background estimated from a surrounding annulus and apply point-source aperture corrections. We estimate the background noise from nearby blank apertures.

NIRCam WFSS in F322W2 and F444W covers He\,\textsc{i} $\lambda10830$ and Paschen lines at $z\simeq2$--3 and \ha\ at higher redshifts, providing essential spectroscopic validation. We also examine the available NIRSpec PRISM spectra \citep{ZhuangMingyang_2026_NEXUS_QR,Pan2026NEXUSprism}, although only one of our candidates (NEXUS 90371) has available PRISM data.

\subsection{Roman}\label{sec:roman}
Ideally, one needs to process the Roman imaging data from all Level-2 products of the seven commissioning programs listed in Table~\ref{tab:observations}, stack them to build Level-3 mosaics, and then perform source extraction and photometry. In this pilot study, we choose a fast yet effective approach by directly coadding the 2,940 Wide Field Instrument (WFI) Level-4 catalogs. We cross-match detections within $0\farcs2$, remove duplicates in overlapping skycells from the same visit and filter, and average valid Kron fluxes \citep{Kron80} using inverse-variance weighting in each filter. This approach provides high signal-to-noise ratio ($\sn$) photometry for the Roman sources, but cannot detect fainter sources below the Roman single-visit depth.

We crossmatch the JWST source catalog with the coadded Roman catalogs using a matching radius of $0\farcs2$ and use all available Roman photometry (i.e., some sources may not have full Roman filter coverage) for the initial selection. For the initially selected candidates, we construct our own local Level-3 mosaics and remeasure the Kron fluxes for the second round of selection, as described in Section~\ref{sec:vi}. Forced photometry on the coadded mosaics is more reliable than the coadded photometry from individual Level-4 catalogs.

The WFI prism (0.83--1.79\um, $R\simeq150$) and grism (1.05--1.88\um, $R\simeq700$) both cover \ha\ out to $z\simeq1.7$ and \oiii\ $\lambda5007$ out to $z\simeq2.5$ \citep{RDox}. Although individual Roman prism and grism exposures are relatively shallow, the median cumulative exposure times across the NEXUS field reach approximately 3.4 and 6.0 hr, respectively. The coadded exposures allow us to detect \oiii\ emission in LRD candidates as faint as $m_{\rm F200W}\simeq25$ mag, making Roman spectroscopy particularly valuable for confirming the redshifts of LRD candidates at cosmic noon in conjunction with JWST WFSS spectra.

We search MAST for publicly available Roman WFI Level 2 calibrated grism and prism exposures covering our LRD candidates as of December 27, 2026. We select exposures for which at least 20\% of the predicted spectral wavelength range falls on the detector. For each exposure, we predict the spectral trace and wavelength solution using the in-flight Grism/Prism Data Processing System (GDPS)\footnote{\url{https://github.com/RomanSpaceTelescope/GDPS_optical_model}} optical model for the grism and a hybrid model combining pre-flight optics with in-flight detector geometry for the prism \citep{Roman_GDPS_optical_model}. We refine the trace positions through stellar registration and iteratively subtract the global sky background and dispersed light from bright neighboring sources. We then extract 2D spectra and subtract the residual local background. We perform optimal extractions for unresolved sources \citep{Horne_1986} and calibrate the extracted spectra using the in-flight absolute flux calibration model for the grism and pre-flight relative sensitivity curves for the prism. After correcting for residual wavelength offsets, we resample the spectra onto a common wavelength grid for each exposure, flagging the contaminated wavelength regions and detector artifacts. We group the exposures by position angle (PA), rounded to the nearest $10^\circ$, and perform inverse-variance-weighted coaddition with outlier rejection, first within each PA group and then across PAs. Further details of the extraction and coaddition procedures are provided in Section~3.1 of \citet{WuRomanGrism26}.

\subsection{Euclid}\label{sec:euclid}
The Euclid imaging in EDF-N provides additional optical and near-infrared coverage of the NEXUS field. We cross-match our parent catalog with the Euclid DR1 Deep MER catalog \citep{EuclidDR1} within $0\farcs3$ of the Roman WFI source position, requiring a zero quality flag in each band. For VIS, we adopt the Euclid catalog fluxes measured on the PSF-matched image in a circular aperture with a diameter of twice the PSF full width at half maximum (FWHM). For $Y$, $J$, and $H$, we adopt the Euclid catalog fluxes derived by template fitting. During the validation phase, we also examine the available coadded blue and red grism spectra ($R\simeq650$) from the Euclid Near Infrared Spectrometer and Photometer (NISP) \citep{EuclidSpe} for candidates with $H<23.5$ mag. Only one of our final candidates has Euclid spectroscopy.

\begin{figure*}[!tp]
\centering\includegraphics[width=\textwidth]{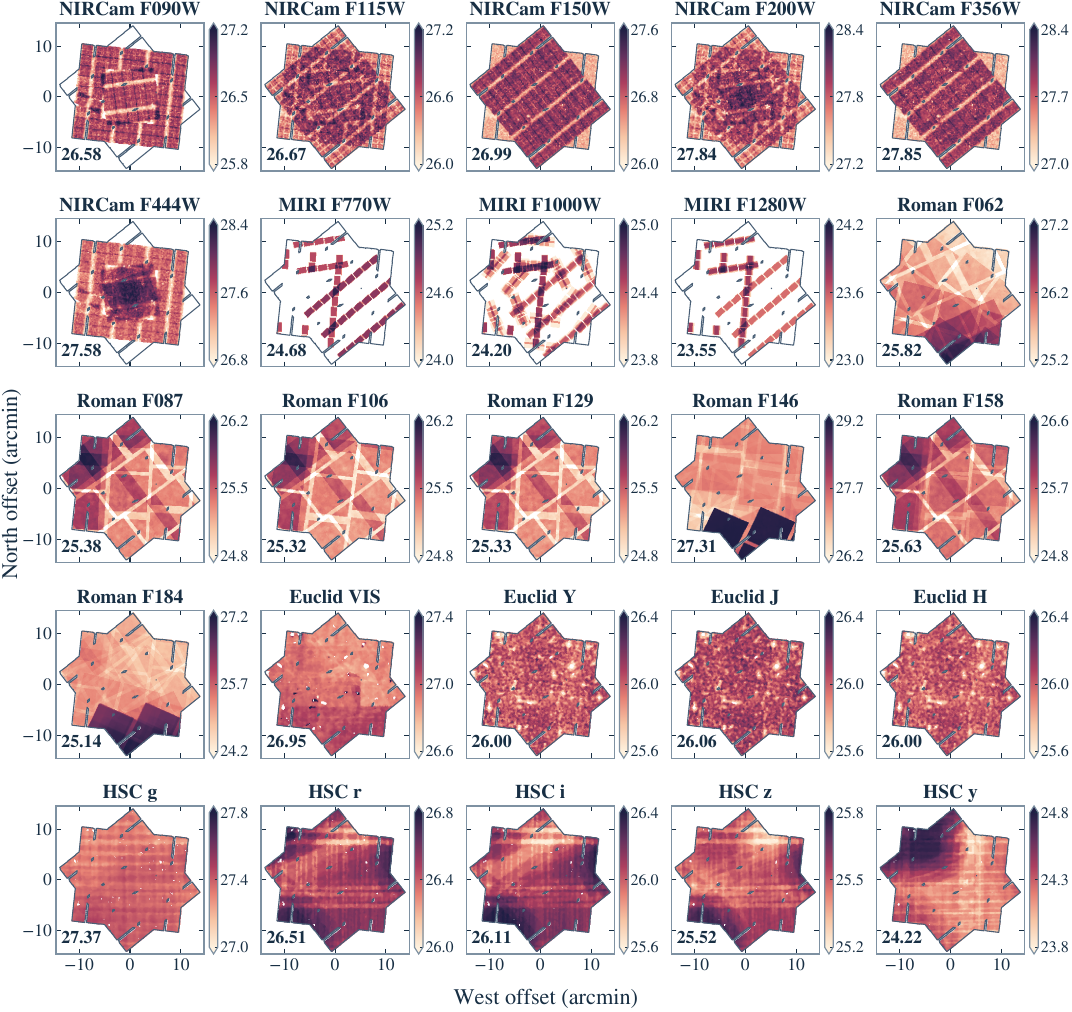}
\caption{Estimated $5\sigma$ imaging depths in the NEXUS field. Each panel gives the median depth in AB mag at the lower left. Darker colors indicate deeper imaging, with a separate scale for each band. We use the DR1 and DR2 flux uncertainties for NIRCam, exposure maps calibrated with forced photometry for MIRI, and the Level-4 PSF flux uncertainties combined across visits for Roman WFI. For Euclid and HSC, we use the photometric uncertainties from the DR1 Deep MER and HEROES catalogs, respectively. Offsets are relative to $(268.4625^\circ,+65.19917^\circ)$ (J2000).\label{fig:depth}}
\end{figure*}

\subsection{Subaru}\label{sec:subaru}
At $z<2$, the Balmer break falls blueward of F115W. The Subaru Hyper Suprime-Cam (HSC) $grizy$ imaging is therefore particularly useful for constraining the UV continuum when JWST F090W or Roman F062 coverage is unavailable. We adopt the aperture fluxes (\texttt{ap2}) of the nearest source within $0\farcs5$ of the NIRCam position in the Hawaii eROSITA Ecliptic Pole Survey (HEROES) catalog \citep{Taylor_2023_HEROES}. We do not use Kron fluxes because their larger apertures are more susceptible to contamination from neighboring sources. We exclude the two narrow bands, NB816 and NB921, in HEROES to avoid potential contamination from strong emission lines. The broad bands in combination with the other surveys mentioned above are sufficient to constrain the UV slope.

\subsection{Multiband Coverage and Depth}\label{sec:depth}
In total, we collect photometry in 25 bands from JWST NIRCam and MIRI, Roman WFI, Euclid, and Subaru HSC for this work. The 22 bands excluding MIRI are used for candidate selection, as described in Section~\ref{sec:sel}. The three additional MIRI bands used for further validation extend our wavelength coverage to 12.8\um, increasing the robustness of our LRD classification.

\begin{figure*}[!tp]
\centering\includegraphics[width=\textwidth]{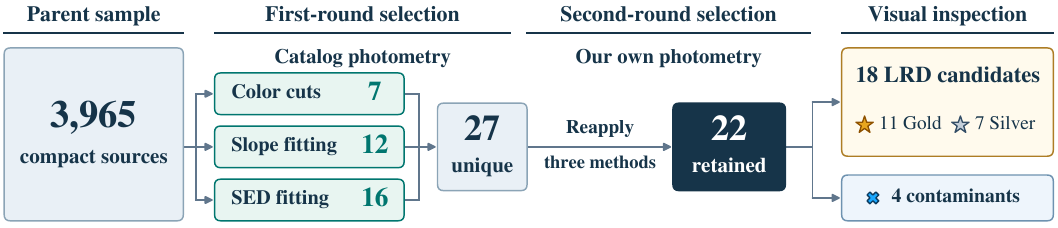}
\caption{Schematic of our two-round LRD selection and validation.\label{fig:workflow}}
\end{figure*}

Figure~\ref{fig:depth} shows the $5\sigma$ imaging depths in all 25 bands. The JWST NIRCam imaging is among the deepest, reaching approximately 27~AB mag, so we rely heavily on the JWST data during selection. For Roman, we show the expected depth of the combined exposures, although the initial WFI photometry relies on detections in the individual catalogs. F146 is the deepest Roman band in NEXUS, with a median $5\sigma$ depth of 27.31~AB mag. However, its broad passband (0.93--2.00\um\ at half maximum) can average over both sides of the Balmer break, making it more suitable for consistency checks. Nevertheless, the remaining Roman bands, especially F062, reach depths of approximately 25.5~AB mag and are valuable for our LRD search.

\section{Sample Selection}\label{sec:sel}
LRDs are characterized by their compact rest-frame optical morphology and distinctive continuum shapes. We therefore start with a parent sample of compact JWST NIRCam sources, as described in Section~\ref{sec:parent}.

The combination of a blue UV continuum and a red optical continuum gives rise to the characteristic V-shaped SED of LRDs. We adapt both the color and slope selections commonly used at high redshifts \citep{Labbe_2025_Vshape_UNCOVER,Kocevski_2025_Slope,ZhuangMingyang_2026_NEXUS_LRD,Pan2026NEXUSprism} to search for LRDs with a pronounced V shape at cosmic noon in Section~\ref{sec:color} and Section~\ref{sec:slope}. 

However, some LRDs with a strong Balmer break have only a mildly blue UV continuum, as in the case of The Cliff \citep{deGraaff_2025_Cliff}. These sources can be difficult to identify, particularly when the available filters poorly sample the continuum minimum. The extensive wavelength coverage in NEXUS allows us to make use of another characteristic of LRDs. In the composite spectrum of high-redshift NEXUS LRDs, the steep optical rise is followed by a turnover and a decline in $f_\lambda$ toward the rest-frame near-infrared \citep{deGraaff_2025,Pan2026NEXUSprism}. To identify LRDs with this laid-down S shape, we fit the multiband photometry with models based on observed LRD spectra in Section~\ref{sec:sed}.

We combine SED fitting with the color and slope selections to improve completeness while mitigating contamination. As summarized in Figure~\ref{fig:workflow}, we apply the three methods in two rounds of selection. In the first round, we use the available catalog photometry and identify 27 candidates that pass at least one of the three selections. In the second round, we repeat the three selections using the revised photometry of these candidates, as described in Section~\ref{sec:vi}. We finally retain 22 candidates for further validation, as described in Section~\ref{sec:valid}.

\subsection{The Compact NIRCam Parent Sample}\label{sec:parent}
We construct the parent sample using JWST NIRCam photometry alone. We first require a $\sn$ greater than 20 in F200W for a reliable size measurement, leaving 71,102 sources. At cosmic noon, F200W, F356W, and F444W probe the rest-frame optical and near-infrared emission of LRDs, where they should exhibit compact morphologies. We therefore examine the compactness of sources in these three bands. Following previous studies of high-redshift LRDs \citep{Labbe_2025_Vshape_UNCOVER,Pan2026NEXUSprism}, we define the compactness in band $b$ as
\begin{equation}
 C_b=\frac{f_b(0\farcs4)}{f_b(0\farcs2)},
\end{equation}
where $f_b(D)$ is the flux within a circular aperture of diameter $D$. More extended sources have larger values of $C_b$.

Although we combine the total fluxes from NEXUS DR1 and DR2 (Section~\ref{sec:jwst}), we measure $C_b$ separately in each catalog because the NEXUS DR1 and DR2 images are matched to different reference PSFs (F444W and F356W, respectively). We scale the DR2 $C_b$ values to match those of DR1 by multiplying them by 1.07 in F200W and 1.06 in F356W, derived from point sources common to both catalogs. We adopt the DR1 measurements whenever available. 

As shown in Figure~\ref{fig:compactness}, the point-source locus lies near $C_b=1.5$ in all three bands. Photometric uncertainties at the faint end and PSF variations contribute to the scatter. In addition, some spectroscopically confirmed LRDs at high redshifts lie above this locus, partly due to contributions from their host galaxies \citep{Pan2026NEXUSprism}. Following \citet{Pan2026NEXUSprism}, we thus adopt an initial compactness threshold of $C_b<1.70$ and apply it to F200W, F356W, and F444W. For F356W and F444W, we require both $C_b<1.70$ and $\sn\geq3$ wherever measurements are available. We examine the morphology of the red continuum in more detail in Section~\ref{sec:morph}.

These criteria yield a parent sample of 3,965 compact sources. Table~\ref{tab:parent} summarizes the number of sources remaining after each selection step. For the first round of LRD selection, we use the WFI catalog photometry where available.

\subsection{Color Selection of V-shaped SEDs}\label{sec:color}
As the Balmer break moves through the near-infrared bands from $z=1$ to 3, different combinations of filters are needed to identify the V shape across rest-frame UV-optical. We adopt two groups of color cuts targeting $1\leq z<2$ (group~A) and $2\leq z<3$ (group~B), respectively (Table~\ref{tab:cuts}). We apply both groups to every source without requiring a redshift estimate. A source must satisfy all cuts in at least one group, corresponding to the shaded regions in both panels of the same row in Figure~\ref{fig:selection}.

We require $\sn>3$ in each band used for a color. If the preferred band is missing or too faint, we use the suitable alternative in Table~\ref{tab:cuts}. We apply the same cuts to the substitute bands. Since F146 can span both sides of the Balmer break (Section~\ref{sec:depth}), we do not use it as a substitute for F150W.

\begin{deluxetable}{lr}[t!]
\tabletypesize{\footnotesize}
\setlength{\tabcolsep}{3pt}
\tablecaption{Parent Sample of Compact JWST Sources\label{tab:parent}}
\tablehead{\colhead{Selection Step} & \colhead{Remaining}}
\startdata
JWST NEXUS catalog & 247,375 \\
F200W $\sn>20$ & 71,102 \\
Compact in F200W & 4,569 \\
\parbox[t]{175pt}{\raggedright Parent sample (compact with $\sn\geq3$ in\newline F356W and F444W, where available)\strut\vspace{3pt}} & 3,965 \\
\enddata
\end{deluxetable}

\subsection{Slope Selection of V-shaped SEDs}\label{sec:slope}
Color selections based on specific filter pairs are sensitive to contamination from strong emission lines, the spectral diversity of LRDs, and variations in redshift. To mitigate these effects, we measure the continuum slopes with all available sampling bands to identify LRD candidates \citep{Kocevski_2025_Slope,Pan2026NEXUSprism}. For each source, we consider two fiducial redshifts, $z=1.5$ for group~A and $z=2.5$ for group~B, to determine which bands sample the UV and optical continua. For the UV slope fit, we use filters with rest-frame pivot wavelengths between 0.135 and 0.3646\um. For the optical fit, we start with F090W at $z=1.5$ and F115W at $z=2.5$ and include the redder bands out to rest-frame 0.8\um. The bands near the continuum minimum can enter both fits.

\begin{figure}[!t]
\centering\includegraphics[width=\columnwidth]{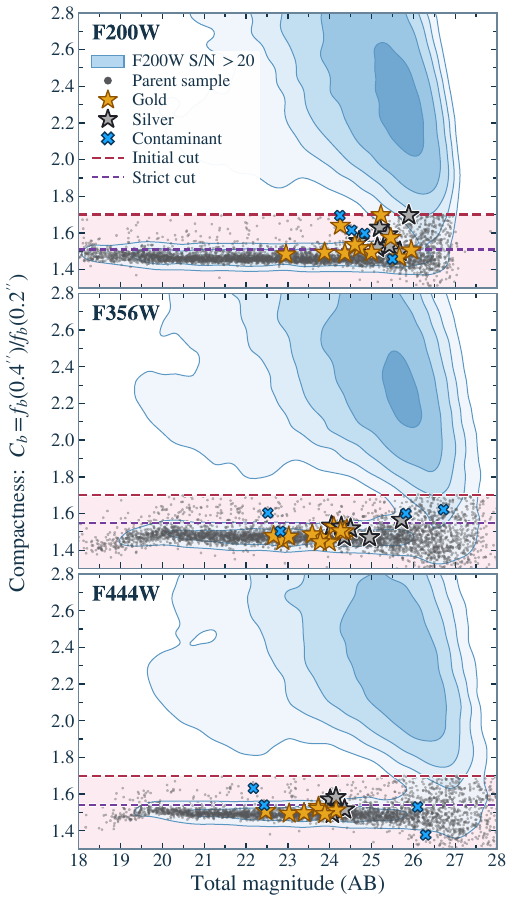}
\caption{NIRCam compactness versus total magnitude. Blue contours trace sources with F200W $\sn>20$ before size selection. Gray points show the parent sample. Each panel requires a valid $C_b$ and $\sn\geq3$ in that band. The red dashed line bounds the shaded region used for selection. Purple dashed lines mark the stricter limits used to classify the Gold sample (Section~\ref{sec:morph}). Gold and silver stars mark LRD candidates and blue crosses mark contaminants.\label{fig:compactness}}
\end{figure}

We fit a power law, $f_\lambda\propto\lambda^\beta$, to each part of the continuum. We use bands with $\sn>3$ and add a 10\% fractional uncertainty in quadrature to the photometric error. We iteratively reject the largest residual above $3\sigma$ as long as at least two bands remain in each fit. As shown in Figure~\ref{fig:slopes}, to select a source with a blue UV continuum and a significantly rising optical continuum, we require
\begin{equation}
 -2.8<\beta_{\rm UV}<-0.37,\qquad
 \beta_{\rm opt}>3\sigma_{\beta_{\rm opt}} .
\end{equation}
We also require the two power laws to agree in flux density to within a factor of two at the Balmer limit. This rejects pairs of slopes that imply a large discontinuity near the continuum minimum.

\begin{deluxetable}{lcc}[!tp]
\tablewidth{\columnwidth}
\setlength{\tabcolsep}{15pt}
\renewcommand{\arraystretch}{1.22}
\tablecaption{Color Selection Criteria\label{tab:cuts}}
\tablehead{\colhead{Color} & \colhead{Group A} & \colhead{Group B} \\
\colhead{(AB mag)} & \colhead{$1\leq z<2$} & \colhead{$2\leq z<3$}}
\startdata
F062 $-$ F090W & $\leq1.1$ & $\leq1.1$ \\
F090W $-$ F115W & $\geq0.7$ & \nodata \\
F115W $-$ F150W & $\geq0.5$ & $\geq0.7$ \\
F062 $-$ F115W & \nodata & $\leq1.2$ \\
F115W $-$ F200W & \nodata & $\geq1.2$ \\
\enddata
\tablecomments{A source must meet all cuts in either column. If a band is missing or has $\sn\leq3$, we use the first alternative with $\sn>3$ in the order listed for F062 ($r$, VIS), F090W (F087, $z$, $Y$), F115W (F106, F129, $Y$), and F150W (F158, $J$). F200W has no substitute.}
\end{deluxetable}

\subsection{SED Fitting for the Laid-down S Shape}\label{sec:sed}
The color and slope selections described above primarily capture the V-shaped continuum around the Balmer limit. We introduce the third method used in this work, SED fitting, to constrain the full laid-down S shape of the SED, including the turnover toward the rest-frame near-infrared \citep{deGraaff_2025,Pan2026NEXUSprism}.

We assume that LRDs at cosmic noon have continuum SED shapes similar to those of high-redshift LRDs. We collect 83 observed spectra of LRDs with a pronounced optical rise at $3.11<z<9.30$, including 21 from NEXUS \citep{Pan2026NEXUSprism} and 62 from \citet{deGraaff_2025}. The observed LRD spectra have different rest-frame wavelength coverage, making it difficult to compare the goodness of fit across different templates. To ensure common wavelength coverage and allow for greater spectral diversity, we first fit the continuum of each observed LRD spectrum and characterize the distribution of emission-line equivalent widths (EWs) in the sample. We then combine the fitted continuum shape with different sets of emission-line EWs to construct our SED template library.

Figure~\ref{fig:sedfit}a illustrates how we model the observed spectra. We model the continuum with a power law blueward of the Balmer limit and a modified blackbody, $f_\lambda\propto\lambda^{-\beta_{\rm d}}B_\lambda(T)$, redward of it. We allow $T$ to range from 2000 to 8000~K and $\beta_{\rm d}$ from $-2.8$ to 4.5. To allow for LRDs with similar continua but different line strengths that will skew the broad-band photometry, we divide the spectra into thirds by \ha\ EW and subdivide each third into three groups by \oiii\ EW. We adopt the median EWs in each group and assume Gaussian line profiles with FWHMs of 2000~km~s$^{-1}$ for the Balmer lines and 300~km~s$^{-1}$ for the \oiii\ doublet. Combining the 83 fitted continua with the nine sets of emission-line EWs yields 747 SED templates spanning rest-frame 0.128--2\um.

\begin{figure}[!t]
\centering\includegraphics[width=\columnwidth]{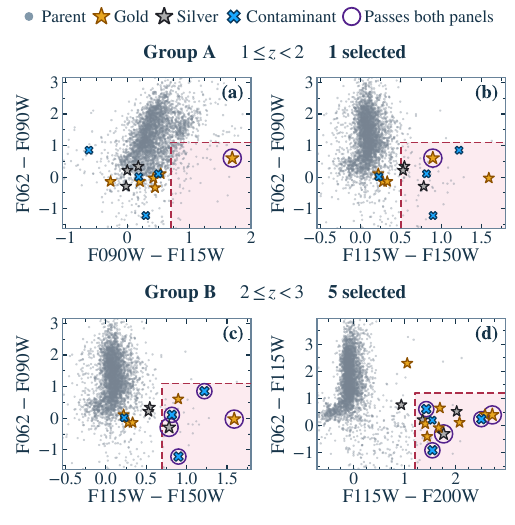}
\caption{Color selection of LRDs at $1\leq z<3$. Purple circles mark sources that fall within the shaded regions in both panels of the same row. Axis labels indicate the preferred filters (Table~\ref{tab:cuts}). Here and in Figures~\ref{fig:slopes} and \ref{fig:sedfit}, we use revised photometry for the 27 initial candidates and catalog photometry for the remaining parent sources. Symbols follow Figure~\ref{fig:compactness}.\label{fig:selection}}
\end{figure}

After constructing this template library of continuum models with emission-line contributions derived from observed spectra, we fit the photometry of each source over a redshift grid of $1\leq z_{\rm fit}\leq3$ in steps of 0.01. We add 10\% of each measured flux in quadrature to its uncertainty. We require at least two detections ($\sn>3$) on each side of the Balmer limit, allowing the band closest to the limit to count toward both sides.

We select a source if at least one model at a trial redshift satisfies these sampling requirements and yields
\begin{equation}
 \chi^2_r=\frac{\chi^2}{N_{\rm band}-2}<1.5 .
\end{equation}
Here $N_{\rm band}$ is the number of fitted bands, and the two free parameters are the normalization and redshift. Figure~\ref{fig:sedfit}b shows the minimum $\chi^2_r$ and the corresponding $z_{\rm fit}$. We determine the adopted redshifts separately in Section~\ref{sec:valid}.

We note that MIRI photometry is not used during the candidate selection phase. In addition to the limited MIRI coverage, most of the templates would require extrapolation to the wavelengths probed by MIRI. Given the diversity of LRDs in the mid-infrared, adopting a common extrapolation could cause us to miss some LRDs. We include MIRI where available during validation (Section~\ref{sec:fits}).

\begin{figure}[!t]
\centering
\includegraphics[width=\columnwidth]{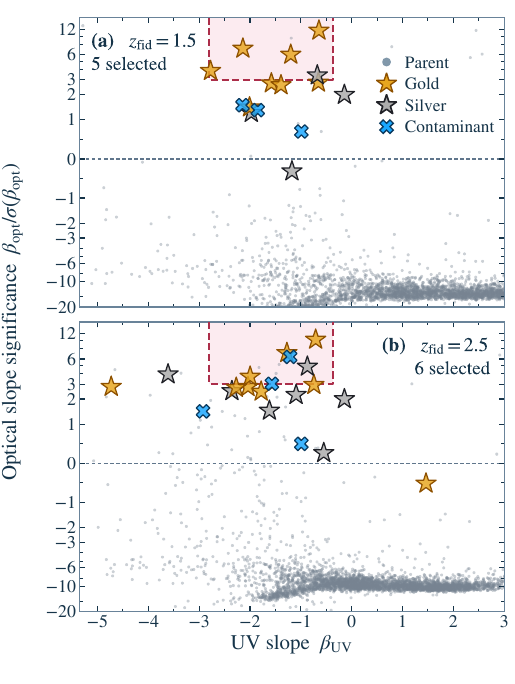}
\caption{Slope selection at fiducial redshifts of (a) $z=1.5$ and (b) $z=2.5$. The shaded regions require a blue UV slope and an optical slope more than $3\sigma$ above zero. The counts also require agreement within a factor of two in fitted flux density at the Balmer limit. Four sources qualify at both redshifts. The vertical scale is linear between $-1$ and 1 and logarithmic elsewhere. Photometry and symbols follow Figure~\ref{fig:selection}.\label{fig:slopes}}
\end{figure}

\begin{figure}[!t]
\centering
\includegraphics[width=\columnwidth]{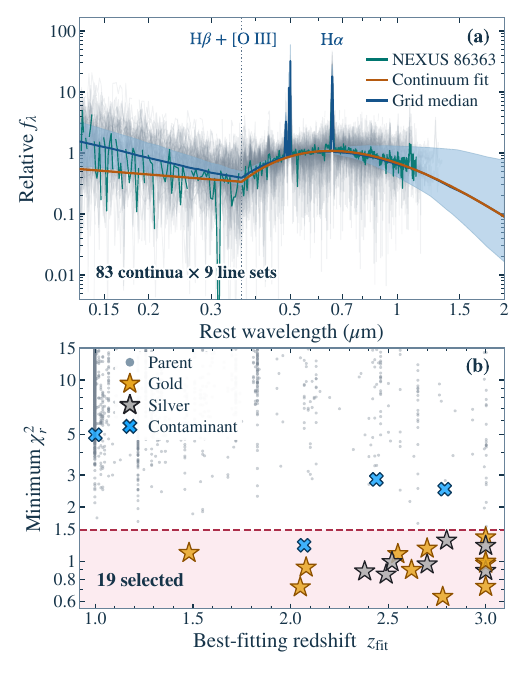}
\caption{SED fitting for LRD selection. (a) The 83 input spectra (gray) and an example continuum fit (NEXUS 86363), normalized at rest 0.55\um. The blue curve and band show the median and central 68\% of the 747 models. (b) Minimum $\chi^2_r$ and corresponding trial redshift for the search without MIRI. The 19 sources in the shaded region pass the SED test. Table~\ref{tab:vi} gives the redshifts adopted after visual inspection. Photometry and symbols follow Figure~\ref{fig:selection}.\label{fig:sedfit}}
\end{figure}

\begin{deluxetable*}{crrrrrcccccccc}[!tp]
\tabletypesize{\scriptsize}
\setlength{\tabcolsep}{1.6pt}
\tablecaption{LRD Candidates and Contaminants after the Second Round of Selection\label{tab:vi}}
\tablehead{\colhead{ID} & \colhead{NEXUS} & \colhead{R.A.} & \colhead{Decl.} & \colhead{$z$} & \colhead{F200W} & \multicolumn{3}{c}{Selection Method} & \colhead{Compactness} & \colhead{Redshift} & \colhead{Broad} & \colhead{F1000W} & \colhead{Class} \\
\cline{7-9}
\colhead{} & \colhead{ID} & \colhead{(deg)} & \colhead{(deg)} & \colhead{} & \colhead{(AB mag)} & \colhead{Color} & \colhead{Slope} & \colhead{SED} & \colhead{} & \colhead{Type} & \colhead{Line} & \colhead{vs.\ Fit} & \colhead{}}
\startdata
\multicolumn{14}{c}{LRD Candidates (18)} \\
\tableline
\src{157101} & 157101 & 268.356280 & $+65.316020$ & 1.469 & 23.88 & $\circ$ & $\circ$ & $\circ$ & Compact & spec-$z$ & \ha & No excess & Gold LRD \\
\src{184890} & 184890 & 268.514286 & $+65.338560$ & 2.030 & 22.96 & $\circ$ & $\circ$ & $\circ$ & Compact & spec-$z$ & \nodata & No coverage & Gold LRD \\
\src{307317} & 307317 & 268.373522 & $+65.015254$ & 2.440 & 24.36 & $\times$ & $\circ$ & $\circ$ & Compact & spec-$z$ & \nodata & No excess & Gold LRD \\
\src{25587} & 25587 & 268.626039 & $+65.087859$ & 2.485 & 25.19 & $\circ$ & $\times$ & $\circ$ & Marginally resolved & spec-$z$ & \nodata & No coverage & Silver LRD \\
\src{155221} & 155221 & 268.571336 & $+65.308572$ & 2.498 & 25.14 & $\times$ & $\times$ & $\circ$ & Compact & spec-$z$ & \nodata & Excess & Silver LRD \\
\src{341132} & 341132 & 267.981803 & $+65.159505$ & 2.780 & 25.22 & $\times$ & $\times$ & $\circ$ & Compact & spec-$z$ & \nodata & No excess & Gold LRD \\
\src{336579} & 336579 & 268.156130 & $+65.179436$ & 2.822 & 24.26 & $\times$ & $\times$ & $\circ$ & Compact & spec-$z$ & \nodata & No excess & Gold LRD \\
\src{310908} & 310908 & 268.496008 & $+64.986410$ & 2.865 & 25.89 & $\times$ & $\times$ & $\circ$ & Marginally resolved & spec-$z^{*}$ & \nodata & No coverage & Silver LRD \\
\src{344699} & 344699 & 268.879233 & $+65.243785$ & 2.903 & 25.68 & $\times$ & $\times$ & $\circ$ & Compact & spec-$z$ & \nodata & Excess & Silver LRD \\
\src{170518} & 170518 & 268.274872 & $+65.312378$ & 3.040 & 25.43 & $\times$ & $\times$ & $\circ$ & Compact & spec-$z^{*}$ & \nodata & No coverage & Silver LRD \\
\src{357640} & 357640 & 268.356781 & $+65.368549$ & 3.057 & 25.00 & $\times$ & $\times$ & $\circ$ & Compact & spec-$z$ & \nodata & No excess & Gold LRD \\
\src{10345} & 10345 & 268.115390 & $+65.043457$ & 3.13 & 24.70 & $\times$ & $\circ$ & $\circ$ & Marginally resolved & photo-$z$ & \nodata & No coverage & Silver LRD \\
\src{125624} & 125624 & 268.844725 & $+65.325045$ & 3.44 & 25.39 & $\times$ & $\times$ & $\circ$ & Compact & photo-$z$ & \nodata & No excess & Silver LRD \\
\src{90371} & 90371 & 268.484841 & $+65.207206$ & 3.571 & 25.46 & $\times$ & $\times$ & $\circ$ & Compact & spec-$z$ & \ha & No excess & Gold LRD \\
\src{60322} & 60322 & 268.112641 & $+65.153088$ & 3.574 & 24.72 & $\times$ & $\times$ & $\circ$ & Compact & spec-$z$ & \ha & No coverage & Gold LRD \\
\src{163414} & 163414 & 268.329483 & $+65.277472$ & 3.612 & 25.67 & $\times$ & $\times$ & $\circ$ & Compact & spec-$z$ & \nodata & No excess & Gold LRD \\
\src{182257} & 182257 & 268.704585 & $+65.332871$ & 3.633 & 25.95 & $\times$ & $\times$ & $\circ$ & Compact & spec-$z$ & \ha & No coverage & Gold LRD \\
\src{174390} & 174390 & 268.058737 & $+65.330093$ & 3.783 & 24.60 & $\times$ & $\circ$ & $\circ$ & Compact & spec-$z$ & \nodata & No coverage & Gold LRD \\
\tableline
\multicolumn{14}{c}{Contaminants (4)} \\
\tableline
\src{149911} & 149911 & 268.511354 & $+65.270605$ & 1.799 & 24.52 & $\circ$ & $\times$ & $\times$ & Marginally resolved & spec-$z$ & \nodata & \nodata & Reddened AGN \\
\src{6549} & 6549 & 268.247260 & $+65.055319$ & 2.621 & 25.50 & $\circ$ & $\times$ & $\times$ & Marginally resolved & spec-$z$ & \nodata & \nodata & ELG \\
\src{158640} & 158640 & 268.305530 & $+65.330452$ & 3.198 & 24.84 & $\times$ & $\circ$ & $\times$ & Marginally resolved & spec-$z$ & \nodata & \nodata & ELG \\
\src{49752} & 49752 & 268.193463 & $+65.115196$ & 3.804 & 24.24 & $\circ$ & $\circ$ & $\circ$ & Marginally resolved & spec-$z$ & \ha & \nodata & Reddened AGN \\
\enddata
\tablecomments{Coordinates are J2000. Circles and crosses indicate whether a source passes or fails each selection method in the second round, respectively. Asterisks flag tentative spectroscopic redshifts. Compactness refers to the stricter criteria in Section~\ref{sec:morph}. Broad lines are listed where identified. An F1000W excess denotes a measured flux at least $2\sigma$ above the best-fitting LRD model including MIRI (Section~\ref{sec:fits}).}
\end{deluxetable*}

\subsection{Revised Photometry and Candidate Reselection}\label{sec:vi}
The first round of selection yields 7 candidates from the color cuts, 12 from the continuum slope cuts, and 16 from SED fitting. Accounting for the overlap among the three methods, we obtain 27 distinct candidates. 

The Roman catalog photometry can be affected by anomalous pixels in individual exposures. In addition, some candidates are too faint to be detected in individual visits and therefore have no Level-4 catalog photometry. To obtain more reliable and deeper photometry for each of the 27 candidates, we construct a local mosaic in each WFI band by combining Level-3 images from all usable visits. After local background subtraction, we detect and deblend sources with \texttt{romancal} and measure their Kron fluxes with \texttt{Photutils} on each WFI band. When a reliable Kron measurement is unavailable, we perform forced photometry at the NIRCam position using a circular aperture whose diameter is estimated from the nearest bands with reliable Kron measurements. We estimate the background noise using nearby blank apertures of the same size and shape.

We visually inspect some individual Roman WFI images and mask anomalously bright pixels or exclude affected exposures where necessary. For example, the F184 flux of \src{25587} decreases from an abnormal 7940~nJy in the coadded catalog to 276~nJy in our mosaic photometry. We also visually inspect some Euclid and HSC images and remeasure the photometry where catalog measurements are missing due to faintness or appear unreliable. For example, we remeasure the Euclid $Y$ and $J$ fluxes of \src{10345} after subtracting the modeled light of neighboring sources. For \src{157101}, which has no counterpart in the HEROES catalog, we perform forced photometry on the HSC $grizy$ images at the NIRCam position and apply aperture corrections using the local stellar PSF.

We repeat the three methods using the revised photometry as the second round of selection. Six candidates pass the color cuts, seven pass the slope cuts, and 19 pass the SED fitting criterion. We retain 22 distinct candidates for further validation in Section~\ref{sec:valid}. Five of the original 27 candidates no longer pass any of the three selections in this round, owing to the additional photometric constraints from the stacked Roman mosaics.

\section{Results}\label{sec:results}

\begin{figure*}[!t]
\centering
\includegraphics[width=\textwidth]{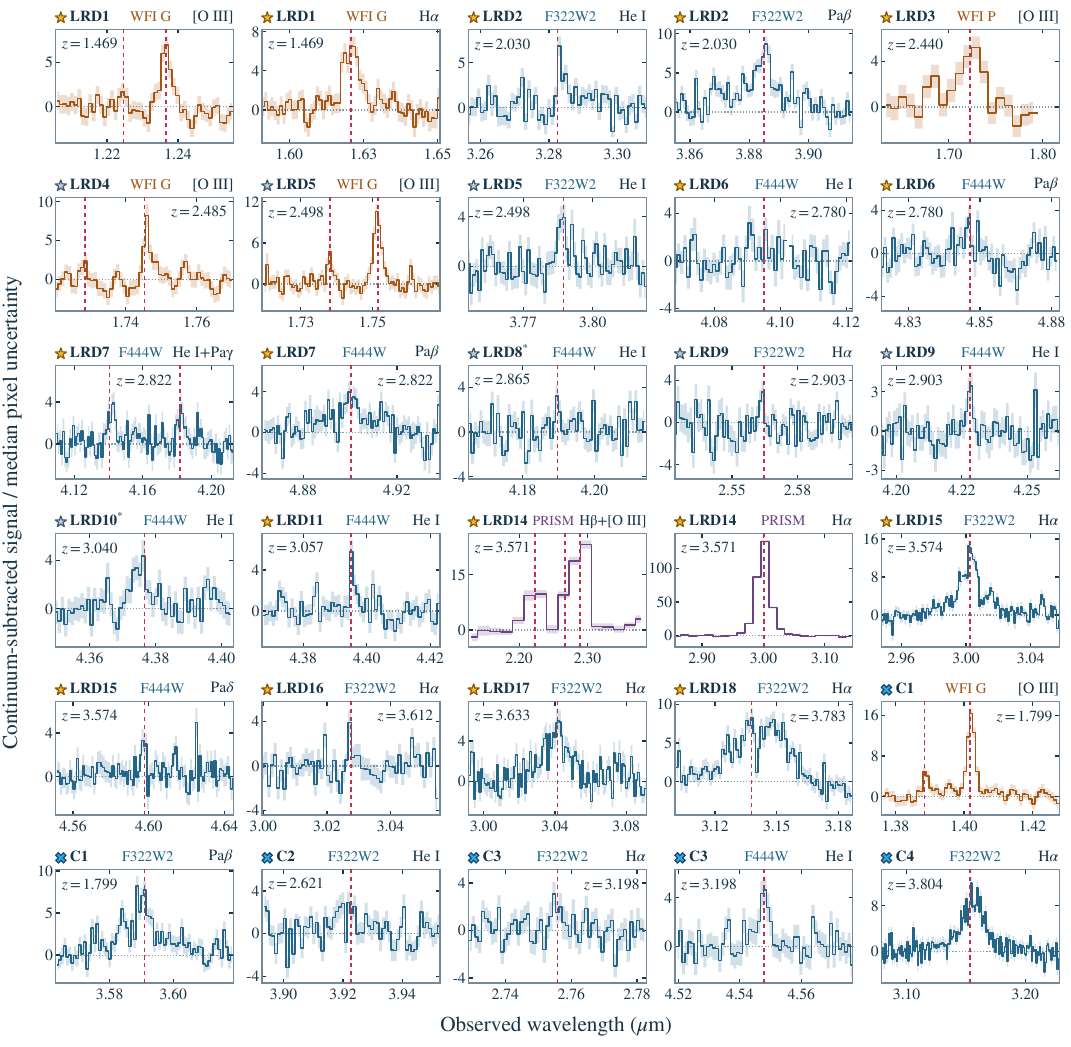}
\caption{Emission-line spectra of 16 LRD candidates and four likely contaminants with spectroscopic redshifts. Red dashed lines mark the expected line positions at the adopted redshifts. Shading indicates $1\sigma$ uncertainties. Asterisks flag tentative redshifts. WFI G and P denote the Roman grism and prism, respectively. F322W2 and F444W denote NIRCam WFSS, and PRISM denotes NIRSpec PRISM. \label{fig:lines}}
\end{figure*}

\subsection{Candidate Validation and Classification}\label{sec:valid}
We visually inspect the multiband SEDs and available spectra of each of the 22 candidates retained after the second round of selection. We assess their redshifts, the compactness of their red continua, and the presence of broad emission lines. We include available MIRI photometry in SED fitting to help distinguish LRDs from dust-reddened AGNs. We also examine whether strong emission lines from emission-line galaxies (ELGs) can mimic the broadband colors of LRDs. Among the surviving 22 candidates, we identify 18 LRD candidates based on the combined evidence. We classify the remaining four sources as likely contaminants, including ELGs and dust-reddened AGNs. Table~\ref{tab:vi} lists the classification and properties of 22 candidates.

\subsubsection{Visual Inspection and Redshift Determination}\label{sec:vi_redshift}
For each proposed emission-line identification, we examine whether the inferred redshift is consistent with the location of the Balmer break and other spectral features expected within the observed wavelength range. The Roman and JWST spectra complement each other in determining the redshifts of our candidates at cosmic noon. For example, the \oiii\ doublet in the Roman grism spectrum and He\,\textsc{i} $\lambda10830$ in the NIRCam WFSS spectrum of \src{155221} both give $z=2.498$. 

We obtain spectroscopic redshift estimates for 20 of the 22 candidates (Table~\ref{tab:vi}). Among these 20 candidates, we flag the redshifts of two candidates, \src{310908} and \src{170518}, as tentative because each relies on a single weak feature identified as He\,\textsc{i} $\lambda10830$. For the remaining two candidates, \src{10345} and \src{125624}, we find no secure emission-line identification and thus estimate their photometric redshifts in Section~\ref{sec:fits}. Figure~\ref{fig:lines} shows the emission lines used to determine the spectroscopic redshifts of 16 LRD candidates and four likely contaminants.

\begin{figure*}[!ht]
\centering
\includegraphics[width=\textwidth]{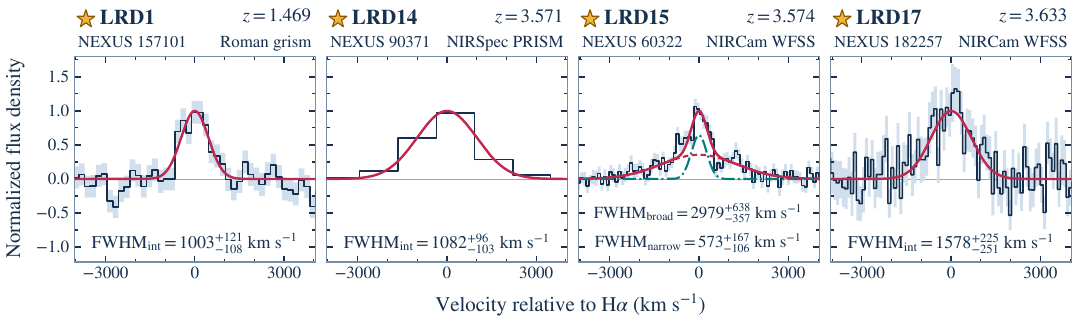}
\caption{Continuum-subtracted \ha\ profiles of the four LRD candidates with possible broad line detection. Dark blue steps and shading show the observed spectra and $1\sigma$ uncertainties. Red curves show the best-fitting models. For \src{60322}, the red dashed and teal dash-dotted curves show the broad and narrow components, respectively. The labeled FWHMs are corrected for instrumental broadening.\label{fig:broadlines}}
\end{figure*}

\subsubsection{Morphology of the Red Continuum}\label{sec:morph}

All 22 candidates already satisfy the initial compactness criterion adopted from high-redshift LRD works \citep[e.g.,][]{Pan2026NEXUSprism}, as described in Section~\ref{sec:parent}. To construct a higher-confidence Gold sample, we revisit their morphologies using a stricter compactness criterion to assess whether their red continua are consistent with unresolved sources.

In each band, we use sources in the parent sample with magnitudes between 20 and 24 and $C_b$ within 0.09 of the distribution peak to define the point-source locus. After iterative $3\sigma$ clipping, we adopt the median plus three standard deviations as the upper limit for an unresolved source. We round the limits to 1.51 in F200W, 1.55 in F356W, and 1.54 in F444W (purple dashed lines in Figure~\ref{fig:compactness}).

For candidates at $z<2$, we assess the morphology of the red continuum in F200W, F356W and, where available, F444W. At higher redshifts, F200W samples bluer rest-frame wavelengths, where the host can contribute a larger fraction of the observed light. We therefore do not impose the strict compactness criterion in F200W at $z\geq2$.

Fifteen of the 22 candidates satisfy the stricter compactness criteria. Since some LRDs may have detectable host galaxies \citep{Akins_2025_Cosmos_Red,ZhangExtended}, the marginally resolved morphologies of the remaining seven candidates do not rule out the possibility that they are genuine LRDs. We just exclude them from our highest-confidence Gold sample.

\subsubsection{Broad \ha\ Emission}\label{sec:broadlines}

Among the 22 candidates, five have \ha\ coverage and sufficient S/N in the spectra for the identification of possible broad \ha\ emission. Given the limited wavelength coverage, spectral resolution, and sensitivity of the available spectra, the remaining candidates may still contain broad Balmer lines to be confirmed spectroscopically as broad-line LRDs.

We fit \ha\ with a single or double Gaussian and the local continuum with a power law. We adopt the double-Gaussian model if the Bayesian information criterion (BIC) decreases by more than 10. For the low-resolution NIRSpec PRISM spectrum, we adopt a single Gaussian. We correct the FWHMs for instrumental broadening in quadrature and estimate their uncertainties using 5,000 Monte Carlo realizations.

Figure~\ref{fig:broadlines} shows the \ha\ profiles of four LRD candidates. Only \src{60322} favors a double-Gaussian model ($\Delta\mathrm{BIC}=28.7$), with a broad-component FWHM of $2979^{+638}_{-357}$~km~s$^{-1}$. The other three sources have single-Gaussian FWHMs of $\sim1000$--1600~km~s$^{-1}$, although spatial broadening in the slitless spectra and large instrumental broadening for NIRSpec PRISM may overestimate the inferred line widths. All four candidates are classified as Gold candidates. We discuss their classification in detail in Section~\ref{sec:classes}. Of the remaining 14 LRD candidates, 11 lack usable \ha\ coverage. Two candidates, \src{344699} and \src{163414}, show weak \ha\ emission ($3<\sn<5$), insufficient for reliable broad-line identification. Although \src{174390} shows a stronger emission feature ($\sn>5$), there exists possible contamination as shown in Figure~\ref{fig:lines}.

The possible contaminant, \src{49752}, shows broad \ha\ emission with an instrument-corrected FWHM of $2051^{+39}_{-594}$~km~s$^{-1}$ (Figure~\ref{fig:lines}), supporting the presence of an AGN. We discuss its classification in Section~\ref{sec:fits}.

\subsubsection{SED Fitting and Identification of Contaminants}\label{sec:fits}

To estimate the optical luminosities and the expected mid-infrared fluxes, we return to the 83 observed LRD spectra used to construct the selection grid (Section~\ref{sec:sed}). We now retain the emission lines of each spectrum and include the available MIRI photometry. We extend each spectrum to 4\um\ using the composite of \citet{JiLRD26}. 

For the 20 candidates with spectroscopic redshifts, we fix the redshift to the value in Table~\ref{tab:vi}. We integrate each spectrum through the filters and fit a positive normalization with the same 10\% uncertainty term as in the selection. For \src{10345} and \src{125624} without spectroscopic redshift, we vary the redshift from 1 to 4.5 in steps of 0.01. Assuming both sources are LRDs, we obtain $z_{\rm phot}=3.13$ and 3.44, respectively. For each LRD candidate, we use the continuum of the best-fitting spectrum to estimate the absolute AB magnitude at rest-frame 5500~\AA, $M_{5500}$. 

The SED fitting results suggest that 18 candidates are possible LRDs, as shown in Figure~\ref{fig:cutouts}. We discuss the details of the LRD sample in Section~\ref{sec:classes}. Ten of our LRD candidates have F1000W coverage. We flag an excess in Table~\ref{tab:vi} if the measured F1000W flux density is at least $2\sigma$ above that of the best-fitting LRD spectrum, including the 10\% uncertainty term in $\sigma$. Only \src{155221} and \src{344699} meet this criterion, with excesses of $2.74\sigma$ and $2.89\sigma$, respectively. We discuss the nature of these two sources in Section~\ref{sec:ir}.

The remaining four contaminants are more likely two ELGs and two dust-reddened AGNs, as shown in Figure~\ref{fig:others}. We fit the photometry of the four objects at their adopted redshifts with CIGALE \citep{Boquien19CIGALE,Yang22CIGALE}. We include the same 10\% uncertainty term as for the LRD fits. We adopt delayed star formation histories and include stellar and nebular emission, dust attenuation, and reradiation by dust \citep{Bruzual_Charlot_2003,Calzetti00SED,Dale14SED}. For the two likely AGNs, we also include emission from a SKIRTOR torus and polar dust \citep{Stalevski16}.

For both ELGs, \src{6549} at $z=2.621$ and \src{158640} at $z=3.198$, \hb\ and the \oiii\ doublet fall in F200W. To estimate their contribution, we replace the attenuated nebular spectrum within 15~\AA\ of each rest-frame line center with a linear continuum. The model F200W fluxes decrease by 54\% and 83\%, respectively, corresponding to 0.85 and 1.94~mag. Much of the apparent optical rise in both sources can thus be attributed to line emission. The decline in flux density from F200W to F356W also favors the ELG interpretation, consistent with their failure to satisfy the SED fitting criterion. In addition, their F356W compactness values are close to the upper limit of our initial compactness criterion, as shown in Figure~\ref{fig:compactness}.

For the two likely dust-reddened AGNs, strong evidence comes from MIRI. In \src{149911}, $\nu f_\nu$ continues to rise through F1280W. The other source, \src{49752}, passes all three photometric selections and shows probable broad \ha\ with an instrument-corrected FWHM of $2051^{+39}_{-594}$~km~s$^{-1}$ (Figure~\ref{fig:lines}), supporting the presence of an AGN. Its marginally resolved emission and steep infrared rise favor a dust-reddened AGN with a host galaxy. In this case, the clearest distinction between an LRD and a dust-reddened AGN comes from rest-frame mid-infrared emission. We revisit the contamination from dust-reddened AGN in Section~\ref{sec:ir}.

\begin{figure*}[p]
\centering
\includegraphics[width=\textwidth]{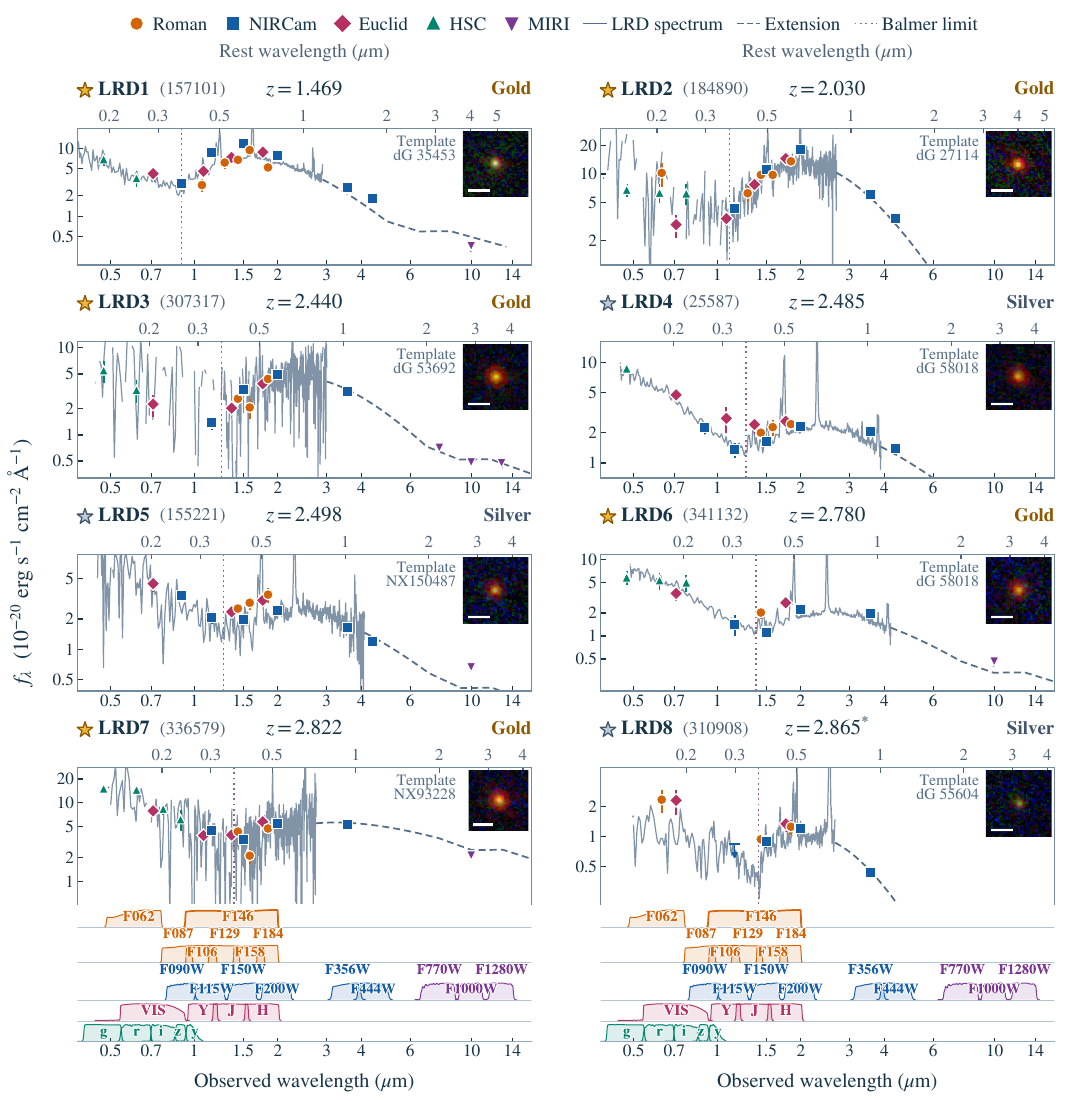}
\caption{SEDs of the 18 LRD candidates in redshift order. Asterisks flag tentative redshifts. Circles, squares, diamonds, upward triangles, and downward triangles indicate Roman, NIRCam, Euclid, HSC, and MIRI detections at $\sn\geq3$, respectively. Arrows show $2\sigma$ upper limits for weaker JWST measurements. Transmission curves for all 25 filters appear below each column. Solid curves show LRD spectra from \citet{deGraaff_2025} (dG) or \citet{Pan2026NEXUSprism} (NX), chosen to illustrate the optical rise and turnover in $f_\lambda$ at the adopted redshift. For \src{90371} we show its own PRISM spectrum in pink. Dashed curves show the fitted continuum in gaps and the extension from \citet{JiLRD26} beyond rest 2\um. Dotted lines mark the Balmer limit. The $1\farcs53$ NIRCam insets use F356W, F200W, and F115W as red, green, and blue, switching to F200W, F150W, and F115W at $z<2.2$. White bars span $0\farcs5$.\label{fig:cutouts}}
\end{figure*}

\begin{figure*}[p]
\centering
\includegraphics[width=\textwidth]{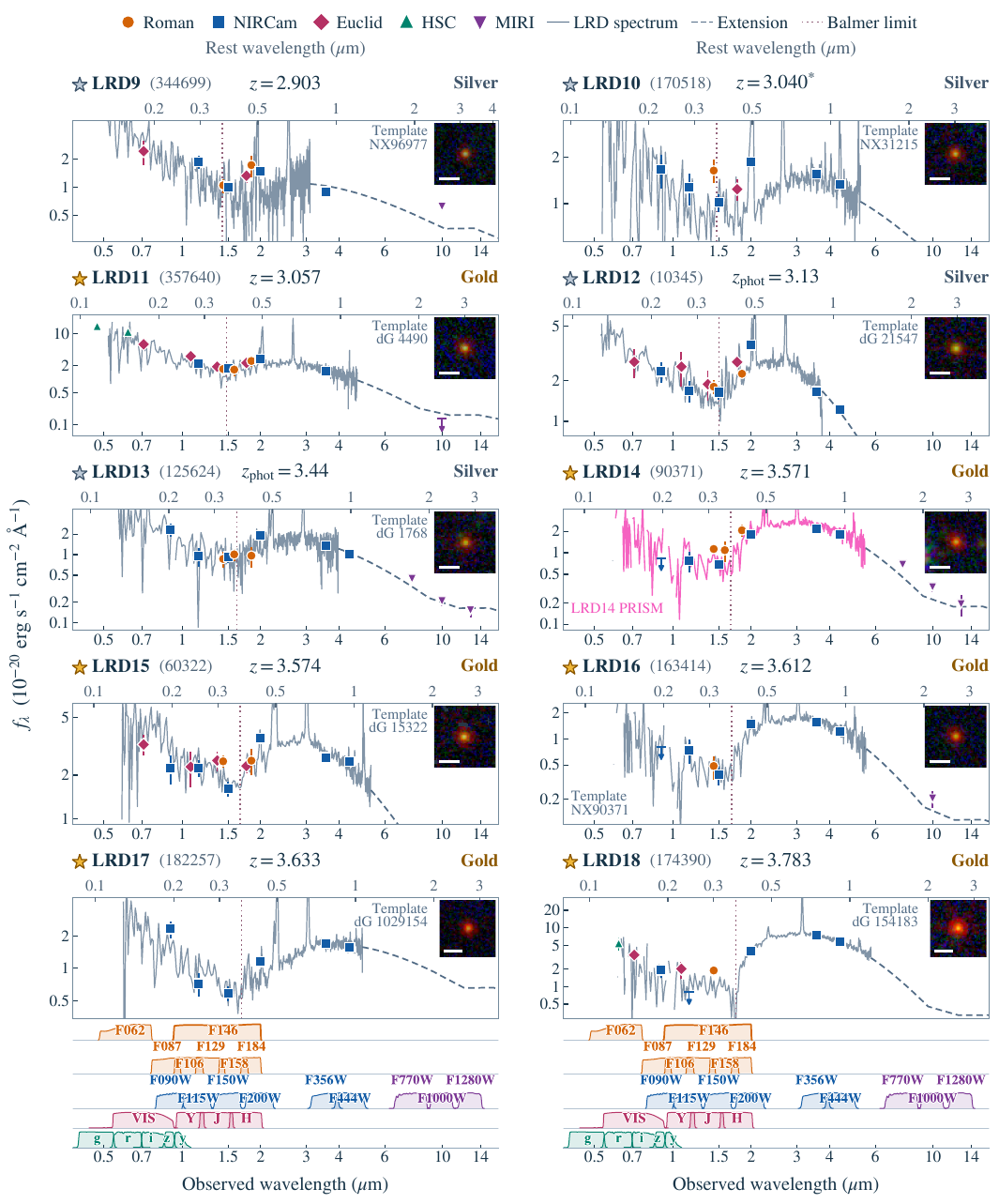}
\addtocounter{figure}{-1}
\renewcommand{\theHfigure}{continued.\arabic{figure}}
\caption{(Continued.) SEDs of \src{344699}--\src{174390}. Symbols and curves follow the first page.}
\end{figure*}

\begin{figure*}[!ht]
\centering\includegraphics[width=\textwidth]{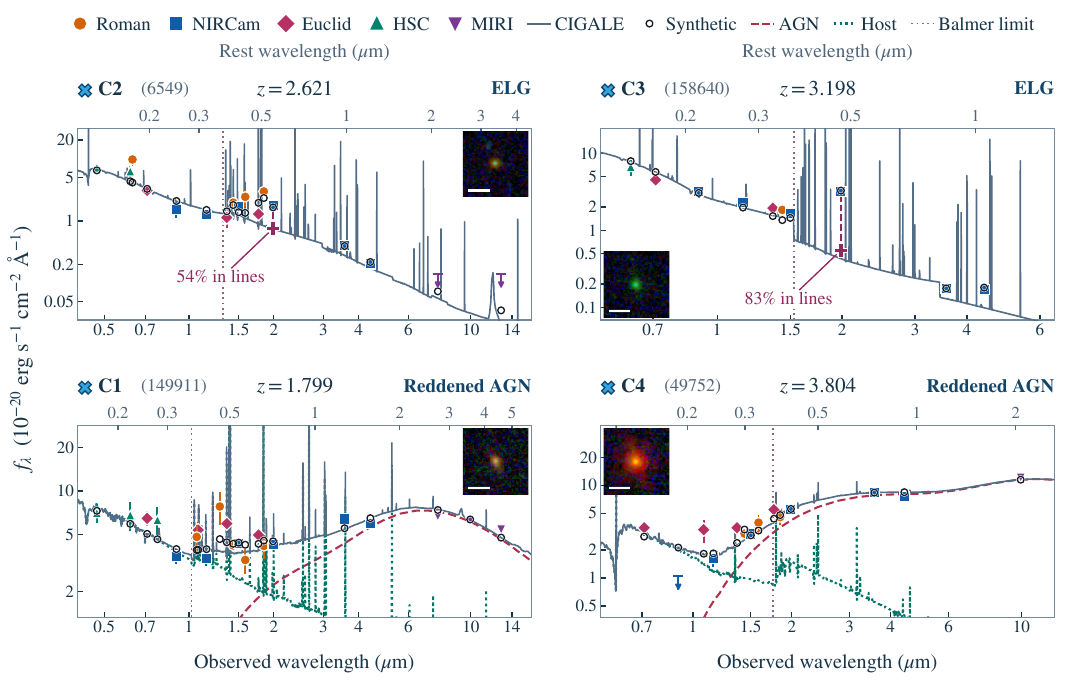}
\caption{CIGALE fits at the adopted redshifts of two likely ELGs (top) and two dust-reddened AGNs (bottom). Solid curves show the total model and open black circles its synthetic photometry. Magenta plus signs show the model F200W flux after removal of \hb\ and \oiii. Percentages give the contribution of these lines to F200W. In the lower panels dashed and dotted curves show the AGN and host contributions. Vertical dotted lines mark the Balmer limit. Photometry and insets follow Figure~\ref{fig:cutouts}.\label{fig:others}}
\end{figure*}

\subsubsection{Gold and Silver LRD samples}\label{sec:classes}
We divide the 18 LRD candidates into 11 Gold and seven Silver candidates based on the combined evidence from their SEDs, morphologies, and spectra. Figure~\ref{fig:cutouts} shows their SEDs and RGB images in order of increasing redshift.

The Gold sample comprises our highest-confidence LRD candidates. All 11 have reliable spectroscopic redshifts, satisfy the stricter compactness criteria, and show no significant mid-infrared excess where MIRI photometry is available. Four of them show evidence of broad \ha\ emission (Section~\ref{sec:broadlines}).
 
The Silver sample does not meet all the criteria used for the Gold sample. Among the seven Silver candidates, \src{310908} and \src{170518} have tentative spectroscopic redshifts. \src{10345} and \src{125624} have only photometric redshifts. Three candidates, \src{25587}, \src{310908}, and \src{10345}, are marginally resolved according to our stricter compactness criteria. The remaining two candidates, \src{155221} and \src{344699}, have reliable spectroscopic redshifts and satisfy the stricter compactness criteria but show possible mid-infrared excesses (Section~\ref{sec:ir}).

Nine of the 18 LRD candidates lie at cosmic noon ($1<z<3$), including five Gold and four Silver candidates. All nine have spectroscopic redshift estimates. The other nine candidates lie at $3<z<4$, although our SED selection extends only to $z_{\rm fit}=3$. A broad filter straddling the Balmer break can produce similar colors over a range of redshifts. For example, \src{90371} passes the SED selection at $z_{\rm fit}=2.78$, while \hb, \oiii, and \ha\ in its NIRSpec PRISM spectrum place it at $z=3.571$.

\subsection{Performance of the Three Selection Methods}\label{sec:sedperformance}
With the revised photometry, SED fitting selects all 18 LRD candidates, including 12 that pass neither the color nor the slope cuts (Table~\ref{tab:vi}). Five of these 12 are at cosmic noon. Only one of the 19 sources selected by SED fitting, \src{49752}, is a likely contaminant. For comparison, we classify three of the six color-selected sources and five of the seven slope-selected sources as LRD candidates.

The advantage of fitting the full SED is particularly clear for \src{336579}. At $z=2.822$, the Balmer limit falls at 1.39\um, within F150W. Although $\mathrm{F115W}-\mathrm{F200W}=1.40$~mag, the color $\mathrm{F115W}-\mathrm{F150W}$ is only 0.28~mag (Figure~\ref{fig:selection}c,d). Four candidates at cosmic noon fall short of the group~B cut of 0.7~mag in this color. Two others, \src{307317} and \src{310908}, lack a $>3\sigma$ detection in F090W or any of its substitutes. In both situations, SED fitting can still identify the optical rise and the turnover at longer wavelengths.

With catalog photometry alone, however, SED fitting selects only 13 of the 18 LRD candidates. Since we perform our own photometry on Roman mosaics only for the initially selected candidates, we would have missed the other five, including \src{157101} and \src{25587} at cosmic noon, without the complementary color and slope selections. With the revised photometry in the second round of selection, SED fitting recovers all 18 LRD candidates (Table~\ref{tab:vi}). These results highlight the effectiveness of SED fitting in identifying LRDs with spectral diversity by exploiting the full wavelength coverage of the available multiband photometry, assuming that LRDs at cosmic noon have SED shapes similar to those of high-redshift LRDs.

\begin{figure}[!t]
\centering
\includegraphics[width=\columnwidth]{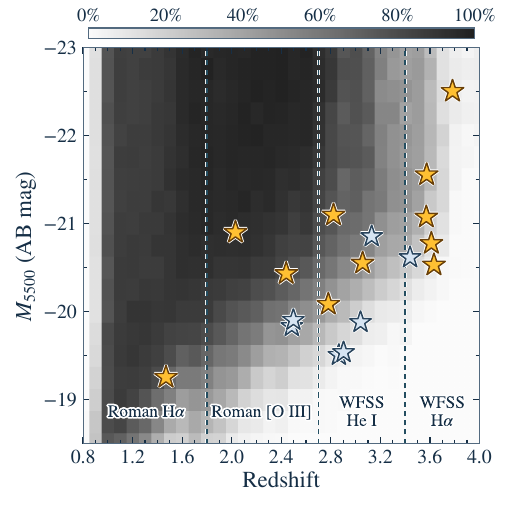}
\caption{Joint photometric and spectroscopic selection function for compact LRDs in NEXUS. Dashed lines indicate approximate transitions between the main emission-line diagnostics. Stars show the 18 LRD candidates.\label{fig:recovery}}
\end{figure}

\subsection{Selection Function}\label{sec:recovery}

For all nine candidates at cosmic noon, our redshift estimates rely on emission lines in Roman WFI or JWST NIRCam slitless spectra. We therefore estimate both the probability of passing the two rounds of photometric selection, $P_{\rm phot}$, and the joint probability of passing these selections and having detectable emission lines, $P_{\rm joint}$ (Figure~\ref{fig:recovery}). These probabilities include the photometric signal-to-noise requirements and apply to sources that are detected, deblended, and compact in the NIRCam imaging.

We simulate LRDs over $0.8\leq z\leq4.0$ and $-23\leq M_{5500}\leq-18.5$. At each redshift and luminosity, we place each of the 83 observed LRD spectra at four random positions in NEXUS, add noise based on the local depths, and repeat the two rounds of photometric selection. We restrict the SED fits to $1\leq z_{\rm fit}\leq3$ even for simulated LRDs outside this redshift range, excluding the nine models derived from the input spectrum. The fraction of the 332 trials that pass both rounds gives $P_{\rm phot}$.

For each trial that passes both photometric selections, we generate 60 realizations of the emission lines and spectral noise. We allow for a strong single line, several weaker lines in one or both instruments, or one $3\sigma$ line supported by the SED fit. To estimate $P_{\rm joint}$, we average the fraction of successful realizations over all 332 trials, assigning zero to photometric failures and positions without usable spectra.

For an LRD with $M_{5500}=-21$~mag, the joint recovery probability is 90\% at $z=1.5$ and 85\% at $z=2.5$. At $M_{5500}=-19$~mag, the joint recovery probability decreases to 30\% at $z=2$. We admit that our selection function is only an approximate estimate. The varying imaging depths across bands and positions, the combination of three selection methods, and the spectroscopic identification make the actual selection function particularly complicated. We have attempted to reproduce the main steps of our selection and validation procedures as closely as possible in estimating the selection function.

\begin{deluxetable}{lcccc}[!t]
\tabletypesize{\footnotesize}
\setlength{\tabcolsep}{3.3pt}
\renewcommand{\arraystretch}{1.23}
\tablewidth{\columnwidth}
\tablecaption{Preliminary LRD Abundances\label{tab:abundance}}
\tablehead{\colhead{Bin} & \colhead{Sample} & \colhead{$N$} & \colhead{Uncorrected} & \colhead{Corrected}}
\startdata
\multicolumn{5}{c}{Luminosity Function at $1\leq z<3$} \\ \tableline
$-23<M_{5500}\leq-22$ & Both & 0 & $<1.06$ & $<1.16$ \\
$-22<M_{5500}\leq-21$ & Both & 1 & $0.36^{+0.82}_{-0.29}$ & $0.41^{+0.93}_{-0.34}$ \\
$-21<M_{5500}\leq-20$ & Both & 3 & $1.07^{+1.04}_{-0.58}$ & $1.36^{+1.33}_{-0.75}$ \\
$-20<M_{5500}\leq-19$ & All & 5 & $1.78^{+1.20}_{-0.77}$ & $3.40^{+2.38}_{-1.54}$ \\
 & Gold & 1 & $0.36^{+0.82}_{-0.29}$ & $0.89^{+2.06}_{-0.75}$ \\
\tableline
\multicolumn{5}{c}{Number Density at $M_{5500}<-20.5$} \\ \tableline
$1\leq z<2$ & Both & 0 & $<2.28$ & $<2.52$ \\
$2\leq z<3$ & Both & 2 & $1.33^{+1.76}_{-0.86}$ & $1.59^{+2.10}_{-1.03}$ \\
$3\leq z<4$ & All & 8 & $5.61^{+2.77}_{-1.94}$ & $19.57^{+10.83}_{-7.90}$ \\
 & Gold & 6 & $4.21^{+2.51}_{-1.67}$ & $15.47^{+10.27}_{-7.04}$ \\
\tableline
\multicolumn{5}{c}{Number Density at $M_{5500}<-19$} \\ \tableline
$1\leq z<2$ & Both & 1 & $0.76^{+1.75}_{-0.63}$ & $1.13^{+2.60}_{-0.94}$ \\
$2\leq z<3$ & All & 8 & $5.33^{+2.63}_{-1.84}$ & $11.28^{+6.37}_{-4.46}$ \\
 & Gold & 4 & $2.66^{+2.11}_{-1.28}$ & $3.68^{+2.98}_{-1.80}$ \\
$3\leq z<4$ & All & 9 & $6.31^{+2.88}_{-2.06}$ & $37.72^{+34.14}_{-23.00}$ \\
 & Gold & 6 & $4.21^{+2.51}_{-1.67}$ & $15.47^{+10.27}_{-7.04}$
\enddata
\tablecomments{Both indicates identical results for the All and Gold samples. Units are $10^{-6}~\unitn$~mag$^{-1}$ for the LF and $10^{-6}~\unitn$ for the number densities. The corrected estimates use individual effective volumes (Equation~\ref{eq:veff}). Uncertainties correspond to 68\% confidence intervals, and upper limits are given at the 95\% confidence level.}
\end{deluxetable}

\subsection{The Rest-frame Optical Luminosity Function}\label{sec:lf}\label{sec:faint}

Seven of our nine LRD candidates at cosmic noon are fainter than $M_{5500}=-20.5$~mag, a luminosity limit often adopted in wide-field LRD searches \citep{MaYilun_2025,MaNoon}. Three of these seven belong to the Gold sample. The depth of the NEXUS imaging allows us to extend the rest-frame optical LF to $M_{5500}=-19$~mag.

We estimate the LF in 1~mag bins at $1\leq z<3$ over the NEXUS survey area of $452~\mathrm{arcmin}^2$. For each candidate with absolute magnitude $M_i$, we calculate the effective comoving volume
\begin{equation}
 V_{{\rm eff},i}=\int_{z_{\min}}^{z_{\max}} P(M_i,z)\,\frac{dV}{dz}\,dz,
 \label{eq:veff}
\end{equation}
where $dV/dz$ is the differential comoving volume over the survey area. For the LF, we adopt $z_{\min}=1$ and $z_{\max}=3$ and use $P_{\rm joint}$ for all nine candidates at cosmic noon (Section~\ref{sec:recovery}). The completeness-corrected LF is then
\begin{equation}
 \Phi=\frac{1}{\Delta M}\sum_i\frac{1}{V_{{\rm eff},i}},
\end{equation}
where the sum includes all candidates in the magnitude bin of width $\Delta M$.

We quote central 68\% Poisson intervals for the counts \citep{Garwood36,Gehrels_1986}. For the corrected estimates, we use the effective number of sources, $(\sum_i w_i)^2/\sum_i w_i^2$, with $w_i=1/V_{{\rm eff},i}$, and include an approximate uncertainty due to the finite spectral library. For empty bins, we give one-sided 95\% upper limits.

\begin{figure*}[!tp]
\centering\includegraphics[width=\textwidth]{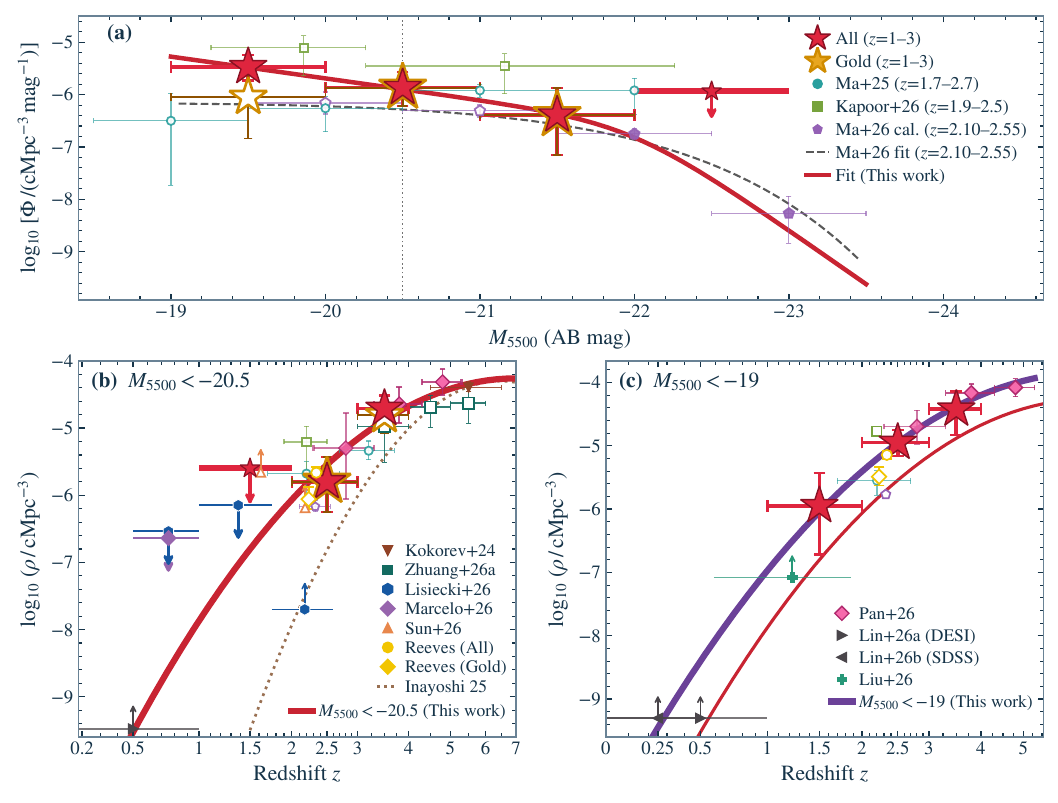}
\caption{Preliminary LRD LF and abundances. Red and gold stars show the All and Gold samples. NEXUS error bars give bin widths and approximate 68\% intervals. Filled symbols are used in the fits and open symbols are shown for comparison. (a) Optical LF at $1\leq z<3$. The red curve shows our double power law and the dashed curve the Schechter fit of \citet{MaNoon}. The vertical line marks the limit in (b). (b, c) Comoving number densities for $M_{5500}<-20.5$ (red fit) and $M_{5500}<-19$ (purple fit). The fit for the brighter sample is plotted in (c) for reference. The dotted curve in (b) gives the UV model of \citet{InayoshiLRD25}. Downward arrows mark our 95\% upper limits or the assumed upper bounds for Rubin and VIPERS (Section~\ref{sec:density}). Upward arrows mark lower limits. Comparison data are taken or derived from \citet{Kokorev_2024_Vshape,MaYilun_2025,MaNoon,Eiger26,ZhuangMingyang_2026_NEXUS_LRD,Pan2026NEXUSprism,LinDESILRD26,LinXiaojing_2026_localLRD,LisieckiVIPERS26,MarceloRomanLRD,SunRomanLRD,RomanXYZ} and J.~Reeves et al. (in preparation).\label{fig:lf}}
\end{figure*}

Figure~\ref{fig:lf}a and Table~\ref{tab:abundance} show the rest-frame optical LF at $1\leq z<3$. The Gold and All estimates agree in the two brighter populated bins. All four Silver candidates at cosmic noon are in the faintest bin, $-20<M_{5500}\leq-19$, along with one Gold candidate. Including all five candidates gives $\Phi=3.40^{+2.38}_{-1.54}\times10^{-6}~\unitn$~mag$^{-1}$ in this bin.

An independent constraint at similar luminosities and redshifts comes from the Emission-line galaxies and Intergalactic Gas in the Epoch of Reionization (EIGER) survey \citep{EIGER}. Using broad emission lines to identify LRDs at $1.9<z<2.5$, \citet{Eiger26} obtained $\Phi=(7.81\pm5.53)\times10^{-6}~\unitn$~mag$^{-1}$ at $-20<M_{5100}<-19$. Our estimate agrees with theirs within the uncertainties, even though our selection also includes candidates without detectable broad lines. Taken together, the two surveys provide consistent constraints on the abundance of LRDs at cosmic noon that are fainter than the luminosity limit of $M_{5500}=-20.5$~mag commonly adopted in previous wide-field searches \citep{MaYilun_2025,MaNoon}.

To describe the LF over a wider range in luminosity as shown in Figure~\ref{fig:lf}a, we fit a double power law to the three populated NEXUS bins for the All sample and the two brightest bins of \citet{MaNoon}, centered at $M_{5500}=-22$ and $-23$~mag. We average the model over each bin and require that it satisfy the NEXUS upper limit. With only five measurements for four parameters, the shape of the LF is poorly constrained.

\subsection{Comoving Number Densities}\label{sec:density}

We calculate the cumulative comoving number densities of LRDs brighter than $M_{5500}=-20.5$ (Figures~\ref{fig:lf}b) and $-19$~mag (Figures~\ref{fig:lf}c) in three redshift bins, $1\leq z<2$, $2\leq z<3$, and $3\leq z<4$. We evaluate Equation~\ref{eq:veff} over each redshift bin and sum the contributions of all candidates brighter than the adopted limit,
\begin{equation}
 \rho(M_{5500}<M_{\rm lim})=\sum_{M_i<M_{\rm lim}}\frac{1}{V_{{\rm eff},i}}.
\end{equation}
We use $P_{\rm joint}$ for the 15 candidates whose redshifts rely on slitless spectroscopy and $P_{\rm phot}$ for the two candidates with photometric redshifts and \src{90371} with a NIRSpec PRISM redshift.

Most of our candidates at cosmic noon lie at $2< z<3$. Of the eight candidates in this redshift range, only two are brighter than $M_{5500}=-20.5$~mag, yielding a completeness-corrected number density of $1.59^{+2.10}_{-1.03}\times10^{-6}~\unitn$ (Table~\ref{tab:abundance}). Extending the luminosity limit to $M_{5500}=-19$~mag adds six candidates at $2\leq z<3$. For all eight candidates, we infer a preliminary completeness-corrected number density of $11.28^{+6.37}_{-4.46}\times10^{-6}~\unitn$, suggesting that fainter LRDs may contribute substantially to the overall population at cosmic noon. Restricting the sample to the four Gold candidates gives $3.68\times10^{-6}~\unitn$ at the limit of $M_{5500}=-19$~mag . 

We have only one candidate at $1\leq z<2$, the broad-\ha\ source \src{157101} at $z=1.469$. For $M_{5500}<-19$, this single object gives a corrected number density of $1.13^{+2.60}_{-0.94}\times10^{-6}~\unitn$. Its luminosity is close to our limit. At $M_{5500}<-20.5$, the 95\% upper limit of $2.52\times10^{-6}~\unitn$ is consistent with our measurement at $2\leq z<3$.

\begin{figure*}[t!]
\centering
\includegraphics[width=\textwidth]{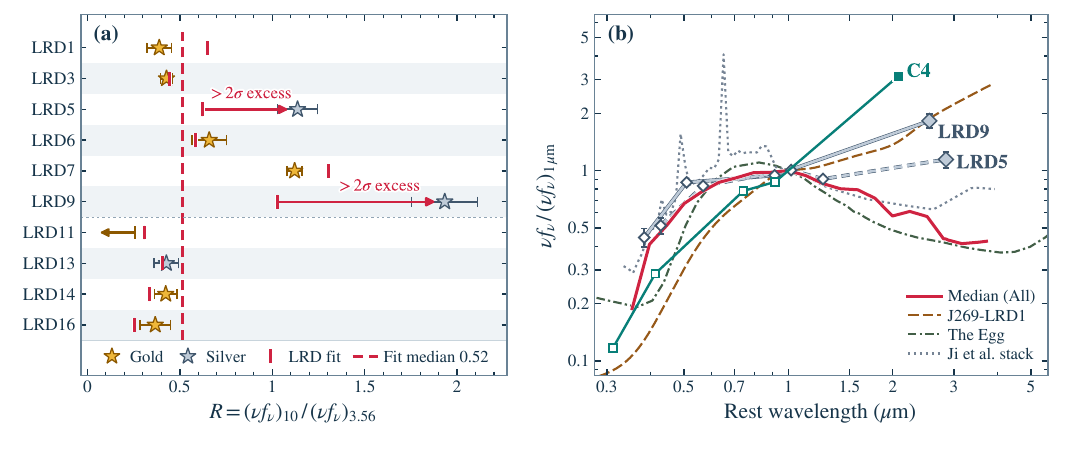}
\caption{Infrared colors and SEDs of the NEXUS LRD candidates. (a) Ratio of F1000W to F356W in $\nu f_\nu$ for the ten candidates with F1000W coverage, ordered by redshift. Gold and silver stars mark detections. The leftward arrow gives the $2\sigma$ upper limit for \src{357640}. The dotted line separates the samples at $z=3$. Short red ticks give the ratios predicted by the individual LRD fits. The dashed red line marks the median of these ten predictions ($R=0.52$). Red arrows connect the predicted and observed ratios for the two candidates with F1000W fluxes at least $2\sigma$ above their fits. (b) Rest-frame SEDs of these two Silver candidates (diamonds) and the likely dust-reddened AGN \src{49752} (squares), normalized at 1\um. Filled symbols mark F1000W. The red curve gives the median of the normalized candidate SEDs. We also show J269-LRD1 \citep{RomanXYZ}, The Egg \citep{LinXiaojing_2026_localLRD}, and the LRD composite of \citet{JiLRD26}. Although the two Silver candidates show a weaker infrared rise than \src{49752}, we cannot rule out the possibility that they are dust-reddened AGNs. We nevertheless retain them as Silver candidates given their compact morphologies and pronounced V-shaped continua.\label{fig:ir}}
\end{figure*}

For comparison, at $3\leq z<4$ we find eight candidates with $M_{5500}<-20.5$ and nine with $M_{5500}<-19$. The respective corrected densities are $19.57^{+10.83}_{-7.90}$ and $37.72^{+34.14}_{-23.00}$ in units of $10^{-6}~\unitn$. At these redshifts, the completeness correction is substantial even for the brighter sample, since our selection methods are designed for $1<z<3$ (Section~\ref{sec:caveats}).

In Figures~\ref{fig:lf}b and \ref{fig:lf}c, we compare our results with previous estimates of the LRD number density over a wider redshift range. Wherever individual optical luminosities or spectra are available, we apply the same two luminosity limits. For example, of the 26 DESI sources with 5100~\AA\ luminosities, 12 meet the brighter limit, and 18 meet the fainter limit \citep{LinDESILRD26}. The SDSS sources and J269-LRD1 meet only the fainter limit \citep{LinXiaojing_2026_localLRD,RomanXYZ}. For UV-selected samples, \citet{ZhuangMingyang_2026_NEXUS_LRD} found that $M_{\rm UV}<-18.5$~mag roughly corresponds to $M_{5500}<-20.5$~mag for their LRDs. Assuming a similar UV-to-optical color, we adopt $M_{\rm UV}=-18.5$ and $-17$~mag as the approximate UV counterparts of our two optical luminosity limits, respectively. These comparisons are subject to uncertainties due to the diversity of LRD UV-to-optical colors \citep{Pan2026NEXUSprism}.

The classification of low-redshift candidates introduces an additional uncertainty. Both the Rubin and VIMOS Public Extragalactic Redshift Survey (VIPERS) searches impose $i<22.5$ \citep{MarceloRomanLRD,LisieckiVIPERS26}. VIPERS also requires broad lines, but neither search uses our infrared criteria. The decrease in the HSC density after spectroscopic follow-up illustrates how contamination can affect a photometric estimate\citep{MaYilun_2025,MaNoon}. We treat the density of the 51 Rubin candidates at $0.5\leq z<1$ and the first two VIPERS measurements at $0.5\leq z<1.75$ as upper bounds in our fits. This choice assumes that contaminants outnumber missed LRDs in these bins. At $1.75\leq z<2.60$, where broad lines become harder to identify, we retain the published VIPERS lower limit.

At each luminosity limit, we fit the redshift evolution of the comoving number density out to $z=7$ with the rising side of a Gaussian in $\ln(1+z)$ \citep[cf.][]{InayoshiLRD25,Eiger26}. We fit the two samples independently. Averaged over the comoving volume at $2\leq z<3$, these fits give densities of $3.20\times10^{-6}~\unitn$ for $M_{5500}<-20.5$ and $12.06\times10^{-6}~\unitn$ for $M_{5500}<-19$. The factor of 3.8 between the two estimates describes the trend inferred from the combined surveys. At $1\leq z<2$, the fits rely largely on extrapolation, and the abundance of LRDs remains poorly constrained.

\section{Discussions}\label{sec:disc}

\subsection{The Role of MIRI in Identifying LRDs}\label{sec:ir}

The case of contaminant source \src{49752} illustrates the importance of mid-infrared photometry. This source passes all three photometric selections and shows probable broad \ha, yet the steep rise in $\nu f_\nu$ from F356W to F1000W favors a dust-reddened AGN (Section~\ref{sec:valid}). Two Silver candidates, \src{155221} at $z=2.498$ and \src{344699} at $z=2.903$, show possible excess emission in F1000W. At these redshifts, F444W probes only rest-frame 1.26 and 1.13\um, respectively. F1000W extends the wavelength coverage to 2.85 and 2.55\um, where the contribution from hot dust would be more readily apparent.

Ten of the 18 LRD candidates have F1000W coverage, and nine are detected at $\sn\geq3$. In Figure~\ref{fig:ir}a we compare their infrared colors using the ratio
\begin{equation}
 R=\frac{(\nu f_\nu)_{\rm F1000W}}{(\nu f_\nu)_{\rm F356W}},\label{eq:ratio}
\end{equation}
where the frequencies correspond to the pivot wavelengths of the two filters. Six of the nine candidates at cosmic noon are detected in F1000W. For three of them, $\nu f_\nu$ decreases from F356W to F1000W. The other three show a more modest rise than the two likely dust-reddened AGNs, \src{149911} ($R=2.69$) and \src{49752} ($R=4.00$). At $3<z<4$, all three candidates detected in F1000W show a decline, and we obtain a $2\sigma$ upper limit of $R<0.26$ for \src{357640}.

The same observed color can have different implications for LRDs at different redshifts. For the ten candidates with F1000W coverage, this band samples rest-frame wavelengths from 2.16 to 4.03\um. The strength and location of the near-infrared turnover also vary among LRDs. We therefore integrate the best-fitting LRD spectrum of each candidate (Section~\ref{sec:fits}) through F356W and F1000W at its adopted redshift. The predicted ratios range from 0.25 to 1.30, with a median of 0.52.

For example, \src{155221} and \src{336579} have nearly identical observed ratios of $1.14\pm0.11$ and $1.12\pm0.04$, respectively. However, their best-fitting LRD spectra give ratios of 0.62 and 1.30. The F1000W flux of \src{155221} is 60\% higher than predicted, while that of \src{336579} is 17\% lower. A single cut on the observed color would make little distinction between these two sources.

The ratio $R$ depends on the fluxes in both bands, whereas we define an excess using the F1000W residual alone (Section~\ref{sec:fits}). Since we include MIRI in the fits, the residual measures how well the same LRD spectrum, extended with the composite of \citet{JiLRD26}, reproduces the optical and infrared photometry.

Figure~\ref{fig:ir}b compares the rest-frame SEDs of the two Silver candidates with possible F1000W excesses, \src{155221} and \src{344699}, with the median SED of our 18 LRD candidates. Both show rising infrared continua, although less steeply than the reddened AGN \src{49752}. A similar infrared excess is observed in J269-LRD1, recently identified as an LRD by \citet{RomanXYZ}.

The classification of these three sources (\src{155221}, \src{344699}, and J269-LRD1) as LRDs deserves some discussion. Dust-reddened AGNs can also exhibit a V-shaped rest UV-optical continuum, with scattered AGN light contributing to the blue UV continuum \citep{Stepney2026}. In this work, we consider weak hot dust emission (i.e., the rest-mid-infrared deficit) to be a characteristic of classical LRDs. Although we retain \src{155221} and \src{344699} as Silver candidates given their compact morphologies and pronounced V-shaped continua, we caution that these two sources and J269-LRD1 may be dust-reddened AGNs or transitional objects rather than canonical LRDs (e.g., Figure~\ref{fig:ir}). Excluding the two Silver candidates leaves the number density at $M_{5500}<-20.5$ unchanged but lowers the LF in our faintest bin by 36\%, from 3.40 to 2.17 in units of $10^{-6}~\unitn$~mag$^{-1}$.

\subsection{Extending the LRD Search to Other Fields}\label{sec:extension}

One advantage of SED fitting is that the same set of template LRD spectra can be used for surveys with different filter combinations. For example, some of our candidates fail the color cuts simply because the available filters poorly sample the Balmer break (Section~\ref{sec:sedperformance}). In the SED fits, we integrate the redshifted models through the available filters and fit all the fluxes simultaneously.

As a test, we apply the SED fitting procedure in Section~\ref{sec:sed} to RomanXYZ-J269-LRD1 in EDF-N, an LRD candidate with a broad \ha\ line at $z_{\rm spec}=1.0305$ \citep{RomanXYZ}. We use only the seven Roman WFI bands and the Subaru HSC $grizy$ photometry from HEROES. Allowing the redshift to vary over the same range of $1\leq z_{\rm fit}\leq3$, we recover this source with a minimum $\chi^2_r=0.91$ at $z_{\rm fit}=1.03$, in excellent agreement with its spectroscopic redshift. This example shows how Roman and deep ground-based optical imaging can reveal the V-shaped continuum of an LRD candidate at $1<z<2$. However, without longer-wavelength observations to constrain the near-infrared turnover and hot dust emission, distinguishing LRDs from dust-reddened AGNs remains challenging (Section~\ref{sec:ir}).

To extend our LRD search beyond the NIRCam footprint, we also need to identify compact sources using Roman imaging alone. We test this in NEXUS by comparing Roman F184 and NIRCam F200W measurements of the same sources. Following Section~\ref{sec:parent}, we define $C_{184}$ as the ratio of the F184 fluxes in apertures of $0\farcs4$ and $0\farcs2$ in diameter. We require at least two valid F184 Kron measurements and $\sn>20$ in F200W for this comparison. Among sources that appear compact in F184 ($1.8<C_{184}<2.2$), the fraction that also satisfy $C_{200}<1.70$ declines from 94\% at $m_{\rm F184}<24$~mag to 49\% at $25\leq m_{\rm F184}<25.5$~mag. We therefore recommend assessing the reliability of the F184 compactness criterion as a function of magnitude and imaging depth when applying it across EDF-N or in other fields such as the Euclid Deep Field South (e.g., J.~Reeves et al., in preparation).

We further examine whether the color and slope criteria adopted in other recent Roman LRD searches can recover our candidates at cosmic noon. To isolate the effects of the selection criteria from differences in imaging depth, we generate synthetic Roman photometry from the best-fitting LRD spectra of our nine candidates at $1<z<3$ at their adopted redshifts. We apply only the color and slope criteria, without imposing additional requirements on brightness, detection significance, or morphology.

The slope selection of J.~Reeves et al. (in preparation), which uses F062 and F087 to constrain the UV slope and F129, F158, and F184 to constrain the optical slope, recovers six of our nine candidates. All of the recovered candidates are at $2<z<3$, which is consistent with their searching design and selection function.  \citet{SunRomanLRD} adopt two sets of color criteria targeting LRDs at $z\sim1.4$ and $z\sim2$, using F062, F087, and F129 and F062, F106, and F158, respectively. Their two selections recover two and five candidates, respectively, with one in common. Combining the criteria of both studies recovers eight of our nine candidates, demonstrating the complementarity of different filter combinations in identifying LRDs over a broad redshift range. 
These results also highlight the advantage of our SED fitting method, which simultaneously uses all available filters without the need to define specific filter combinations for different redshift bins. 

We note that this test provides only a rough estimate of selection completeness. Assessing the purity of these selections would require true photometry of the full source population at the actual survey depths. Qualitatively speaking, the limited wavelength coverage of Roman imaging remains a challenge. \citet{Shimakawa2026} point out that Roman photometry alone, extending only to F184 or F213, cannot reliably distinguish LRDs from high-redshift Lyman-break galaxies and lower-redshift Balmer-break galaxies. This is in agreement with our recommendation to include longer-wavelength photometry in the LRD selection.

\subsection{Caveats}\label{sec:caveats}

Ideally, we would perform photometry on full-depth Roman mosaics for the entire NIRCam parent sample. Given the volume of the commissioning data, in this pilot study we construct local mosaics only for the 27 sources that pass the initial selection. Five of the 18 LRD candidates enter the sample without a WFI catalog counterpart, all at $z>3$. At lower redshifts, missing WFI measurements can leave the continuum near the Balmer break poorly sampled and cause some LRDs to fail the initial selection and thus be excluded from the final sample. However, given the depth of the NIRCam imaging and the important role of JWST photometry in all three selection methods, we expect this effect to be modest in this work.

The incomplete MIRI coverage may also affect the purity of our sample. As discussed in Section~\ref{sec:ir}, rest-frame mid-infrared photometry is particularly important for distinguishing LRDs from dust-reddened AGNs. However, only ten of our 18 LRD candidates have F1000W coverage. We therefore cannot rule out additional contamination from dust-reddened AGNs among the remaining candidates.

Our search is designed for cosmic noon. The recovery of sources at $z>3$ is particularly sensitive to the upper limit of $z_{\rm fit}=3$. For example, the Balmer break falls between F150W and F200W for the four candidates at $3.57<z<3.64$. Even without emission lines, models at $2.70\leq z_{\rm fit}\leq3$ reproduce their colors with $\chi^2_r=0.72$--1.15. At $z\simeq3.6$, \ha\ also falls within the usable WFSS wavelength range at some positions. These effects help explain why we can identify LRDs above the upper limit of the SED grid. However, since our selection methods are designed for $1<z<3$, we expect substantial incompleteness at $z>3$.

Finally, given the relatively small survey area of NEXUS ($452~\mathrm{arcmin}^2$) and the rarity of LRDs at cosmic noon, our abundance estimates suffer from small-number statistics and cosmic variance. This is particularly evident at $1\leq z<2$, where we identify only one LRD candidate. Our abundance estimates are sensitive to the classification of individual candidates with small effective volumes. For example, two Silver candidates, \src{310908} and \src{344699}, account for 41\% of the corrected LF in our faintest bin at $1\leq z<3$. At $3\leq z<4$, \src{170518} alone contributes 48\% of the corrected number density at $M_{5500}<-19$~mag. Given the small sample size and the uncertainties in our selection function, we regard the inferred abundances as preliminary.

\section{Summary}\label{sec:conc}
In this work, we combine the first Roman commissioning data with JWST, Euclid, and Subaru observations to search for LRDs at cosmic noon in the $452\,\amarea$ NEXUS field. We identify 18 promising LRD candidates at $1<z<4$, of which 11 belong to the Gold sample and seven to the Silver sample. From the Roman and JWST spectra, we obtain redshift estimates for 16 candidates, including two tentative identifications. Four Gold candidates show evidence of broad \ha\ emission. For the remaining candidates, the available spectra either lack \ha\ coverage or have insufficient resolution or S/N for reliable broad-line identification. Nine candidates lie at cosmic noon ($1\leq z<3$). 

Starting from 3,965 compact NIRCam sources, we select 27 candidates using color--color diagrams, continuum slope diagrams, and SED fitting. We remeasure their Roman photometry on local mosaics and visually inspect the multiband images, SEDs, and available spectra of the 22 sources that remain. The three methods complement one another. The color and slope selections recover five LRD candidates missed by SED fitting with the catalog photometry. With the revised photometry, SED fitting selects all 18 LRD candidates, including 12 that pass neither of the other selections. By using the near-infrared turnover in addition to the V shape, SED fitting can identify LRDs even when the photometry samples the Balmer break poorly.

Spectroscopy and MIRI imaging help us identify two distinct sources of contamination. In two ELGs, \hb\ and \oiii\ account for much of the F200W flux. In two likely dust-reddened AGNs, $\nu f_\nu$ rises by factors of 2.7 and 4.0 from F356W to F1000W. All six LRD candidates detected in F1000W at cosmic noon show a decline or a weaker rise over this wavelength range. The F1000W fluxes of \src{155221} and \src{344699} exceed their individual LRD fits by $2$--$3\sigma$. We retain both as Silver candidates given their compact red optical emission and pronounced V-shaped continua. However, we caution that they may be dust-reddened AGNs or transitional objects rather than most classical LRDs.

The depth of the NEXUS imaging allows us to trace the rest-frame optical LF to $M_{5500}=-19$~mag. Seven of our nine candidates at cosmic noon are fainter than $M_{5500}=-20.5$~mag. At $2\leq z<3$, extending the luminosity limit from $-20.5$ to $-19$~mag increases the preliminary completeness-corrected number density from $1.59^{+2.10}_{-1.03}$ to $11.28^{+6.37}_{-4.46}$ in units of $10^{-6}~\unitn$. The agreement of our faintest LF bin with the EIGER measurement suggests that wide-field searches may have underestimated the abundance of faint LRDs at cosmic noon. The size of this population remains uncertain. Two Silver candidates with low recovery probabilities, \src{310908} and \src{344699}, contribute 41\% of our corrected LF in this bin.

At $1\leq z<2$, we find only one candidate brighter than $M_{5500}=-19$~mag, corresponding to a preliminary number density of $1.13^{+2.60}_{-0.94}\times10^{-6}~\unitn$. The Roman eXtreme Deep Field survey of NEXUS aims to reach 30~AB mag ($5\sigma$) in F062, F087, F106, F129, and F158 \citep{RXDF}. These bands bracket the Balmer break as it moves from 0.73 to 1.09\um\ over $1\leq z<2$. Measuring the photometry of the full compact sample on these deep mosaics, together with spectroscopic follow-up, will help determine how common faint LRDs are below $z=2$.

\begin{acknowledgments}
We thank the Roman, NEXUS, Euclid, and HEROES teams for making their data products publicly available, and acknowledge the DAWN JWST Archive and the Mikulski Archive for Space Telescopes.

This work is based in part on observations made with the NASA Nancy Grace Roman Space Telescope. Roman is supported by NASA's Science Mission Directorate. The data were obtained from the Mikulski Archive for Space Telescopes at the Space Telescope Science Institute, which is operated by the Association of Universities for Research in Astronomy, Inc., under NASA contract NAS5-26555 for Roman. These observations are associated with the Roman Commissioning Programs (PIDs 1012, 1015, 1028, 1033, 1034, 1042, and 1096).

We used the generative AI tools GPT~Astro~6.3 and Claude~Opus~5.6 to assist with data retrieval and literature searches, to write code for data analysis and plotting, and to draft an initial version of the manuscript. The authors inspected the multiband photometry and available spectra of each source, measured the redshifts, and assigned the classifications. All data analyses and results have been manually verified by the authors. The manuscript has undergone substantial revision for clarity and accuracy. The authors take full responsibility for the scientific analysis, interpretation, and results.
\end{acknowledgments}
\facilities{Roman (WFI), JWST (NIRCam, NIRSpec, MIRI), Euclid (VIS, NISP), Subaru (HSC)}
\software{Astropy \citep{Astropy_2022}, CIGALE \citep{Boquien19CIGALE,Yang22CIGALE}, Matplotlib \citep{Hunter_2007_Matplotlib}, NumPy \citep{Harris_2020_Numpy}, Photutils \citep{Photoutils_2025}, romancal (\url{https://github.com/spacetelescope/romancal}), SciPy \citep{SciPy_2020}}

\bibliography{refs}{}

@ARTICLE{nexus,
       author = {{Shen}, Yue and {Zhuang}, Ming-Yang and {Li}, Junyao and {Burgasser}, Adam J. and {Fan}, Xiaohui and {Greene}, Jenny E. and {Narayan}, Gautham and {Shapley}, Alice E. and {Sun}, Fengwu and {Wang}, Feige and {Yang}, Qian},
        title = "{NEXUS: the North ecliptic pole EXtragalactic Unified Survey}",
      journal = {arXiv e-prints},
         year = 2024,
        month = aug,
          eid = {arXiv:2408.12713},
        pages = {arXiv:2408.12713},
          doi = {10.48550/arXiv.2408.12713},
archivePrefix = {arXiv},
       eprint = {2408.12713},
 primaryClass = {astro-ph.GA},
       adsurl = {https://ui.adsabs.harvard.edu/abs/2024arXiv240812713S}
}

@ARTICLE{PerezGonzales2024_MIRI,
       author = {{P{\'e}rez-Gonz{\'a}lez}, Pablo G. and {Barro}, Guillermo and {Rieke}, George H. and {Lyu}, Jianwei and {Rieke}, Marcia and {Alberts}, Stacey and {Williams}, Christina C. and {Hainline}, Kevin and {Sun}, Fengwu and {Pusk{\'a}s}, D{\'a}vid and {Annunziatella}, Marianna and {Baker}, William M. and {Bunker}, Andrew J. and {Egami}, Eiichi and {Ji}, Zhiyuan and {Johnson}, Benjamin D. and {Robertson}, Brant and {Rodr{\'\i}guez Del Pino}, Bruno and {Rujopakarn}, Wiphu and {Shivaei}, Irene and {Tacchella}, Sandro and {Willmer}, Christopher N.~A. and {Willott}, Chris},
        title = "{What Is the Nature of Little Red Dots and what Is Not, MIRI SMILES Edition}",
      journal = {\apj},
         year = 2024,
        month = jun,
       volume = {968},
       number = {1},
          eid = {4},
        pages = {4},
          doi = {10.3847/1538-4357/ad38bb},
archivePrefix = {arXiv},
       eprint = {2401.08782},
 primaryClass = {astro-ph.GA},
       adsurl = {https://ui.adsabs.harvard.edu/abs/2024ApJ...968....4P}
}

@ARTICLE{euclid,
       author = {{Euclid Collaboration} and {Mellier}, Y. and {Abdurro'uf} and {Acevedo Barroso}, J.~A. and {Ach{\'u}carro}, A. and {Adamek}, J. and {Adam}, R. and {Addison}, G.~E. and {Aghanim}, N. and {Aguena}, M. and {Ajani}, V. and {Akrami}, Y. and {Al-Bahlawan}, A. and {Alavi}, A. and {Albuquerque}, I.~S. and {Alestas}, G. and {Alguero}, G. and {Allaoui}, A. and {Allen}, S.~W. and {Allevato}, V. and {Alonso-Tetilla}, A.~V. and {Altieri}, B. and {Alvarez-Candal}, A. and {Amara}, A. and {Amendola}, L. and {Amiaux}, J. and {Andika}, I.~T. and {Andreon}, S. and {Andrews}, A. and {Angora}, G. and {Angulo}, R.~E. and {Annibali}, F. and {Anselmi}, A. and {Anselmi}, S. and {Arcari}, S. and {Archidiacono}, M. and {Aric{\`o}}, G. and {Arnaud}, M. and {Arnouts}, S. and {Asgari}, M. and {Asorey}, J. and {Atayde}, L. and {Atek}, H. and {Atrio-Barandela}, F. and {Aubert}, M. and {Aubourg}, E. and {Auphan}, T. and {Auricchio}, N. and {Aussel}, B. and {Aussel}, H. and {Avelino}, P.~P. and {Avgoustidis}, A. and {Avila}, S. and {Awan}, S. and {Azzollini}, R. and {Baccigalupi}, C. and {Bachelet}, E. and {Bacon}, D. and {Baes}, M. and {Bagley}, M.~B. and {Bahr-Kalus}, B. and {Balaguera-Antolinez}, A. and {Balbinot}, E. and {Balcells}, M. and {Baldi}, M. and {Baldry}, I. and {Balestra}, A. and {Ballardini}, M. and {Ballester}, O. and {Balogh}, M. and {Ba{\~n}ados}, E. and {Barbier}, R. and {Bardelli}, S. and {Barreiro}, T. and {Barriere}, J. -C. and {Barros}, B.~J. and {Barthelemy}, A. and {Bartolo}, N. and {Basset}, A. and {Battaglia}, P. and {Battisti}, A.~J. and {Baugh}, C.~M. and {Baumont}, L. and {Bazzanini}, L. and {Beaulieu}, J. -P. and {Beckmann}, V. and {Belikov}, A.~N. and {Bel}, J. and {Bellagamba}, F. and {Bella}, M. and {Bellini}, E. and {Benabed}, K. and {Bender}, R. and {Benevento}, G. and {Bennett}, C.~L. and {Benson}, K. and {Bergamini}, P. and {Bermejo-Climent}, J.~R. and {Bernardeau}, F. and {Bertacca}, D. and {Berthe}, M. and {Berthier}, J. and {Bethermin}, M. and {Beutler}, F. and {Bevillon}, C. and {Bhargava}, S. and {Bhatawdekar}, R. and {Bisigello}, L. and {Biviano}, A. and {Blake}, R.~P. and {Blanchard}, A. and {Blazek}, J. and {Blot}, L. and {Bosco}, A. and {Bodendorf}, C. and {Boenke}, T. and {B{\"o}hringer}, H. and {Bolzonella}, M. and {Bonchi}, A. and {Bonici}, M. and {Bonino}, D. and {Bonino}, L. and {Bonvin}, C. and {Bon}, W. and {Booth}, J.~T. and {Borgani}, S. and {Borlaff}, A.~S. and {Borsato}, E. and {Bosco}, A. and {Bose}, B. and {Botticella}, M.~T. and {Boucaud}, A. and {Bouche}, F. and {Boucher}, J.~S. and {Boutigny}, D. and {Bouvard}, T. and {Bouy}, H. and {Bowler}, R.~A.~A. and {Bozza}, V. and {Bozzo}, E. and {Branchini}, E. and {Brau-Nogue}, S. and {Brekke}, P. and {Bremer}, M.~N. and {Brescia}, M. and {Breton}, M. -A. and {Brinchmann}, J. and {Brinckmann}, T. and {Brockley-Blatt}, C. and {Brodwin}, M. and {Brouard}, L. and {Brown}, M.~L. and {Bruton}, S. and {Bucko}, J. and {Buddelmeijer}, H. and {Buenadicha}, G. and {Buitrago}, F. and {Burger}, P. and {Burigana}, C. and {Busillo}, V. and {Busonero}, D. and {Cabanac}, R. and {Cabayol-Garcia}, L. and {Cagliari}, M.~S. and {Caillat}, A. and {Caillat}, L. and {Calabrese}, M. and {Calabro}, A. and {Calderone}, G. and {Calura}, F. and {Camacho Quevedo}, B. and {Camera}, S. and {Campos}, L. and {Canas-Herrera}, G. and {Candini}, G.~P. and {Cantiello}, M. and {Capobianco}, V. and {Cappellaro}, E. and {Cappelluti}, N. and {Cappi}, A. and {Caputi}, K.~I. and {Cara}, C. and {Carbone}, C. and {Cardone}, V.~F. and {Carella}, E. and {Carlberg}, R.~G. and {Carle}, M. and {Carminati}, L. and {Caro}, F. and {Carrasco}, J.~M. and {Carretero}, J. and {Carrilho}, P. and {Carron Duque}, J. and {Carry}, B. and {Carvalho}, A. and {Carvalho}, C.~S. and {Casas}, R. and {Casas}, S. and {Casenove}, P. and {Casey}, C.~M. and {Cassata}, P. and {Castander}, F.~J. and {Castelao}, D. and {Castellano}, M. and {Castiblanco}, L. and {Castignani}, G. and {Castro}, T. and {Cavet}, C. and {Cavuoti}, S. and {Chabaud}, P. -Y. and {Chambers}, K.~C. and {Charles}, Y. and {Charlot}, S. and {Chartab}, N. and {Chary}, R. and {Chaumeil}, F. and {Cho}, H. and {Chon}, G. and {Ciancetta}, E. and {Ciliegi}, P. and {Cimatti}, A. and {Cimino}, M. and {Cioni}, M. -R.~L. and {Claydon}, R. and {Cleland}, C. and {Cl{\'e}ment}, B. and {Clements}, D.~L. and {Clerc}, N. and {Clesse}, S. and {Codis}, S. and {Cogato}, F. and {Colbert}, J. and {Cole}, R.~E. and {Coles}, P. and {Collett}, T.~E. and {Collins}, R.~S. and {Colodro-Conde}, C. and {Colombo}, C. and {Combes}, F. and {Conforti}, V. and {Congedo}, G. and {Conseil}, S. and {Conselice}, C.~J. and {Contarini}, S. and {Contini}, T. and {Conversi}, L. and {Cooray}, A.~R. and {Copin}, Y. and {Corasaniti}, P. -S. and {Corcho-Caballero}, P. and {Corcione}, L. and {Cordes}, O. and {Corpace}, O. and {Correnti}, M. and {Costanzi}, M. and {Costille}, A. and {Courbin}, F. and {Courcoult Mifsud}, L. and {Courtois}, H.~M. and {Cousinou}, M. -C. and {Covone}, G. and {Cowell}, T. and {Cragg}, C. and {Cresci}, G. and {Cristiani}, S. and {Crocce}, M. and {Cropper}, M. and {E Crouzet}, P. and {Csizi}, B. and {Cuby}, J. -G. and {Cucchetti}, E. and {Cucciati}, O. and {Cuillandre}, J. -C. and {Cunha}, P.~A.~C. and {Cuozzo}, V. and {Daddi}, E. and {D'Addona}, M. and {Dafonte}, C. and {Dagoneau}, N. and {Dalessandro}, E. and {Dalton}, G.~B. and {D'Amico}, G. and {Dannerbauer}, H. and {Danto}, P. and {Das}, I. and {Da Silva}, A. and {da Silva}, R. and {Daste}, G. and {Davies}, J.~E. and {Davini}, S. and {de Boer}, T. and {Decarli}, R. and {De Caro}, B. and {Degaudenzi}, H. and {Degni}, G. and {de Jong}, J.~T.~A. and {de la Bella}, L.~F. and {de la Torre}, S. and {Delhaise}, F. and {Delley}, D. and {Delucchi}, G. and {De Lucia}, G. and {Denniston}, J. and {De Paolis}, F. and {De Petris}, M. and {Derosa}, A. and {Desai}, S. and {Desjacques}, V. and {Despali}, G. and {Desprez}, G. and {De Vicente-Albendea}, J. and {Deville}, Y. and {Dias}, J.~D.~F. and {D{\'\i}az-S{\'a}nchez}, A. and {Diaz}, J.~J. and {Di Domizio}, S. and {Diego}, J.~M. and {Di Ferdinando}, D. and {Di Giorgio}, A.~M. and {Dimauro}, P. and {Dinis}, J. and {Dolag}, K. and {Dolding}, C. and {Dole}, H. and {Dom{\'\i}nguez S{\'a}nchez}, H. and {Dor{\'e}}, O. and {Dournac}, F. and {Douspis}, M. and {Dreihahn}, H. and {Droge}, B. and {Dryer}, B. and {Dubath}, F. and {Duc}, P. -A. and {Ducret}, F. and {Duffy}, C. and {Dufresne}, F. and {Duncan}, C.~A.~J. and {Dupac}, X. and {Duret}, V. and {Durrer}, R. and {Durret}, F. and {Dusini}, S. and {Ealet}, A. and {Eggemeier}, A. and {Eisenhardt}, P.~R.~M. and {Elbaz}, D. and {Elkhashab}, M.~Y. and {Ellien}, A. and {Endicott}, J. and {Enia}, A. and {Erben}, T. and {Escartin Vigo}, J.~A. and {Escoffier}, S. and {Escudero Sanz}, I. and {Essert}, J. and {Ettori}, S. and {Ezziati}, M. and {Fabbian}, G. and {Fabricius}, M. and {Fang}, Y. and {Farina}, A. and {Farina}, M. and {Farinelli}, R. and {Farrens}, S. and {Faustini}, F. and {Feltre}, A. and {Ferguson}, A.~M.~N. and {Ferrando}, P. and {Ferrari}, A.~G. and {Ferr{\'e}-Mateu}, A. and {Ferreira}, P.~G. and {Ferreras}, I. and {Ferrero}, I. and {Ferriol}, S. and {Ferruit}, P. and {Filleul}, D. and {Finelli}, F. and {Finkelstein}, S.~L. and {Finoguenov}, A. and {Fiorini}, B. and {Flentge}, F. and {Focardi}, P. and {Fonseca}, J. and {Fontana}, A. and {Fontanot}, F. and {Fornari}, F. and {Fosalba}, P. and {Fossati}, M. and {Fotopoulou}, S. and {Fouchez}, D. and {Fourmanoit}, N. and {Frailis}, M. and {Fraix-Burnet}, D. and {Franceschi}, E. and {Franco}, A. and {Franzetti}, P. and {Freihoefer}, J. and {Frittoli}, G. and {Frugier}, P. -A. and {Frusciante}, N. and {Fumagalli}, A. and {Fumagalli}, M. and {Fumana}, M. and {Fu}, Y. and {Gabarra}, L. and {Galeotta}, S. and {Galluccio}, L. and {Ganga}, K. and {Gao}, H. and {Garc{\'\i}a-Bellido}, J. and {Garcia}, K. and {Gardner}, J.~P. and {Garilli}, B. and {Gaspar-Venancio}, L. -M. and {Gasparetto}, T. and {Gautard}, V. and {Gavazzi}, R. and {Gaztanaga}, E. and {Genolet}, L. and {Genova Santos}, R. and {Gentile}, F. and {George}, K. and {Ghaffari}, Z. and {Giacomini}, F. and {Gianotti}, F. and {Gibb}, G.~P.~S. and {Gillard}, W. and {Gillis}, B. and {Ginolfi}, M. and {Giocoli}, C. and {Girardi}, M. and {Giri}, S.~K. and {Goh}, L.~W.~K. and {G{\'o}mez-Alvarez}, P. and {Gonzalez}, A.~H. and {Gonzalez}, E.~J. and {Gonzalez}, J.~C. and {Gouyou Beauchamps}, S. and {Gozaliasl}, G. and {Gracia-Carpio}, J. and {Grandis}, S. and {Granett}, B.~R. and {Granvik}, M. and {Grazian}, A. and {Gregorio}, A. and {Grenet}, C. and {Grillo}, C. and {Grupp}, F. and {Gruppioni}, C. and {Gruppuso}, A. and {Guerbuez}, C. and {Guerrini}, S. and {Guidi}, M. and {Guillard}, P. and {Gutierrez}, C.~M. and {Guttridge}, P. and {Guzzo}, L. and {Gwyn}, S. and {Haapala}, J. and {Haase}, J. and {Haddow}, C.~R. and {Hailey}, M. and {Hall}, A. and {Hall}, D. and {Hamaus}, N. and {Haridasu}, B.~S. and {Harnois-D{\'e}raps}, J. and {Harper}, C. and {Hartley}, W.~G. and {Hasinger}, G. and {Hassani}, F. and {Hatch}, N.~A. and {Haugan}, S.~V.~H. and {H{\"a}u{\ss}ler}, B. and {Heavens}, A. and {Heisenberg}, L. and {Helmi}, A. and {Helou}, G. and {Hemmati}, S. and {Henares}, K. and {Herent}, O. and {Hern{\'a}ndez-Monteagudo}, C. and {Heuberger}, T. and {Hewett}, P.~C. and {Heydenreich}, S. and {Hildebrandt}, H. and {Hirschmann}, M. and {Hjorth}, J. and {Hoar}, J. and {Hoekstra}, H. and {Holland}, A.~D. and {Holliman}, M.~S. and {Holmes}, W. and {Hook}, I. and {Horeau}, B. and {Hormuth}, F. and {Hornstrup}, A. and {Hosseini}, S. and {Hu}, D. and {Hudelot}, P. and {Hudson}, M.~J. and {Huertas-Company}, M. and {Huff}, E.~M. and {Hughes}, A.~C.~N. and {Humphrey}, A. and {Hunt}, L.~K. and {Huynh}, D.~D. and {Ibata}, R. and {Ichikawa}, K. and {Iglesias-Groth}, S. and {Ilbert}, O. and {Ili{\'c}}, S. and {Ingoglia}, L. and {Iodice}, E. and {Israel}, H. and {Israelsson}, U.~E. and {Izzo}, L. and {Jablonka}, P. and {Jackson}, N. and {Jacobson}, J. and {Jafariyazani}, M. and {Jahnke}, K. and {Jansen}, H. and {Jarvis}, M.~J. and {Jasche}, J. and {Jauzac}, M. and {Jeffrey}, N. and {Jhabvala}, M. and {Jimenez-Teja}, Y. and {Jimenez Mu{\~n}oz}, A. and {Joachimi}, B. and {Johansson}, P.~H. and {Joudaki}, S. and {Jullo}, E. and {Kajava}, J.~J.~E. and {Kang}, Y. and {Kannawadi}, A. and {Kansal}, V. and {Karagiannis}, D. and {K{\"a}rcher}, M. and {Kashlinsky}, A. and {Kazandjian}, M.~V. and {Keck}, F. and {Keih{\"a}nen}, E. and {Kerins}, E. and {Kermiche}, S. and {Khalil}, A. and {Kiessling}, A. and {Kiiveri}, K. and {Kilbinger}, M. and {Kim}, J. and {King}, R. and {Kirkpatrick}, C.~C. and {Kitching}, T. and {Kluge}, M. and {Knabenhans}, M. and {Knapen}, J.~H. and {Knebe}, A. and {Kneib}, J. -P. and {Kohley}, R. and {Koopmans}, L.~V.~E. and {Koskinen}, H. and {Koulouridis}, E. and {Kou}, R. and {Kov{\'a}cs}, A. and {Kova\{{\v{c}}\}i{\'c}}, I. and {Kowalczyk}, A. and {Koyama}, K. and {Kraljic}, K. and {Krause}, O. and {Kruk}, S. and {Kubik}, B. and {Kuchner}, U. and {Kuijken}, K. and {K{\"u}mmel}, M. and {Kunz}, M. and {Kurki-Suonio}, H. and {Lacasa}, F. and {Lacey}, C.~G. and {La Franca}, F. and {Lagarde}, N. and {Lahav}, O. and {Laigle}, C. and {La Marca}, A. and {La Marle}, O. and {Lamine}, B. and {Lam}, M.~C. and {Lan{\c{c}}on}, A. and {Landt}, H. and {Langer}, M. and {Lapi}, A. and {Larcheveque}, C. and {Larsen}, S.~S. and {Lattanzi}, M. and {Laudisio}, F. and {Laugier}, D. and {Laureijs}, R. and {Lavaux}, G. and {Lawrenson}, A. and {Lazanu}, A. and {Lazeyras}, T. and {Le Boulc'h}, Q. and {Le Brun}, A.~M.~C. and {Le Brun}, V. and {Leclercq}, F. and {Lee}, S. and {Le Graet}, J. and {Legrand}, L. and {Leirvik}, K.~N. and {Le Jeune}, M. and {Lembo}, M. and {Le Mignant}, D. and {Lepinzan}, M.~D. and {Lepori}, F. and {Lesci}, G.~F. and {Lesgourgues}, J. and {Leuzzi}, L. and {Levi}, M.~E. and {Liaudat}, T.~I. and {Libet}, G. and {Liebing}, P. and {Ligori}, S. and {Lilje}, P.~B. and {Lin}, C. -C. and {Linde}, D. and {Linder}, E. and {Lindholm}, V. and {Linke}, L. and {Li}, S. -S. and {Liu}, S.~J. and {Lloro}, I. and {Lobo}, F.~S.~N. and {Lodieu}, N. and {Lombardi}, M. and {Lombriser}, L. and {Lonare}, P. and {Longo}, G. and {L{\'o}pez-Caniego}, M. and {Lopez Lopez}, X. and {Alvarez}, J. Lorenzo and {Loureiro}, A. and {Loveday}, J. and {Lusso}, E. and {Macias-Perez}, J. and {Maciaszek}, T. and {Magliocchetti}, M. and {Magnard}, F. and {Magnier}, E.~A. and {Magro}, A. and {Mahler}, G. and {Mainetti}, G. and {Maino}, D. and {Maiorano}, E. and {Maiorano}, E. and {Malavasi}, N. and {Mamon}, G.~A. and {Mancini}, C. and {Mandelbaum}, R. and {Manera}, M. and {Manj{\'o}n-Garc{\'\i}a}, A. and {Mannucci}, F. and {Mansutti}, O. and {Manteiga Outeiro}, M. and {Maoli}, R. and {Maraston}, C. and {Marcin}, S. and {Marcos-Arenal}, P. and {Margalef-Bentabol}, B. and {Marggraf}, O. and {Marinucci}, D. and {Marinucci}, M. and {Markovic}, K. and {Marleau}, F.~R. and {Marpaud}, J. and {Martignac}, J. and {Mart{\'\i}n-Fleitas}, J. and {Martin-Moruno}, P. and {Martin}, E.~L. and {Martinelli}, M. and {Martinet}, N. and {Martin}, H. and {Martins}, C.~J.~A.~P. and {Marulli}, F. and {Massari}, D. and {Massey}, R. and {Masters}, D.~C. and {Matarrese}, S. and {Matsuoka}, Y. and {Matthew}, S. and {Maughan}, B.~J. and {Mauri}, N. and {Maurin}, L. and {Maurogordato}, S. and {McCarthy}, K. and {McConnachie}, A.~W. and {McCracken}, H.~J. and {McDonald}, I. and {McEwen}, J.~D. and {McPartland}, C.~J.~R. and {Medinaceli}, E. and {Mehta}, V. and {Mei}, S. and {Melchior}, M. and {Melin}, J. -B. and {M{\'e}nard}, B. and {Mendes}, J. and {Mendez-Abreu}, J. and {Meneghetti}, M. and {Mercurio}, A. and {Merlin}, E. and {Metcalf}, R.~B. and {Meylan}, G. and {Migliaccio}, M. and {Mignoli}, M. and {Miller}, L. and {Miluzio}, M. and {Milvang-Jensen}, B. and {Mimoso}, J.~P. and {Miquel}, R. and {Miyatake}, H. and {Mobasher}, B. and {Mohr}, J.~J. and {Monaco}, P. and {Mongui{\'o}}, M. and {Montoro}, A. and {Mora}, A. and {Moradinezhad Dizgah}, A. and {Moresco}, M. and {Moretti}, C. and {Morgante}, G. and {Morisset}, N. and {Moriya}, T.~J. and {Morris}, P.~W. and {Mortlock}, D.~J. and {Moscardini}, L. and {Mota}, D.~F. and {Moustakas}, L.~A. and {Moutard}, T. and {M{\"u}ller}, T. and {Munari}, E. and {Murphree}, G. and {Murray}, C. and {Murray}, N. and {Musi}, P. and {Nadathur}, S. and {Nagam}, B.~C. and {Nagao}, T. and {Naidoo}, K. and {Nakajima}, R. and {Nally}, C. and {Natoli}, P. and {Navarro-Alsina}, A. and {Navarro Girones}, D. and {Neissner}, C. and {Nersesian}, A. and {Nesseris}, S. and {Nguyen-Kim}, H.~N. and {Nicastro}, L. and {Nichol}, R.~C. and {Nielbock}, M. and {Niemi}, S. -M. and {Nieto}, S. and {Nilsson}, K. and {Noller}, J. and {Norberg}, P. and {Nourizonoz}, A. and {Ntelis}, P. and {Nucita}, A.~A. and {Nugent}, P. and {Nunes}, N.~J. and {Nutma}, T. and {Ocampo}, I. and {Odier}, J. and {Oesch}, P.~A. and {Oguri}, M. and {Magalhaes Oliveira}, D. and {Onoue}, M. and {Oosterbroek}, T. and {Oppizzi}, F. and {Ordenovic}, C. and {Osato}, K. and {Pacaud}, F. and {Pace}, F. and {Padilla}, C. and {Paech}, K. and {Pagano}, L. and {Page}, M.~J. and {Palazzi}, E. and {Paltani}, S. and {Pamuk}, S. and {Pandolfi}, S. and {Paoletti}, D. and {Paolillo}, M. and {Papaderos}, P. and {Pardede}, K. and {Parimbelli}, G. and {Parmar}, A. and {Partmann}, C. and {Pasian}, F. and {Passalacqua}, F. and {Paterson}, K. and {Patrizii}, L. and {Pattison}, C. and {Paulino-Afonso}, A. and {Paviot}, R. and {Peacock}, J.~A. and {Pearce}, F.~R. and {Pedersen}, K. and {Peel}, A. and {Peletier}, R.~F. and {Pellejero Ibanez}, M. and {Pello}, R. and {Penny}, M.~T. and {Percival}, W.~J. and {Perez-Garrido}, A. and {Perotto}, L. and {Pettorino}, V. and {Pezzotta}, A. and {Pezzuto}, S. and {Philippon}, A. and {Piersanti}, O. and {Pietroni}, M. and {Piga}, L. and {Pilo}, L. and {Pires}, S. and {Pisani}, A. and {Pizzella}, A. and {Pizzuti}, L. and {Plana}, C. and {Polenta}, G. and {Pollack}, J.~E. and {Poncet}, M. and {P{\"o}ntinen}, M. and {Pool}, P. and {Popa}, L.~A. and {Popa}, V. and {Popp}, J. and {Porciani}, C. and {Porth}, L. and {Potter}, D. and {Poulain}, M. and {Pourtsidou}, A. and {Pozzetti}, L. and {Prandoni}, I. and {Pratt}, G.~W. and {Prezelus}, S. and {Prieto}, E. and {Pugno}, A. and {Quai}, S. and {Quilley}, L. and {Racca}, G.~D. and {Raccanelli}, A. and {R{\'a}cz}, G. and {Radinovi{\'c}}, S. and {Radovich}, M. and {Ragagnin}, A. and {Ragnit}, U. and {Raison}, F. and {Ramos-Chernenko}, N. and {Ranc}, C. and {Raylet}, N. and {Rebolo}, R. and {Refregier}, A. and {Reimberg}, P. and {Reiprich}, T.~H. and {Renk}, F. and {Renzi}, A. and {Retre}, J. and {Revaz}, Y. and {Reyl{\'e}}, C. and {Reynolds}, L. and {Rhodes}, J. and {Ricci}, F. and {Ricci}, M. and {Riccio}, G. and {Ricken}, S.~O. and {Rissanen}, S. and {Risso}, I. and {Rix}, H. -W. and {Robin}, A.~C. and {Rocca-Volmerange}, B. and {Rocci}, P. -F. and {Rodenhuis}, M. and {Rodighiero}, G. and {Rodriguez Monroy}, M. and {Rollins}, R.~P. and {Romanello}, M. and {Roman}, J. and {Romelli}, E. and {Romero-Gomez}, M. and {Roncarelli}, M. and {Rosati}, P. and {Rosset}, C. and {Rossetti}, E. and {Roster}, W. and {Rottgering}, H.~J.~A. and {Rozas-Fern{\'a}ndez}, A. and {Ruane}, K. and {Rubino-Martin}, J.~A. and {Rudolph}, A. and {Ruppin}, F. and {Rusholme}, B. and {Sacquegna}, S. and {S{\'a}ez-Casares}, I. and {Saga}, S. and {Saglia}, R. and {Sahl{\'e}n}, M. and {Saifollahi}, T. and {Sakr}, Z. and {Salvalaggio}, J. and {Salvaterra}, R. and {Salvati}, L. and {Salvato}, M. and {Salvignol}, J. -C. and {S{\'a}nchez}, A.~G. and {Sanchez}, E. and {Sanders}, D.~B. and {Sapone}, D. and {Saponara}, M. and {Sarpa}, E. and {Sarron}, F. and {Sartori}, S. and {Sassolas}, B. and {Sauniere}, L. and {Sauvage}, M. and {Sawicki}, M. and {Scaramella}, R. and {Scarlata}, C. and {Scharr{\'e}}, L. and {Schaye}, J. and {Schewtschenko}, J.~A. and {Schindler}, J. -T. and {Schinnerer}, E. and {Schirmer}, M. and {Schmidt}, F. and {Schmidt}, F. and {Schmidt}, M. and {Schneider}, A. and {Schneider}, M. and {Schneider}, P. and {Sch{\"o}neberg}, N. and {Schrabback}, T. and {Schultheis}, M. and {Schulz}, S. and {Schwartz}, J. and {Sciotti}, D. and {Scodeggio}, M. and {Scognamiglio}, D. and {Scott}, D. and {Scottez}, V. and {Secroun}, A. and {Sefusatti}, E. and {Seidel}, G. and {Seiffert}, M. and {Sellentin}, E. and {Selwood}, M. and {Semboloni}, E. and {Sereno}, M. and {Serjeant}, S. and {Serrano}, S. and {Shankar}, F. and {Sharples}, R.~M. and {Short}, A. and {Shulevski}, A. and {Shuntov}, M. and {Sias}, M. and {Sikkema}, G. and {Silvestri}, A. and {Simon}, P. and {Sirignano}, C. and {Sirri}, G. and {Skottfelt}, J. and {Slezak}, E. and {Sluse}, D. and {Smith}, G.~P. and {Smith}, L.~C. and {Smith}, R.~E. and {Smit}, S.~J.~A. and {Soldano}, F. and {Solheim}, B.~G.~B. and {Sorce}, J.~G. and {Sorrenti}, F. and {Soubrie}, E. and {Spinoglio}, L. and {Spurio Mancini}, A. and {Stadel}, J. and {Stagnaro}, L. and {Stanco}, L. and {Stanford}, S.~A. and {Starck}, J. -L. and {Stassi}, P. and {Steinwagner}, J. and {Stern}, D. and {Stone}, C. and {Strada}, P. and {Strafella}, F. and {Stramaccioni}, D. and {Surace}, C. and {Sureau}, F. and {Suyu}, S.~H. and {Swindells}, I. and {Szafraniec}, M. and {Szapudi}, I. and {Taamoli}, S. and {Talia}, M. and {Tallada-Cresp{\'\i}}, P. and {Tanidis}, K. and {Tao}, C. and {Tarr{\'\i}o}, P. and {Tavagnacco}, D. and {Taylor}, A.~N. and {Taylor}, J.~E. and {Taylor}, P.~L. and {Teixeira}, E.~M. and {Tenti}, M. and {Teodoro Idiago}, P. and {Teplitz}, H.~I. and {Tereno}, I. and {Tessore}, N. and {Testa}, V. and {Testera}, G. and {Tewes}, M. and {Teyssier}, R. and {Theret}, N. and {Thizy}, C. and {Thomas}, P.~D. and {Toba}, Y. and {Toft}, S. and {Toledo-Moreo}, R. and {Tolstoy}, E. and {Tommasi}, E. and {Torbaniuk}, O. and {Torradeflot}, F. and {Tortora}, C. and {Tosi}, S. and {Tosti}, S. and {Trifoglio}, M. and {Troja}, A. and {Trombetti}, T. and {Tronconi}, A. and {Tsedrik}, M. and {Tsyganov}, A. and {Tucci}, M. and {Tutusaus}, I. and {Uhlemann}, C. and {Ulivi}, L. and {Urbano}, M. and {Vacher}, L. and {Vaillon}, L. and {Valdes}, I. and {Valentijn}, E.~A. and {Valenziano}, L. and {Valieri}, C. and {Valiviita}, J. and {Van den Broeck}, M. and {Vassallo}, T. and {Vavrek}, R. and {Venemans}, B. and {Venhola}, A. and {Ventura}, S. and {Verdoes Kleijn}, G. and {Vergani}, D. and {Verma}, A. and {Vernizzi}, F. and {Veropalumbo}, A. and {Verza}, G. and {Vescovi}, C. and {Vibert}, D. and {Viel}, M. and {Vielzeuf}, P. and {Viglione}, C. and {Viitanen}, A. and {Villaescusa-Navarro}, F. and {Vinciguerra}, S. and {Visticot}, F. and {Voggel}, K. and {von Wietersheim-Kramsta}, M. and {Vriend}, W.~J. and {Wachter}, S. and {Walmsley}, M. and {Walth}, G. and {Walton}, D.~M. and {Walton}, N.~A. and {Wander}, M. and {Wang}, L. and {Wang}, Y. and {Weaver}, J.~R. and {Weller}, J. and {Whalen}, D.~J. and {Wiesmann}, M. and {Wilde}, J. and {Williams}, O.~R. and {Winther}, H. -A. and {Wittje}, A. and {Wong}, J.~H.~W. and {Wright}, A.~H. and {Yankelevich}, V. and {Yeung}, H.~W. and {Youles}, S. and {Yung}, L.~Y.~A. and {Zacchei}, A. and {Zalesky}, L. and {Zamorani}, G. and {Zamorano Vitorelli}, A. and {Zanoni Marc}, M. and {Zennaro}, M. and {Zerbi}, F.~M. and {Zinchenko}, I.~A. and {Zoubian}, J. and {Zucca}, E. and {Zumalacarregui}, M.},
        title = "{Euclid. I. Overview of the Euclid mission}",
      journal = {arXiv e-prints},
         year = 2024,
        month = may,
          eid = {arXiv:2405.13491},
        pages = {arXiv:2405.13491},
          doi = {10.48550/arXiv.2405.13491},
archivePrefix = {arXiv},
       eprint = {2405.13491},
 primaryClass = {astro-ph.CO},
       adsurl = {https://ui.adsabs.harvard.edu/abs/2024arXiv240513491E}
}

@ARTICLE{EIGER,
       author = {{Kashino}, Daichi and {Lilly}, Simon J. and {Matthee}, Jorryt and {Eilers}, Anna-Christina and {Mackenzie}, Ruari and {Bordoloi}, Rongmon and {Simcoe}, Robert A.},
        title = "{EIGER. I. A Large Sample of [O III]-emitting Galaxies at 5.3 < z < 6.9 and Direct Evidence for Local Reionization by Galaxies}",
      journal = {\apj},
         year = 2023,
        month = jun,
       volume = {950},
       number = {1},
          eid = {66},
        pages = {66},
          doi = {10.3847/1538-4357/acc588},
archivePrefix = {arXiv},
       eprint = {2211.08254},
 primaryClass = {astro-ph.GA},
       adsurl = {https://ui.adsabs.harvard.edu/abs/2023ApJ...950...66K}
}

@ARTICLE{Bruzual_Charlot_2003,
   author = {{Bruzual}, G. and {Charlot}, S.},
    title = "{Stellar population synthesis at the resolution of 2003}",
  journal = {\mnras},
   eprint = {astro-ph/0309134},
     year = 2003,
    month = oct,
   volume = 344,
    pages = {1000-1028},
      doi = {10.1046/j.1365-8711.2003.06897.x},
   adsurl = {http://adsabs.harvard.edu/abs/2003MNRAS.344.1000B}
}

@ARTICLE{Hopkins_etal_2007,
   author = {{Hopkins}, P.~F. and {Richards}, G.~T. and {Hernquist}, L.},
    title = "{An Observational Determination of the Bolometric Quasar Luminosity Function}",
  journal = {\apj},
   eprint = {astro-ph/0605678},
     year = 2007,
    month = jan,
   volume = 654,
    pages = {731-753},
      doi = {10.1086/509629},
   adsurl = {http://adsabs.harvard.edu/abs/2007ApJ...654..731H}
}

@ARTICLE{Horne_1986,
   author = {{Horne}, K.},
    title = "{An optimal extraction algorithm for CCD spectroscopy}",
  journal = {\pasp},
     year = 1986,
    month = jun,
   volume = 98,
    pages = {609-617},
      doi = {10.1086/131801},
   adsurl = {http://adsabs.harvard.edu/abs/1986PASP...98..609H}
}

@ARTICLE{Astropy_2022,
       author = {{Astropy Collaboration} and {Price-Whelan}, Adrian M. and {Lim}, Pey Lian and {Earl}, Nicholas and {Starkman}, Nathaniel and {Bradley}, Larry and {Shupe}, David L. and {Patil}, Aarya A. and {Corrales}, Lia and {Brasseur}, C.~E. and {N{\"o}the}, Maximilian and {Donath}, Axel and {Tollerud}, Erik and {Morris}, Brett M. and {Ginsburg}, Adam and {Vaher}, Eero and {Weaver}, Benjamin A. and {Tocknell}, James and {Jamieson}, William and {van Kerkwijk}, Marten H. and {Robitaille}, Thomas P. and {Merry}, Bruce and {Bachetti}, Matteo and {G{\"u}nther}, H. Moritz and {Aldcroft}, Thomas L. and {Alvarado-Montes}, Jaime A. and {Archibald}, Anne M. and {B{\'o}di}, Attila and {Bapat}, Shreyas and {Barentsen}, Geert and {Baz{\'a}n}, Juanjo and {Biswas}, Manish and {Boquien}, M{\'e}d{\'e}ric and {Burke}, D.~J. and {Cara}, Daria and {Cara}, Mihai and {Conroy}, Kyle E. and {Conseil}, Simon and {Craig}, Matthew W. and {Cross}, Robert M. and {Cruz}, Kelle L. and {D'Eugenio}, Francesco and {Dencheva}, Nadia and {Devillepoix}, Hadrien A.~R. and {Dietrich}, J{\"o}rg P. and {Eigenbrot}, Arthur Davis and {Erben}, Thomas and {Ferreira}, Leonardo and {Foreman-Mackey}, Daniel and {Fox}, Ryan and {Freij}, Nabil and {Garg}, Suyog and {Geda}, Robel and {Glattly}, Lauren and {Gondhalekar}, Yash and {Gordon}, Karl D. and {Grant}, David and {Greenfield}, Perry and {Groener}, Austen M. and {Guest}, Steve and {Gurovich}, Sebastian and {Handberg}, Rasmus and {Hart}, Akeem and {Hatfield-Dodds}, Zac and {Homeier}, Derek and {Hosseinzadeh}, Griffin and {Jenness}, Tim and {Jones}, Craig K. and {Joseph}, Prajwel and {Kalmbach}, J. Bryce and {Karamehmetoglu}, Emir and {Ka{\l}uszy{\'n}ski}, Miko{\l}aj and {Kelley}, Michael S.~P. and {Kern}, Nicholas and {Kerzendorf}, Wolfgang E. and {Koch}, Eric W. and {Kulumani}, Shankar and {Lee}, Antony and {Ly}, Chun and {Ma}, Zhiyuan and {MacBride}, Conor and {Maljaars}, Jakob M. and {Muna}, Demitri and {Murphy}, N.~A. and {Norman}, Henrik and {O'Steen}, Richard and {Oman}, Kyle A. and {Pacifici}, Camilla and {Pascual}, Sergio and {Pascual-Granado}, J. and {Patil}, Rohit R. and {Perren}, Gabriel I. and {Pickering}, Timothy E. and {Rastogi}, Tanuj and {Roulston}, Benjamin R. and {Ryan}, Daniel F. and {Rykoff}, Eli S. and {Sabater}, Jose and {Sakurikar}, Parikshit and {Salgado}, Jes{\'u}s and {Sanghi}, Aniket and {Saunders}, Nicholas and {Savchenko}, Volodymyr and {Schwardt}, Ludwig and {Seifert-Eckert}, Michael and {Shih}, Albert Y. and {Jain}, Anany Shrey and {Shukla}, Gyanendra and {Sick}, Jonathan and {Simpson}, Chris and {Singanamalla}, Sudheesh and {Singer}, Leo P. and {Singhal}, Jaladh and {Sinha}, Manodeep and {Sip{\H{o}}cz}, Brigitta M. and {Spitler}, Lee R. and {Stansby}, David and {Streicher}, Ole and {{\v{S}}umak}, Jani and {Swinbank}, John D. and {Taranu}, Dan S. and {Tewary}, Nikita and {Tremblay}, Grant R. and {de Val-Borro}, Miguel and {Van Kooten}, Samuel J. and {Vasovi{\'c}}, Zlatan and {Verma}, Shresth and {de Miranda Cardoso}, Jos{\'e} Vin{\'\i}cius and {Williams}, Peter K.~G. and {Wilson}, Tom J. and {Winkel}, Benjamin and {Wood-Vasey}, W.~M. and {Xue}, Rui and {Yoachim}, Peter and {Zhang}, Chen and {Zonca}, Andrea and {Astropy Project Contributors}},
        title = "{The Astropy Project: Sustaining and Growing a Community-oriented Open-source Project and the Latest Major Release (v5.0) of the Core Package}",
      journal = {\apj},
         year = 2022,
        month = aug,
       volume = {935},
       number = {2},
          eid = {167},
        pages = {167},
          doi = {10.3847/1538-4357/ac7c74},
archivePrefix = {arXiv},
       eprint = {2206.14220},
 primaryClass = {astro-ph.IM},
       adsurl = {https://ui.adsabs.harvard.edu/abs/2022ApJ...935..167A}
}

@Article{Hunter_2007_Matplotlib,
  Author    = {Hunter, J. D.},
  Title     = {Matplotlib: A 2D graphics environment},
  Journal   = {Computing in Science \& Engineering},
  Volume    = {9},
  Number    = {3},
  Pages     = {90--95},
  publisher = {IEEE COMPUTER SOC},
  doi       = {10.1109/MCSE.2007.55},
  year      = 2007
}

@Article{Harris_2020_Numpy,
 title         = {Array programming with {NumPy}},
 author        = {Charles R. Harris and K. Jarrod Millman and St{\'{e}}fan J.
                 van der Walt and Ralf Gommers and Pauli Virtanen and David
                 Cournapeau and Eric Wieser and Julian Taylor and Sebastian
                 Berg and Nathaniel J. Smith and Robert Kern and Matti Picus
                 and Stephan Hoyer and Marten H. van Kerkwijk and Matthew
                 Brett and Allan Haldane and Jaime Fern{\'{a}}ndez del
                 R{\'{i}}o and Mark Wiebe and Pearu Peterson and Pierre
                 G{\'{e}}rard-Marchant and Kevin Sheppard and Tyler Reddy and
                 Warren Weckesser and Hameer Abbasi and Christoph Gohlke and
                 Travis E. Oliphant},
 year          = {2020},
 month         = sep,
 journal       = {Nature},
 volume        = {585},
 number        = {7825},
 pages         = {357--362},
 doi           = {10.1038/s41586-020-2649-2},
 publisher     = {Springer Science and Business Media {LLC}},
 url           = {https://doi.org/10.1038/s41586-020-2649-2}
}

@ARTICLE{SciPy_2020,
  author  = {Virtanen, Pauli and Gommers, Ralf and Oliphant, Travis E. and
            Haberland, Matt and Reddy, Tyler and Cournapeau, David and
            Burovski, Evgeni and Peterson, Pearu and Weckesser, Warren and
            Bright, Jonathan and {van der Walt}, St{\'e}fan J. and
            Brett, Matthew and Wilson, Joshua and Millman, K. Jarrod and
            Mayorov, Nikolay and Nelson, Andrew R. J. and Jones, Eric and
            Kern, Robert and Larson, Eric and Carey, C J and
            Polat, {\.I}lhan and Feng, Yu and Moore, Eric W. and
            {VanderPlas}, Jake and Laxalde, Denis and Perktold, Josef and
            Cimrman, Robert and Henriksen, Ian and Quintero, E. A. and
            Harris, Charles R. and Archibald, Anne M. and
            Ribeiro, Ant{\^o}nio H. and Pedregosa, Fabian and
            {van Mulbregt}, Paul and {SciPy 1.0 Contributors}},
  title   = {{{SciPy} 1.0: Fundamental Algorithms for Scientific
            Computing in Python}},
  journal = {Nature Methods},
  year    = {2020},
  volume  = {17},
  pages   = {261--272},
  adsurl  = {https://rdcu.be/b08Wh},
  doi     = {10.1038/s41592-019-0686-2},
}

@misc{Photoutils_2025,
  author       = {Larry Bradley and
                  Brigitta Sip{\H o}cz and
                  Thomas Robitaille and
                  Erik Tollerud and
                  Z\`e Vin{\'{\i}}cius and
                  Christoph Deil and
                  Kyle Barbary and
                  Tom J Wilson and
                  Ivo Busko and
                  Axel Donath and
                  Hans Moritz G{\"u}nther and
                  Mihai Cara and
                  P. L. Lim and
                  Sebastian Me{\ss}linger and
                  Zach Burnett and
                  Simon Conseil and
                  Michael Droettboom and
                  Azalee Bostroem and
                  E. M. Bray and
                  Lars Andersen Bratholm and
                  William Jamieson and
                  Adam Ginsburg and
                  Geert Barentsen and
                  Matt Craig and
                  Sergio Pascual and
                  Shivangee Rathi and
                  Marshall Perrin and
                  Brett M. Morris},
  title        = {astropy/photutils: 2.2.0},
  month        = feb,
  year         = 2025,
  publisher    = {Zenodo},
  version      = {2.2.0},
  doi          = {10.5281/zenodo.14889440},
  url          = {https://doi.org/10.5281/zenodo.14889440},
  swhid        = {swh:1:dir:11159107f27a28985192ed1118b1f2055709d093
                   ;origin=https://doi.org/10.5281/zenodo.596036;visi
                   t=swh:1:snp:ae8c4a55d349d43e53cfe9ce92e678fcfe840f
                   3b;anchor=swh:1:rel:0117f67e8888adcdfc85308287dd9c
                   854b466389;path=astropy-photutils-ffb96c5
                  },
}

@ARTICLE{MaYilun_2025,
       author = {{Ma}, Yilun and {Greene}, Jenny E. and {Setton}, David J. and {Goulding}, Andy D. and {Annunziatella}, Marianna and {Fan}, Xiaohui and {Kokorev}, Vasily and {Labbe}, Ivo and {Li}, Jiaxuan and {Lin}, Xiaojing and {Marchesini}, Danilo and {Matthee}, Jorryt and {Robbins}, Luke and {Sajina}, Anna and {Sawicki}, Marcin and {Telford}, O. Grace},
        title = "{Counting Little Red Dots at $z<4$ with Ground-based Surveys and Spectroscopic Follow-up}",
      journal = {arXiv e-prints},
         year = 2025,
        month = apr,
          eid = {arXiv:2504.08032},
        pages = {arXiv:2504.08032},
          doi = {10.48550/arXiv.2504.08032},
archivePrefix = {arXiv},
       eprint = {2504.08032},
 primaryClass = {astro-ph.GA},
       adsurl = {https://ui.adsabs.harvard.edu/abs/2025arXiv250408032M}
}

@ARTICLE{Hviding_2025,
       author = {{Hviding}, Raphael E. and {de Graaff}, Anna and {Miller}, Tim B. and {Setton}, David J. and {Greene}, Jenny E. and {Labb{\'e}}, Ivo and {Brammer}, Gabriel and {Bezanson}, Rachel and {Boogaard}, Leindert A. and {Cleri}, Nikko J. and {Leja}, Joel and {Maseda}, Michael V. and {McConachie}, Ian and {Matthee}, Jorryt and {Naidu}, Rohan P. and {Oesch}, Pascal A. and {Wang}, Bingjie and {Whitaker}, Katherine E. and {Williams}, Christina C.},
        title = "{RUBIES: A spectroscopic census of little red dots: All point sources with v-shaped continua have broad lines}",
      journal = {\aap},
         year = 2025,
        month = oct,
       volume = {702},
          eid = {A57},
        pages = {A57},
          doi = {10.1051/0004-6361/202555816},
archivePrefix = {arXiv},
       eprint = {2506.05459},
 primaryClass = {astro-ph.GA},
       adsurl = {https://ui.adsabs.harvard.edu/abs/2025A&A...702A..57H}
}

@ARTICLE{Kokorev_2024_Vshape,
       author = {{Kokorev}, Vasily and {Caputi}, Karina I. and {Greene}, Jenny E. and {Dayal}, Pratika and {Trebitsch}, Maxime and {Cutler}, Sam E. and {Fujimoto}, Seiji and {Labb{\'e}}, Ivo and {Miller}, Tim B. and {Iani}, Edoardo and {Navarro-Carrera}, Rafael and {Rinaldi}, Pierluigi},
        title = "{A Census of Photometrically Selected Little Red Dots at 4 < z < 9 in JWST Blank Fields}",
      journal = {\apj},
         year = 2024,
        month = jun,
       volume = {968},
       number = {1},
          eid = {38},
        pages = {38},
          doi = {10.3847/1538-4357/ad4265},
archivePrefix = {arXiv},
       eprint = {2401.09981},
 primaryClass = {astro-ph.GA},
       adsurl = {https://ui.adsabs.harvard.edu/abs/2024ApJ...968...38K}
}

@ARTICLE{Akins_2025_Cosmos_Red,
       author = {{Akins}, Hollis B. and {Casey}, Caitlin M. and {Lambrides}, Erini and {Allen}, Natalie and {Andika}, Irham T. and {Brinch}, Malte and {Champagne}, Jaclyn B. and {Cooper}, Olivia and {Ding}, Xuheng and {Drakos}, Nicole E. and {Faisst}, Andreas and {Finkelstein}, Steven L. and {Franco}, Maximilien and {Fujimoto}, Seiji and {Gentile}, Fabrizio and {Gillman}, Steven and {Gozaliasl}, Ghassem and {Harish}, Santosh and {Hayward}, Christopher C. and {Hirschmann}, Michaela and {Ilbert}, Olivier and {Kartaltepe}, Jeyhan S. and {Kocevski}, Dale D. and {Koekemoer}, Anton M. and {Kokorev}, Vasily and {Liu}, Daizhong and {Long}, Arianna S. and {McCracken}, Henry Joy and {McKinney}, Jed and {Onoue}, Masafusa and {Paquereau}, Louise and {Renzini}, Alvio and {Rhodes}, Jason and {Robertson}, Brant E. and {Shuntov}, Marko and {Silverman}, John D. and {Tanaka}, Takumi S. and {Toft}, Sune and {Trakhtenbrot}, Benny and {Valentino}, Francesco and {Zavala}, Jorge},
        title = "{COSMOS-Web: The Overabundance and Physical Nature of ``Little Red Dots''{\textemdash}Implications for Early Galaxy and SMBH Assembly}",
      journal = {\apj},
         year = 2025,
        month = sep,
       volume = {991},
       number = {1},
          eid = {37},
        pages = {37},
          doi = {10.3847/1538-4357/ade984},
archivePrefix = {arXiv},
       eprint = {2406.10341},
 primaryClass = {astro-ph.GA},
       adsurl = {https://ui.adsabs.harvard.edu/abs/2025ApJ...991...37A}
}

@ARTICLE{Kocevski_2025_Slope,
       author = {{Kocevski}, Dale D. and {Finkelstein}, Steven L. and {Barro}, Guillermo and {Taylor}, Anthony J. and {Calabr{\`o}}, Antonello and {Laloux}, Brivael and {Buchner}, Johannes and {Trump}, Jonathan R. and {Leung}, Gene C.~K. and {Yang}, Guang and {Dickinson}, Mark and {P{\'e}rez-Gonz{\'a}lez}, Pablo G. and {Pacucci}, Fabio and {Inayoshi}, Kohei and {Somerville}, Rachel S. and {McGrath}, Elizabeth J. and {Akins}, Hollis B. and {Bagley}, Micaela B. and {Bowler}, Rebecca A.~A. and {Bisigello}, Laura and {Carnall}, Adam and {Casey}, Caitlin M. and {Cheng}, Yingjie and {Cleri}, Nikko J. and {Costantin}, Luca and {Cullen}, Fergus and {Davis}, Kelcey and {Donnan}, Callum T. and {Dunlop}, James S. and {Ellis}, Richard S. and {Ferguson}, Henry C. and {Fujimoto}, Seiji and {Fontana}, Adriano and {Giavalisco}, Mauro and {Grazian}, Andrea and {Grogin}, Norman A. and {Hathi}, Nimish P. and {Hirschmann}, Michaela and {Huertas-Company}, Marc and {Holwerda}, Benne W. and {Illingworth}, Garth and {Juneau}, St{\'e}phanie and {Kartaltepe}, Jeyhan S. and {Koekemoer}, Anton M. and {Li}, Wenxiu and {Lucas}, Ray A. and {Magee}, Dan and {Mason}, Charlotte and {McLeod}, Derek J. and {McLure}, Ross J. and {Napolitano}, Lorenzo and {Papovich}, Casey and {Pirzkal}, Nor and {Rodighiero}, Giulia and {Santini}, Paola and {Wilkins}, Stephen M. and {Yung}, L.~Y. Aaron},
        title = "{The Rise of Faint, Red Active Galactic Nuclei at z > 4: A Sample of Little Red Dots in the JWST Extragalactic Legacy Fields}",
      journal = {\apj},
         year = 2025,
        month = jun,
       volume = {986},
       number = {2},
          eid = {126},
        pages = {126},
          doi = {10.3847/1538-4357/adbc7d},
archivePrefix = {arXiv},
       eprint = {2404.03576},
 primaryClass = {astro-ph.GA},
       adsurl = {https://ui.adsabs.harvard.edu/abs/2025ApJ...986..126K}
}

@ARTICLE{ShenYue_2024_NEXUS,
       author = {{Shen}, Yue and {Zhuang}, Ming-Yang and {Li}, Junyao and {Burgasser}, Adam J. and {Fan}, Xiaohui and {Greene}, Jenny E. and {Narayan}, Gautham and {Shapley}, Alice E. and {Sun}, Fengwu and {Wang}, Feige and {Yang}, Qian},
        title = "{NEXUS: the North ecliptic pole EXtragalactic Unified Survey}",
      journal = {arXiv e-prints},
         year = 2024,
        month = aug,
          eid = {arXiv:2408.12713},
        pages = {arXiv:2408.12713},
          doi = {10.48550/arXiv.2408.12713},
archivePrefix = {arXiv},
       eprint = {2408.12713},
 primaryClass = {astro-ph.GA},
       adsurl = {https://ui.adsabs.harvard.edu/abs/2024arXiv240812713S}
}

@ARTICLE{ZhuangMingyang_2026_NEXUS_EDR,
       author = {{Zhuang}, Ming-Yang and {Wang}, Feige and {Sun}, Fengwu and {Shen}, Yue and {Li}, Junyao and {Burgasser}, Adam J. and {Fan}, Xiaohui and {Greene}, Jenny E. and {Narayan}, Gautham and {Shapley}, Alice E. and {Yang}, Qian},
        title = "{NEXUS Early Data Release: NIRCam Imaging and WFSS Spectroscopy from the First (Partial) Wide Epoch}",
      journal = {\apjs},
         year = 2026,
        month = feb,
       volume = {282},
       number = {2},
          eid = {54},
        pages = {54},
          doi = {10.3847/1538-4365/ae2d05},
archivePrefix = {arXiv},
       eprint = {2411.06372},
 primaryClass = {astro-ph.GA},
       adsurl = {https://ui.adsabs.harvard.edu/abs/2026ApJS..282...54Z}
}

@ARTICLE{Labbe_2025_Vshape_UNCOVER,
       author = {{Labbe}, Ivo and {Greene}, Jenny E. and {Bezanson}, Rachel and {Fujimoto}, Seiji and {Furtak}, Lukas J. and {Goulding}, Andy D. and {Matthee}, Jorryt and {Naidu}, Rohan P. and {Oesch}, Pascal A. and {Atek}, Hakim and {Brammer}, Gabriel and {Chemerynska}, Iryna and {Coe}, Dan and {Cutler}, Sam E. and {Dayal}, Pratika and {Feldmann}, Robert and {Franx}, Marijn and {Glazebrook}, Karl and {Leja}, Joel and {Maseda}, Michael and {Marchesini}, Danilo and {Nanayakkara}, Themiya and {Nelson}, Erica J. and {Pan}, Richard and {Papovich}, Casey and {Price}, Sedona H. and {Suess}, Katherine A. and {Wang}, Bingjie and {Weaver}, John R. and {Whitaker}, Katherine E. and {Williams}, Christina C. and {Zitrin}, Adi},
        title = "{UNCOVER: Candidate Red Active Galactic Nuclei at 3 < z < 7 with JWST and ALMA}",
      journal = {\apj},
         year = 2025,
        month = jan,
       volume = {978},
       number = {1},
          eid = {92},
        pages = {92},
          doi = {10.3847/1538-4357/ad3551},
archivePrefix = {arXiv},
       eprint = {2306.07320},
 primaryClass = {astro-ph.GA},
       adsurl = {https://ui.adsabs.harvard.edu/abs/2025ApJ...978...92L}
}

@ARTICLE{Greene_2024_Vshape_UNCOVER,
       author = {{Greene}, Jenny E. and {Labbe}, Ivo and {Goulding}, Andy D. and {Furtak}, Lukas J. and {Chemerynska}, Iryna and {Kokorev}, Vasily and {Dayal}, Pratika and {Volonteri}, Marta and {Williams}, Christina C. and {Wang}, Bingjie and {Setton}, David J. and {Burgasser}, Adam J. and {Bezanson}, Rachel and {Atek}, Hakim and {Brammer}, Gabriel and {Cutler}, Sam E. and {Feldmann}, Robert and {Fujimoto}, Seiji and {Glazebrook}, Karl and {de Graaff}, Anna and {Khullar}, Gourav and {Leja}, Joel and {Marchesini}, Danilo and {Maseda}, Michael V. and {Matthee}, Jorryt and {Miller}, Tim B. and {Naidu}, Rohan P. and {Nanayakkara}, Themiya and {Oesch}, Pascal A. and {Pan}, Richard and {Papovich}, Casey and {Price}, Sedona H. and {van Dokkum}, Pieter and {Weaver}, John R. and {Whitaker}, Katherine E. and {Zitrin}, Adi},
        title = "{UNCOVER Spectroscopy Confirms the Surprising Ubiquity of Active Galactic Nuclei in Red Sources at z > 5}",
      journal = {\apj},
         year = 2024,
        month = mar,
       volume = {964},
       number = {1},
          eid = {39},
        pages = {39},
          doi = {10.3847/1538-4357/ad1e5f},
archivePrefix = {arXiv},
       eprint = {2309.05714},
 primaryClass = {astro-ph.GA},
       adsurl = {https://ui.adsabs.harvard.edu/abs/2024ApJ...964...39G}
}

@ARTICLE{ZhuangMingyang_2026_NEXUS_LRD,
       author = {{Zhuang}, Ming-Yang and {Li}, Junyao and {Shen}, Yue and {Lin}, Xiaojing and {Shapley}, Alice E. and {Wang}, Feige and {Wu}, Qiaoya and {Yang}, Qian},
        title = "{NEXUS: A Spectroscopic Census of Broad-line AGNs and Little Red Dots at 3 {\ensuremath{\lesssim}} z {\ensuremath{\lesssim}} 6}",
      journal = {\apj},
         year = 2026,
        month = mar,
       volume = {999},
       number = {1},
          eid = {31},
        pages = {31},
          doi = {10.3847/1538-4357/ae3612},
archivePrefix = {arXiv},
       eprint = {2505.20393},
 primaryClass = {astro-ph.GA},
       adsurl = {https://ui.adsabs.harvard.edu/abs/2026ApJ...999...31Z}
}

@ARTICLE{Barro_2024,
       author = {{Barro}, Guillermo and {P{\'e}rez-Gonz{\'a}lez}, Pablo G. and {Kocevski}, Dale D. and {McGrath}, Elizabeth J. and {Trump}, Jonathan R. and {Simons}, Raymond C. and {Somerville}, Rachel S. and {Yung}, L.~Y. Aaron and {Arrabal Haro}, Pablo and {Akins}, Hollis B. and {Bagley}, Michaela B. and {Cleri}, Nikko J. and {Costantin}, Luca and {Davis}, Kelcey and {Dickinson}, Mark and {Finkelstein}, Steve L. and {Giavalisco}, Mauro and {G{\'o}mez-Guijarro}, Carlos and {Hathi}, Nimish P. and {Hirschmann}, Michaela and {Holwerda}, Benne W. and {Huertas-Company}, Marc and {Kartaltepe}, Jeyhan S. and {Koekemoer}, Anton M. and {Lucas}, Ray A. and {Papovich}, Casey and {Pirzkal}, Nor and {Seill{\'e}}, Lise-Marie and {Tacchella}, Sandro and {Wuyts}, Stijn and {Wilkins}, Stephen M. and {de la Vega}, Alexander and {Yang}, Guang and {Zavala}, Jorge A.},
        title = "{Extremely Red Galaxies at z = 5{\textendash}9 with MIRI and NIRSpec: Dusty Galaxies or Obscured Active Galactic Nuclei?}",
      journal = {\apj},
         year = 2024,
        month = mar,
       volume = {963},
       number = {2},
          eid = {128},
        pages = {128},
          doi = {10.3847/1538-4357/ad167e},
archivePrefix = {arXiv},
       eprint = {2305.14418},
 primaryClass = {astro-ph.GA},
       adsurl = {https://ui.adsabs.harvard.edu/abs/2024ApJ...963..128B}
}

@ARTICLE{Matthee_2024,
       author = {{Matthee}, Jorryt and {Naidu}, Rohan P. and {Brammer}, Gabriel and {Chisholm}, John and {Eilers}, Anna-Christina and {Goulding}, Andy and {Greene}, Jenny and {Kashino}, Daichi and {Labbe}, Ivo and {Lilly}, Simon J. and {Mackenzie}, Ruari and {Oesch}, Pascal A. and {Weibel}, Andrea and {Wuyts}, Stijn and {Xiao}, Mengyuan and {Bordoloi}, Rongmon and {Bouwens}, Rychard and {van Dokkum}, Pieter and {Illingworth}, Garth and {Kramarenko}, Ivan and {Maseda}, Michael V. and {Mason}, Charlotte and {Meyer}, Romain A. and {Nelson}, Erica J. and {Reddy}, Naveen A. and {Shivaei}, Irene and {Simcoe}, Robert A. and {Yue}, Minghao},
        title = "{Little Red Dots: An Abundant Population of Faint Active Galactic Nuclei at z {\ensuremath{\sim}} 5 Revealed by the EIGER and FRESCO JWST Surveys}",
      journal = {\apj},
         year = 2024,
        month = mar,
       volume = {963},
       number = {2},
          eid = {129},
        pages = {129},
          doi = {10.3847/1538-4357/ad2345},
archivePrefix = {arXiv},
       eprint = {2306.05448},
 primaryClass = {astro-ph.GA},
       adsurl = {https://ui.adsabs.harvard.edu/abs/2024ApJ...963..129M}
}

@ARTICLE{ZhuangMingyang_2026_NEXUS_QR,
       author = {{Zhuang}, Ming-Yang and {Shen}, Yue and {Pan}, Zhiwei and {Hu}, Lei and {Burgasser}, Adam J. and {Coulter}, David A. and {Greene}, Jenny E. and {Li}, Junyao and {Wang}, Feige},
        title = "{NEXUS: Quick Release Notes}",
      journal = {arXiv e-prints},
         year = 2026,
        month = mar,
          eid = {arXiv:2603.04586},
        pages = {arXiv:2603.04586},
          doi = {10.48550/arXiv.2603.04586},
archivePrefix = {arXiv},
       eprint = {2603.04586},
 primaryClass = {astro-ph.IM},
       adsurl = {https://ui.adsabs.harvard.edu/abs/2026arXiv260304586Z}
}

@ARTICLE{ShenXuejian_2020,
       author = {{Shen}, Xuejian and {Hopkins}, Philip F. and {Faucher-Gigu{\`e}re}, Claude-Andr{\'e} and {Alexander}, D.~M. and {Richards}, Gordon T. and {Ross}, Nicholas P. and {Hickox}, R.~C.},
        title = "{The bolometric quasar luminosity function at z = 0-7}",
      journal = {\mnras},
         year = 2020,
        month = jan,
       volume = {495},
       number = {3},
        pages = {3252-3275},
          doi = {10.1093/mnras/staa1381},
archivePrefix = {arXiv},
       eprint = {2001.02696},
 primaryClass = {astro-ph.GA},
       adsurl = {https://ui.adsabs.harvard.edu/abs/2020MNRAS.495.3252S}
}

@ARTICLE{Gehrels_1986,
       author = {{Gehrels}, N.},
        title = "{Confidence Limits for Small Numbers of Events in Astrophysical Data}",
      journal = {\apj},
         year = 1986,
        month = apr,
       volume = {303},
        pages = {336},
          doi = {10.1086/164079},
       adsurl = {https://ui.adsabs.harvard.edu/abs/1986ApJ...303..336G}
}

@ARTICLE{deGraaff_2025,
       author = {{de Graaff}, Anna and {Hviding}, Raphael E. and {Naidu}, Rohan P. and {Greene}, Jenny E. and {Miller}, Tim B. and {Leja}, Joel and {Matthee}, Jorryt and {Brammer}, Gabriel and {Katz}, Harley and {Bezanson}, Rachel and {Boogaard}, Leindert A. and {Bose}, Sownak and {Chisholm}, John and {Cleri}, Nikko J. and {Dayal}, Pratika and {Feldmann}, Robert and {Fudamoto}, Yoshinobu and {Fujimoto}, Seiji and {Furtak}, Lukas J. and {Glazebrook}, Karl and {Gottumukkala}, Rashmi and {Heintz}, Kasper E. and {Kokorev}, Vasily and {Labbe}, Ivo and {Maseda}, Michael V. and {McConachie}, Ian and {Nanayakkara}, Themiya and {Nelson}, Erica and {Nowaczyk}, Przemys{\l}aw and {Oesch}, Pascal A. and {Rix}, Hans-Walter and {Setton}, David J. and {Torralba}, Alberto and {Walter}, Fabian and {Wang}, Bingjie and {Weibel}, Andrea and {van der Wel}, Arjen},
        title = "{Little Red Dots host Black Hole Stars: A unified family of gas-reddened AGN revealed by JWST/NIRSpec spectroscopy}",
      journal = {\mnras},
         year = 2026,
          doi = {10.1093/mnras/stag1567},
archivePrefix = {arXiv},
       eprint = {2511.21820},
 primaryClass = {astro-ph.GA},
       adsurl = {https://ui.adsabs.harvard.edu/abs/2025arXiv251121820D}
}

@ARTICLE{Naidu_2025,
       author = {{Naidu}, Rohan P. and {Matthee}, Jorryt and {Katz}, Harley and {de Graaff}, Anna and {Oesch}, Pascal and {Smith}, Aaron and {Greene}, Jenny E. and {Brammer}, Gabriel and {Weibel}, Andrea and {Hviding}, Raphael and {Chisholm}, John and {Labb\textbackslash'e}, Ivo and {Simcoe}, Robert A. and {Witten}, Callum and {Atek}, Hakim and {Baggen}, Josephine F.~W. and {Belli}, Sirio and {Bezanson}, Rachel and {Boogaard}, Leindert A. and {Bose}, Sownak and {Covelo-Paz}, Alba and {Dayal}, Pratika and {Fudamoto}, Yoshinobu and {Furtak}, Lukas J. and {Giovinazzo}, Emma and {Goulding}, Andy and {Gronke}, Max and {Heintz}, Kasper E. and {Hirschmann}, Michaela and {Illingworth}, Garth and {Inoue}, Akio K. and {Johnson}, Benjamin D. and {Leja}, Joel and {Leonova}, Ecaterina and {McConachie}, Ian and {Maseda}, Michael V. and {Natarajan}, Priyamvada and {Nelson}, Erica and {Setton}, David J. and {Shivaei}, Irene and {Sobral}, David and {Stefanon}, Mauro and {Tacchella}, Sandro and {Toft}, Sune and {Torralba}, Alberto and {van Dokkum}, Pieter and {van der Wel}, Arjen and {Volonteri}, Marta and {Walter}, Fabian and {Wang}, Bingjie and {Watson}, Darach},
        title = "{A ``Black Hole Star'' Reveals the Remarkable Gas-Enshrouded Hearts of the Little Red Dots}",
      journal = {arXiv e-prints},
         year = 2025,
        month = mar,
          eid = {arXiv:2503.16596},
        pages = {arXiv:2503.16596},
          doi = {10.48550/arXiv.2503.16596},
archivePrefix = {arXiv},
       eprint = {2503.16596},
 primaryClass = {astro-ph.GA},
       adsurl = {https://ui.adsabs.harvard.edu/abs/2025arXiv250316596N}
}

@ARTICLE{deGraaff_2025_Cliff,
       author = {{de Graaff}, Anna and {Rix}, Hans-Walter and {Naidu}, Rohan P. and {Labb{\'e}}, Ivo and {Wang}, Bingjie and {Leja}, Joel and {Matthee}, Jorryt and {Katz}, Harley and {Greene}, Jenny E. and {Hviding}, Raphael E. and {Baggen}, Josephine and {Bezanson}, Rachel and {Boogaard}, Leindert A. and {Brammer}, Gabriel and {Dayal}, Pratika and {van Dokkum}, Pieter and {Goulding}, Andy D. and {Hirschmann}, Michaela and {Maseda}, Michael V. and {McConachie}, Ian and {Miller}, Tim B. and {Nelson}, Erica and {Oesch}, Pascal A. and {Setton}, David J. and {Shivaei}, Irene and {Weibel}, Andrea and {Whitaker}, Katherine E. and {Williams}, Christina C.},
        title = "{A remarkable ruby: Absorption in dense gas, rather than evolved stars, drives the extreme Balmer break of a little red dot at z = 3.5}",
      journal = {\aap},
         year = 2025,
        month = sep,
       volume = {701},
          eid = {A168},
        pages = {A168},
          doi = {10.1051/0004-6361/202554681},
archivePrefix = {arXiv},
       eprint = {2503.16600},
 primaryClass = {astro-ph.GA},
       adsurl = {https://ui.adsabs.harvard.edu/abs/2025A&A...701A.168D}
}

@ARTICLE{Setton_2025,
       author = {{Setton}, David J. and {Greene}, Jenny E. and {Spilker}, Justin S. and {Williams}, Christina C. and {Labb{\'e}}, Ivo and {Ma}, Yilun and {Wang}, Bingjie and {Whitaker}, Katherine E. and {Leja}, Joel and {de Graaff}, Anna and {Alberts}, Stacey and {Bezanson}, Rachel and {Boogaard}, Leindert A. and {Brammer}, Gabriel and {Cutler}, Sam E. and {Cleri}, Nikko J. and {Cooper}, Olivia R. and {Dayal}, Pratika and {Fujimoto}, Seiji and {Furtak}, Lukas J. and {Goulding}, Andy D. and {Hirschmann}, Michaela and {Kokorev}, Vasily and {Maseda}, Michael V. and {McConachie}, Ian and {Matthee}, Jorryt and {Miller}, Tim B. and {Naidu}, Rohan P. and {Oesch}, Pascal A. and {Pan}, Richard and {Price}, Sedona H. and {Suess}, Katherine A. and {Weaver}, John R. and {Xiao}, Mengyuan and {Zhang}, Yunchong and {Zitrin}, Adi},
        title = "{A Confirmed Deficit of Hot and Cold Dust Emission in the Most Luminous Little Red Dots}",
      journal = {\apjl},
         year = 2025,
        month = sep,
       volume = {991},
       number = {1},
          eid = {L10},
        pages = {L10},
          doi = {10.3847/2041-8213/ade78b},
archivePrefix = {arXiv},
       eprint = {2503.02059},
 primaryClass = {astro-ph.GA},
       adsurl = {https://ui.adsabs.harvard.edu/abs/2025ApJ...991L..10S}
}

@ARTICLE{Taylor_2023_HEROES,
       author = {{Taylor}, A.~J. and {Barger}, A.~J. and {Cowie}, L.~L. and {Hasinger}, G. and {Hu}, E.~M. and {Songaila}, A.},
        title = "{HEROES: The Hawaii eROSITA Ecliptic Pole Survey Catalog}",
      journal = {\apjs},
         year = 2023,
        month = jun,
       volume = {266},
       number = {2},
          eid = {24},
        pages = {24},
          doi = {10.3847/1538-4365/accd70},
archivePrefix = {arXiv},
       eprint = {2302.11581},
 primaryClass = {astro-ph.GA},
       adsurl = {https://ui.adsabs.harvard.edu/abs/2023ApJS..266...24T}
}

@ARTICLE{LinXiaojing_2026_localLRD,
       author = {{Lin}, Xiaojing and {Fan}, Xiaohui and {Cai}, Zheng and {Bian}, Fuyan and {Liu}, Hanpu and {Sun}, Fengwu and {Ma}, Yilun and {Greene}, Jenny E. and {Strauss}, Michael A. and {Green}, Richard and {Lyu}, Jianwei and {Champagne}, Jaclyn B. and {Goulding}, Andy D. and {Inayoshi}, Kohei and {Jin}, Xiangyu and {Leung}, Gene C.~K. and {Li}, Mingyu and {Liu}, Weizhe and {Liu}, Yichen and {Mao}, Junjie and {Pudoka}, Maria Anne and {Tee}, Wei Leong and {Wang}, Ben and {Wang}, Feige and {Wu}, Yunjing and {Yang}, Jinyi and {Zhang}, Haowen and {Zhu}, Yongda},
        title = "{The Discovery of Little Red Dots in the Local Universe: Signatures of Cool Gas Envelopes}",
      journal = {\apj},
         year = 2026,
        month = feb,
       volume = {997},
       number = {2},
          eid = {364},
        pages = {364},
          doi = {10.3847/1538-4357/ae2bdf},
archivePrefix = {arXiv},
       eprint = {2507.10659},
 primaryClass = {astro-ph.GA},
       adsurl = {https://ui.adsabs.harvard.edu/abs/2026ApJ...997..364L}
}

@ARTICLE{Furtak_2023,
       author = {{Furtak}, Lukas J. and {Zitrin}, Adi and {Plat}, Ad{\`e}le and {Fujimoto}, Seiji and {Wang}, Bingjie and {Nelson}, Erica J. and {Labb{\'e}}, Ivo and {Bezanson}, Rachel and {Brammer}, Gabriel B. and {van Dokkum}, Pieter and {Endsley}, Ryan and {Glazebrook}, Karl and {Greene}, Jenny E. and {Leja}, Joel and {Price}, Sedona H. and {Smit}, Renske and {Stark}, Daniel P. and {Weaver}, John R. and {Whitaker}, Katherine E. and {Atek}, Hakim and {Chevallard}, Jacopo and {Curtis-Lake}, Emma and {Dayal}, Pratika and {Feltre}, Anna and {Franx}, Marijn and {Fudamoto}, Yoshinobu and {Marchesini}, Danilo and {Mowla}, Lamiya A. and {Pan}, Richard and {Suess}, Katherine A. and {Vidal-Garc{\'\i}a}, Alba and {Williams}, Christina C.},
        title = "{JWST UNCOVER: Extremely Red and Compact Object at z $_{phot}$ ≃ 7.6 Triply Imaged by A2744}",
      journal = {\apj},
         year = 2023,
        month = aug,
       volume = {952},
       number = {2},
          eid = {142},
        pages = {142},
          doi = {10.3847/1538-4357/acdc9d},
archivePrefix = {arXiv},
       eprint = {2212.10531},
 primaryClass = {astro-ph.GA},
       adsurl = {https://ui.adsabs.harvard.edu/abs/2023ApJ...952..142F}
}

@ARTICLE{Pan2026NEXUSprism,
       author = {{Pan}, Zhiwei and {Zhuang}, Ming-Yang and {Shen}, Yue and {Wang}, Feige and {Greene}, Jenny E. and {Burgasser}, Adam J. and {Li}, Junyao and {Stone}, Zachary and {Venkatraman}, Padmavathi},
        title = "{NEXUS: Abundance, Environments, and Spectral Diversity of Little Red Dots from the NIRSpec MSA Sample}",
      journal = {arXiv e-prints},
         year = 2026, month = jun, eid = {arXiv:2606.09721},
          doi = {10.48550/arXiv.2606.09721}, eprint = {2606.09721}, archivePrefix = {arXiv}
}

@ARTICLE{Eiger26,
 author={Shrriya Kapoor and Jorryt Matthee and Alberto Torralba and others},
 title={{Little Red Dots at $z\sim2$ in EIGER reveal a gentle decline with respect to their peak number density at z~5}},
 journal={arXiv e-prints}, year={2026}, pages={arXiv:2607.00084},
 doi={10.48550/arXiv.2607.00084}, archivePrefix={arXiv}, eprint={2607.00084}
}

@ARTICLE{EuclidDR1,
 author={{Euclid Collaboration} and Herve Aussel and others},
 title={{Euclid First Data Release 1 (DR1) - Data release overview}},
 journal={arXiv e-prints}, year={2026}, pages={arXiv:2611.16510},
 doi={10.48550/arXiv.2611.16510}, archivePrefix={arXiv}, eprint={2611.16510}
}

@ARTICLE{EuclidSpe,
 author={{Euclid Collaboration} and {Le Brun}, V. and M. Moresco and others},
 title={{Euclid Data Release 1 (DR1) : Performance of the redshift measurement and spectroscopic analysis}},
 journal={arXiv e-prints}, year={2026}, pages={arXiv:2611.17960},
 doi={10.48550/arXiv.2611.17960}, archivePrefix={arXiv}, eprint={2611.17960}
}

@ARTICLE{EuclidQ,
 author={{Euclid Collaboration} and L. Bisigello and G. Rodighiero and others},
 title={{Euclid Quick Data Release (Q1). Extending the quest for little red dots to $z<4$}},
 journal={arXiv e-prints}, year={2025}, pages={arXiv:2503.15323},
 doi={10.48550/arXiv.2503.15323}, archivePrefix={arXiv}, eprint={2503.15323}
}

@ARTICLE{MaNoon,
 author={Yilun Ma and Daniel J. Lyon and Jenny E. Greene and others},
 title={{Little Red Dots at Cosmic Noon: Spectroscopy Reveals Declining Abundance but a Non-Evolving Luminosity Function Shape}},
 journal={arXiv e-prints}, year={2026}, pages={arXiv:2611.26685},
 doi={10.48550/arXiv.2611.26685}, archivePrefix={arXiv}, eprint={2611.26685}
}

@ARTICLE{RXDF,
 author={Haojing Yan and Anton M. Koekemoer and Yue Shen and others},
 title={{The Roman eXtreme Deep Field (RXDF)}},
 journal={arXiv e-prints}, year={2026}, pages={arXiv:2609.08145},
 doi={10.48550/arXiv.2609.08145}, archivePrefix={arXiv}, eprint={2609.08145}
}

@ARTICLE{Boquien19CIGALE,
 author={Boquien, M. and Burgarella, D. and Roehlly, Y. and others},
 title={{CIGALE: a python Code Investigating GALaxy Emission}},
 journal={\aap}, year={2019}, volume={622}, pages={A103},
 doi={10.1051/0004-6361/201834156}, eprint={1811.03094}, archivePrefix={arXiv}}

@ARTICLE{Yang22CIGALE,
 author={Yang, G. and Boquien, M. and Brandt, W. N. and others},
 title={{Fitting AGN/Galaxy X-Ray-to-radio SEDs with CIGALE and Improvement of the Code}},
 journal={\apj}, year={2022}, volume={927}, pages={192},
 doi={10.3847/1538-4357/ac4971}, eprint={2201.03718}, archivePrefix={arXiv}}

@ARTICLE{Stalevski16,
 author={Stalevski, M. and Ricci, C. and Ueda, Y. and Almeida, C. R. and Fritz, J. and Baes, M.},
 title={{The dust covering factor in active galactic nuclei}},
 journal={\mnras}, year={2016}, volume={458}, pages={2288--2302}, doi={10.1093/mnras/stw444}}

@ARTICLE{Dale14SED,
 author={Dale, D. A. and Helou, G. and Magdis, G. E. and Armus, L. and D{\'i}az-Santos, T. and Shi, Y.},
 title={{A Two-Parameter Model for the Infrared/Submillimeter/Radio Spectral Energy Distributions of Galaxies and Active Galactic Nuclei}},
 journal={\apj}, year={2014}, volume={784}, pages={83}, doi={10.1088/0004-637X/784/1/83}}

@ARTICLE{Calzetti00SED,
 author={Calzetti, D. and Armus, L. and Bohlin, R. C. and others},
 title={{The Dust Content and Opacity of Actively Star-forming Galaxies}},
 journal={\apj}, year={2000}, volume={533}, pages={682--695}, doi={10.1086/308692}}

@ARTICLE{JiLRD26,
 author={{Ji}, Z. and {Giavalisco}, M. and {Gentile}, F. and others},
 title={{Little Red Dots in the Mid-Infrared: Diversity and Clues to Their Physical Origins}},
 journal={arXiv e-prints}, year={2026}, pages={arXiv:2612.23124},
 doi={10.48550/arXiv.2612.23124}, archivePrefix={arXiv},eprint={2612.23124}
}

@ARTICLE{ZhangExtended,
 author={{Zhang}, Y. and {Ding}, X. and {Yang}, L. and others},
 title={{Extended Components of Little Red Dots in the Rest-Frame Optical}},
 journal={Nature Astronomy}, year={2026},
 volume={10},pages={1387--1397},doi={10.1038/s41550-026-02945-z},archivePrefix={arXiv},eprint={2510.25830}
}

@ARTICLE{RomanXYZ,
 author={{Liu}, Yichen and {Zhu}, Yongda and {Lin}, Xiaojing and others},
 title={{RomanXYZ II: The discovery of a $z\sim1$ LRD from the Roman Space Telescope Commissioning Data}},
 journal={arXiv e-prints},year={2026},pages={arXiv:2612.27363},
 archivePrefix={arXiv},eprint={2612.27363},doi={10.48550/arXiv.2612.27363}
}

@ARTICLE{SunRomanLRD,
 author={{Sun}, Bangzheng and {Yan}, Haojing and {Finner}, Kyle and others},
 title={{Nancy Grace Roman Space Telescope: A First Look at the Number Density of Little Red Dots at $z\approx2.2$ and 1.6}},
 journal={arXiv e-prints}, year={2026}, pages={arXiv:2612.31550},
 archivePrefix={arXiv}, eprint={2612.31550}, doi={10.48550/arXiv.2612.31550}
}

@ARTICLE{MarceloRomanLRD,
 author={{Marcelo}, Sabrina and {Auchettl}, Katie and {Di Matteo}, Tiziana and others},
 title={{Rubin and Roman's First View of Little Red Dot Candidates at $z\lesssim 1$}},
 journal={arXiv e-prints}, year={2026}, pages={arXiv:2612.29260},
 archivePrefix={arXiv}, eprint={2612.29260}, doi={10.48550/arXiv.2612.29260}
}

@ARTICLE{LinDESILRD26,
 author={{Lin}, Xiaojing and {Fan}, Xiaohui and {Cai}, Zheng and others},
 title={{(LRDs)$^2$: The Low-ReDshift Little Red Dots Survey. II. DESI DR1 Sample}},
 journal={\apj}, year={2026}, volume={1012}, pages={75}, eid={75},
 doi={10.3847/1538-4357/aeac19}, archivePrefix={arXiv}, eprint={2605.21574}
}

@ARTICLE{InayoshiLRD25,
 author={{Inayoshi}, Kohei},
 title={{Little Red Dots as the Very First Activity of Black Hole Growth}},
 journal={\apjl}, year={2025}, volume={988}, pages={L22},
 doi={10.3847/2041-8213/adea66}, archivePrefix={arXiv}, eprint={2503.05537}
}

@article{Garwood36,
 author = {Garwood, F.},
 title = {{Fiducial Limits for the Poisson Distribution}},
 journal = {Biometrika},
 year = {1936},
 volume = {28},
 pages = {437--442},
 doi = {10.1093/biomet/28.3-4.437}
}

@article{Kron80,
 author = {Kron, R. G.},
 title = {{Photometry of a Complete Sample of Faint Galaxies}},
 journal = {\apjs},
 year = {1980},
 volume = {43},
 pages = {305--325},
 doi = {10.1086/190669}
}

@ARTICLE{LisieckiVIPERS26,
 author={{Lisiecki}, Krzysztof and {Hryniewicz}, Krzysztof and {Pistis}, Francesco and others},
 title={{Extending the Little Red Dot population at intermediate redshift with VIPERS}},
 journal={arXiv e-prints}, year={2026}, pages={arXiv:2609.10319},
 archivePrefix={arXiv}, eprint={2609.10319}, doi={10.48550/arXiv.2609.10319}
}

@ARTICLE{WuRomanGrism26,
 author={{Wu}, Qiaoya and {Shen}, Yue and {Zhuang}, Ming-Yang and {Pan}, Zhiwei and {Reeves}, Jason},
 title={{Near-IR spectroscopy for DESI quasars from Roman first-look grism data}},
 journal={arXiv e-prints}, year={2026}, month=dec, pages={arXiv:2612.40201},
 archivePrefix={arXiv}, eprint={2612.40201}, doi={10.48550/arXiv.2612.40201}
}

@software{Roman_GDPS_optical_model,
  author       = {Vihang Mehta and
                  Walth, Gregory and
                  Padmanabhan, Nikhil},
  title        = {RomanSpaceTelescope/GDPS\_optical\_model: v1.0.0},
  month        = dec,
  year         = {2026},
  publisher    = {Zenodo},
  version      = {v1.0.0},
  doi          = {10.5281/zenodo.25501278},
  url          = {https://doi.org/10.5281/zenodo.25501278},
}

@MISC{RDox,
    author = {{Roman User Documentation}},
    title = {{Roman User Documentation (RDox)}},
    year = {2022},
    howpublished = {Baltimore, MD: Space Telescope Science Institute; Pasadena, CA: Caltech/IPAC, accessed 2026 December 29},
    url = {https://roman-docs.stsci.edu/},
    adsurl = {https://ui.adsabs.harvard.edu/abs/2022rdox.rept....../abstract}
}

@ARTICLE{Stepney2026,
    author = {{Stepney}, Matthew and {Banerji}, Manda and
              {Tang}, Shenli and {Temple}, Matthew J. and
              {Hewett}, Paul C.},
    title = "{The rest-ultraviolet to infrared spectral energy distributions of heavily reddened quasars are `V-shaped' and hot-dust poor}",
    journal = {\mnras},
    year = 2026,
    month = mar,
    volume = {546},
    number = {4},
    eid = {stag191},
    pages = {stag191},
    doi = {10.1093/mnras/stag191},
    archivePrefix = {arXiv},
    eprint = {2601.17416},
    primaryClass = {astro-ph.GA}
}

@ARTICLE{Shimakawa2026,
    author = {{Shimakawa}, Rhythm and {Wang}, Jialai and
              {Sutanto}, Ryo Albert and {Matsumoto}, Naoki and
              {Takahashi}, Kosuke and {Sato}, Riku A. and
              {Yang}, Kun-Bao and {Liang}, Yongming and
              {Onoue}, Masafusa and {Jones}, Gareth C. and
              {Morishita}, Takahiro and {Ichikawa}, Kohei and
              {Inoue}, Akio K.},
    title = "{Roman Breaker Monitor. Candidates of Lyman and Balmer break galaxies labeled by community and a classifier in the commissioning data of the Nancy Grace Roman Space Telescope}",
    journal = {arXiv e-prints},
    year = 2026,
    month = dec,
    eid = {arXiv:2612.42067},
    archivePrefix = {arXiv},
    eprint = {2612.42067},
    primaryClass = {astro-ph.GA}
}
\bibliographystyle{aasjournalv7}
\end{document}